\documentclass[acmsmall, screen]{acmart}

\AtBeginDocument{%
  }

\setcopyright{cc}
\setcctype{by}
\acmJournal{PACMPL}
\acmYear{2027} \acmVolume{11} \acmNumber{POPL} \acmArticle{104}
\acmMonth{1} \acmDOI{10.1145/3871806}

\acmSubmissionID{popl27main-p1360-p}

\usepackage{tikz-cd}
\usepackage{tikz-cd}
\usetikzlibrary{decorations.pathmorphing}
\usepackage{bussproofs}
\usepackage{listings}
\usepackage{wrapfig}
\usepackage{svg}
\usepackage{adjustbox}
\usepackage{todonotes}
\usepackage{dsfont}
\usepackage{subcaption}
\usepackage{amsmath}
\usepackage{makecell}
\usepackage{pifont}
\usepackage{float}      
\usepackage{placeins}   
\usepackage{mathtools}

\begin{document}

\title[Coinduction for Stochastic Processes in Higher-Order Lazy Probabilistic Programming]{Coinduction for Stochastic Processes in Higher-Order Lazy Probabilistic Programming}
\subtitle{Semantics via the Ionescu--Tulcea Extension Theorem in $\omegaqbs$}


\author{Seo Jin Park}
\orcid{0009-0008-3078-5511}
\email{seojin.park@magd.ox.ac.uk}
\affiliation{%
  \institution{University of Oxford}
  \city{Oxford}
  \country{United Kingdom}}

\author{Sam Staton}
\orcid{0000-0002-0141-8922}
\email{sam.staton@cs.ox.ac.uk}
\affiliation{%
  \institution{University of Oxford}
  \city{Oxford}
  \country{United Kingdom}}

\renewcommand{\shortauthors}{Seo Jin Park and Sam Staton}
\newenvironment{bprooftree}
  {\leavevmode\hbox\bgroup}
  {\DisplayProof\egroup}

\newcommand{\omegaqbs}{\boldsymbol{\omega}\textbf{Qbs}}
\newif\ifextended \extendedtrue 
\newcommand{\appref}[2]{\ifextended\ref{#1}\else #2\fi}
\newcommand{\ofext}{\ifextended\else\ of~\cite{park2027extended}\fi}

\newcommand{\cmark}{\ding{51}}%
\newcommand{\xmark}{\ding{55}}%

\newcommand{\uniformbox}[2][1em]{%
  \boxed{\mathmakebox[#1][c]{\mathstrut\smash{#2}}}%
}
\definecolor{codebg}{RGB}{246,246,244}
\definecolor{outbg}{RGB}{240,244,248}
\definecolor{kw}{RGB}{0,0,200}
\lstdefinestyle{hask}{
  language=Haskell, basicstyle=\small\ttfamily, 
  keywordstyle=\color{kw}, commentstyle=\itshape\color{black!60},
  columns=fullflexible, keepspaces=true, frame=single, framerule=0pt,
  xleftmargin=6pt, xrightmargin=6pt,
  literate={•}{{$\bullet$}}1
}

\begin{abstract}
Stochastic processes such as independent and identically distributed (i.i.d.) sequences, Markov chains, Brownian motion, and stochastic differential equations are infinite probabilistic objects, and modern probabilistic programming languages can express them as lazy recursive programs. Giving such programs a compositional semantics has remained a challenge: the category of measurable spaces is not Cartesian closed, and the classical semantic universes each fall short of at least one of higher-order functions, continuous probability over the standard-Borel reals, and random infinite objects recovered from their finite stages. We develop the theory in $\omegaqbs$, a mixture of quasi-Borel spaces and $\omega$cpos that supports all three and carries a commutative probability monad $P$. We establish two main theorems. The first is an \emph{extension theorem}: random streams correspond exactly to consistent families of finite marginals, a Kolmogorov extension theorem internal to $\omegaqbs$. The second is a \emph{coinduction principle}: the space of streams is the final coalgebra in the Kleisli category of $P$, and more generally, so is $\mu F$ for every locally continuous functor $F$ with a distributive law over $P$, yielding random trees as well. These theorems make classical constructions compositional: L\'evy's construction of Brownian motion, Euler--Maruyama approximation of stochastic differential equations, switching diffusions, and branching Brownian motion all arise as random streams or trees of functions. We complement them with impossibility results: over $\mathbf{Qbs}$, without order structure, distributions on $X^{\mathbb N}$ are not determined by their finite marginals and i.i.d.\ sequences are not definable; over $\mathbf{Set}$, finality fails. Finally, we give a higher-order lazy probabilistic language whose programs compute the processes above, and prove its $\omegaqbs$ semantics adequate.
\end{abstract}




\maketitle

\section{Introduction}

\begin{figure}[!t]
    \centering

    \begin{subfigure}{.38\textwidth}
        \centering
        \includegraphics[scale=0.2]{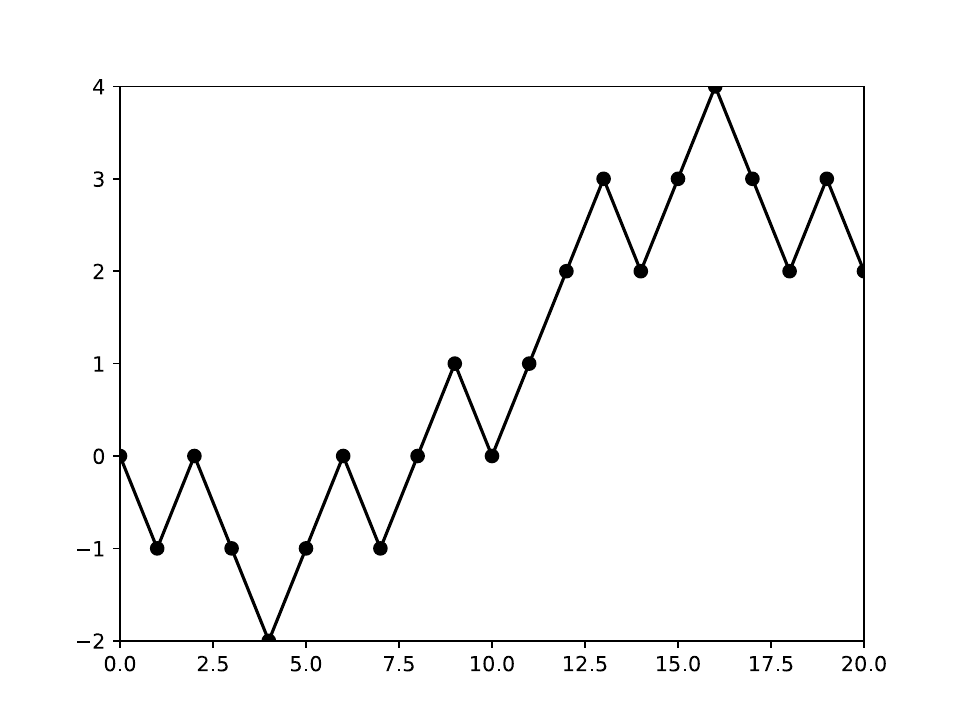}
        \caption{Symmetric random walk on $\mathbb{Z}$.}
    \end{subfigure}
    \begin{subfigure}{.6\textwidth}
        \centering
        \includegraphics[scale=0.5]{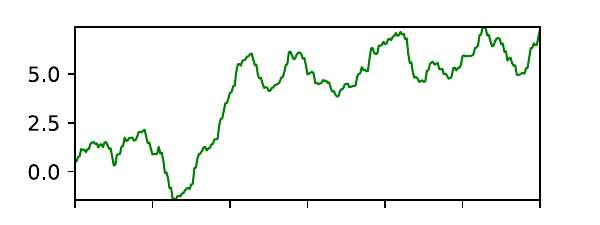}
        \caption{Solution to the SDE $dX_t = 2dB_t + 3X_tdt,\ X_0=0$.}
    \end{subfigure}
    \caption{Discrete-time and continuous-time stochastic processes: a symmetric random walk, and a solution of a stochastic differential equation.}
    \label{fig:illustrations-of-processes}
\end{figure}

\textit{Stochastic processes} give a mathematical representation of the probabilistic changes of a random system over time. They naturally express many probabilistic models: i.i.d.\ sequences, Markov chains, Brownian motion, branching processes etc., which arise frequently in statistics. Stochastic processes can be discrete-time or continuous-time, as illustrated in Figure~\ref{fig:illustrations-of-processes}.

Under the compositional view of probabilistic modelling in which probability is modelled by a monad $P$ \cite{giry}, discrete-time stochastic processes have a natural \textit{coalgebraic} interpretation. Deterministic sequences are modelled by infinite sequences $X^\mathbb{N}$, characterised as the final $(X\times-)$-coalgebra \cite{rutten}. \textit{Discrete-time stochastic processes}, such as i.i.d.\ sequences and Markov chains, are modelled by \textit{random streams} $P(X^\mathbb{N})$. Kerstan and K\"onig framed this in terms of final coalgebras in the Kleisli category of the Giry monad~\cite{konigkerstan}.

\begin{figure}[!t]
    \begin{subfigure}{0.49\textwidth}
    \centering
        \includegraphics[scale=0.45]{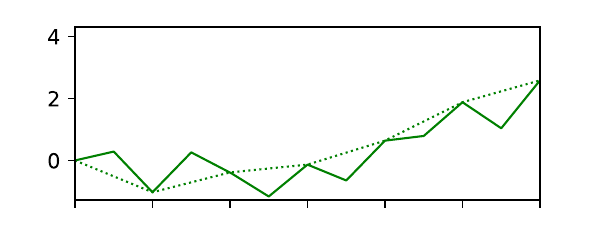}
        \caption{$p_1$}
    \end{subfigure}
    \begin{subfigure}{0.49\textwidth}
    \centering
        \includegraphics[scale=0.45]{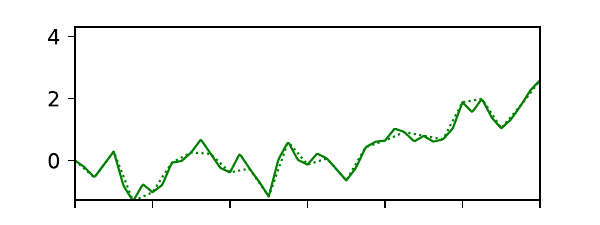}
        \caption{$p_3$}
    \end{subfigure}

    \caption{One sample $(p_n)_{n\geq 0}$ from the random stream of functions approximating Brownian motion by Lévy's construction (\S\ref{sec:brownian}). Each stage overlays its predecessor (dotted).}
    \label{fig:bm}
\end{figure}

\textit{Continuous-time stochastic processes} are distributions over functions, $P(\mathbb{R}^{[0,\infty)})$, such as the law of Brownian motion. Classically, they are built as limits of \emph{random sequences of functions}: L\'evy's construction for Brownian motion refines a single path (Figure~\ref{fig:bm}), Euler--Maruyama schemes for stochastic differential equations refine a discretisation mesh~\cite{kloedenplaten1992}, and a switching diffusion is a sequence of path segments, one per mode~\cite{shao2015strongsolutionsstrongfeller}. In each case the random sequence of functions is the construction, and the limit process is read off from it.

In a setting with higher-order functions, a probability monad, and lazy recursive structures, both discrete-time stochastic processes and representations of continuous-time processes can be expressed as recursive probabilistic objects.

Modern probabilistic programming languages increasingly support higher-order functions and recursive definitions, making it possible to express various stochastic processes as probabilistic programs. For example, LazyPPL \cite{affinemonads} is a Haskell probabilistic programming language admitting lazy structures: Figure~\ref{fig:iid-in-lazyppl} is a LazyPPL program that implements i.i.d.\ sequences, and Figure~\ref{fig:bm} illustrates a LazyPPL program implementing Lévy's construction of Brownian motion to give a random sequence of functions approximating Brownian motion.

It still remains a challenge to provide compositional semantics to these kinds of programs. Existing semantics for higher-order probabilistic programming are good at expressing finite-dimensional distributions, but infinite probabilistic objects such as stochastic processes are harder to model compositionally. The Giry monad supports random streams by the Kolmogorov extension theorem \cite{kallenberg}, however the category of measurable spaces is not Cartesian-closed \cite{aumann}. This motivates the development of alternative categorical foundations of probability that support both higher-order functions and random streams, in which discrete-time and continuous-time stochastic processes can be formalised coinductively.

In this paper, we show that $\omegaqbs$ provides a mathematically natural home for higher-order functions and infinite objects to coexist. $\boldsymbol{\omega}\textbf{Qbs}$ is a combination of quasi-Borel spaces (QBS) and chain-complete partial orders, supporting both higher-order and recursive types~\cite{V_k_r_2019}. It also supports a strong probability monad $P$, a mass-one variant of the monad in~\cite{V_k_r_2019}. The combination of probabilistic structure and domain-theoretic structure allows for discrete-time stochastic processes to be written as recursive probabilistic structures $P(\mathsf{Stream}(X))$, where $\mathsf{Stream}(X)$ is the space of partial lists and infinite streams on $X$, defined as the recursive structure $\mathsf{Stream}(X)\cong (X\times \mathsf{Stream}(X))_\bot$.
In fact, $\mathsf{Stream}(X)$ is the canonical solution to the recursive domain equation $A\cong (X\times A)_\bot$, simultaneously the initial algebra $\mu A. (X\times A)_\bot$ and final coalgebra $\nu A. (X\times A)_\bot$ in $\omegaqbs$.

\subsection{Why $\omegaqbs$? The Design Space}
\label{sec:designspace}

The programs we aim to interpret suggest three desiderata for a semantic universe.
\begin{description}
    \item[\textbf{D1} (Higher-order functions).] The language is higher-order, and the processes of interest arrive as streams \emph{of functions}, so the universe must be Cartesian closed.
    \item[\textbf{D2} (Continuous probability over the standard-Borel reals).] Programs sample from continuous distributions, and the observable behaviour of a program is a Borel law on its result type, so the universe should contain $\mathbb R$ and carry those laws as Borel measures.
    \item[\textbf{D3} (Ionescu--Tulcea extension).] A lazy program only ever exhibits an infinite random object through its finite stages, so the universe must recover the object, and its law, from consistent finite stages, as the Ionescu--Tulcea theorem does in classical probability~\cite{kallenberg}.
\end{description}
Figure~\ref{fig:summarytable} records how the candidate universes fare against D1--D3. The language also uses general recursion; among the universes of Figure~\ref{fig:summarytable}, only $\textbf{Cpo}$ and $\omegaqbs$ interpret least fixed points.
\begin{figure}[!h]
    \centering
\begin{tabular}{|c|c|c|c|}
    \hline
     & D1: function spaces & D2: Borel $\mathbb{R}$ & D3: Ionescu--Tulcea\\
     \hline
     Set & \cmark & \xmark & \xmark \\
     \hline
     Meas, Sbs & \xmark & \cmark & \cmark \\
     \hline
     Cpo & \cmark & interval $\mathbb{R}$ & \cmark \\
     \hline
     Qbs & \cmark & \cmark & \xmark \\
     \hline
     $\omega$Qbs & \cmark & \cmark & \cmark \\
     \hline
\end{tabular}
    \caption{Semantic universes against the desiderata of \S\ref{sec:designspace}; \S\ref{sec:alternative-semantics} substantiates the verdicts. Crosses are backed by impossibility theorems or known obstructions; the $\textbf{Cpo}$ entry for D2 records a difference of representation rather than an impossibility.}
    \label{fig:summarytable}
\end{figure}

For $\textbf{Set}$, $\textbf{Meas}$, $\textbf{Sbs}$ and $\textbf{Qbs}$, each failure is a theorem or a standard obstruction. $\textbf{Set}$'s finite distributions carry no continuous probability and no final coalgebra of streams (Proposition~\ref{set-no-final-coalgebra}). $\textbf{Meas}$ and $\textbf{Sbs}$ support the classical theory, Ionescu--Tulcea included, and $\textbf{Sbs}$ even supports Kleisli finality~\cite{konigkerstan}, but neither is Cartesian closed~\cite{aumann}, so D1 fails. $\textbf{Qbs}$ adds function spaces~\cite{qbspaper} yet lacks the order structure from which infinite streams arise as limits, so even i.i.d.\ sequences are not well-defined (Theorem~\ref{qbscounterex}), and D3 fails. Each universe has value in many other situations, and the verdicts of Figure~\ref{fig:summarytable} concern these desiderata only; $\textbf{Cpo}$ in particular is a good choice for computable analysis (see \S\ref{sec:alternative-semantics}). For $\textbf{Cpo}$ there is no impossibility theorem: with the commutative valuations monads of~\cite{dcpoptymonad,jia2021commutative} it meets D1 and D3, and our coinduction principle holds there too (Theorem~\ref{finalcoalgebrathm-for-cpo}); its one gap is D2, since it represents the reals as the interval domain rather than the standard-Borel reals, and we return to this choice and its consequences in detail in \S\ref{sec:alternative-semantics}. We therefore develop the theory in $\omegaqbs$, the one universe where all three hold directly: it inherits function spaces and $\mathbb R$ from $\textbf{Qbs}$ and recursion from its order structure~\cite{V_k_r_2019}, and finality in $\mathsf{Kleisli}(P)$ holds as well (Theorem~\ref{finalcoalgebra}).

\subsection{Contributions and Outline}

Obtaining infinite-trace semantics by finality in Kleisli categories is in general subtle, and a uniform account has only recently been given via sheaf-theoretic methods that reconstruct infinite behaviours by amalgamating coherent families of finite approximations~\cite{peressotti2025infinite}. The main results of this paper develop this theory concretely in $\omegaqbs$. The first (Theorem~\ref{mono-ket}) is an \emph{extension theorem}: a random stream is uniquely determined by, and recoverable from, its finite marginals, which is a Kolmogorov-type statement in place of sheaf amalgamation. The second, our central result (Theorem~\ref{finalcoalgebra}), is a \emph{coinduction principle}: $\mathsf{Stream}(X)$ is the final coalgebra in $\mathsf{Kleisli}(P)$ for the relevant functor, so guarded probabilistic stream equations have unique solutions. Both results hold for any locally continuous functor carrying a distributive law over $P$ (Theorems~\ref{thm:ext-app} and~\ref{thm:final-app}); streams are one instance, and tree-shaped processes such as Galton--Watson processes are others. The remainder of the paper applies these theorems: constructions of classical stochastic processes as random streams and trees of functions, and an adequate denotational semantics for a lazy higher-order probabilistic language.

The paper proceeds as follows.
\begin{enumerate}
    \item (\S\ref{sec:semantic-universe}.) The semantic universe
    $\omegaqbs$, its probability monad $P$, and the Kleisli category in which
    the main theorems are stated.
    \item (\S\ref{sec:stochastic-processes-in-omega}: main results.)
    The extension and coinduction theorems, and the processes they build:
    from i.i.d.\ sequences to branching Brownian motion.
    \item (\S\ref{sec:alternative-semantics}.) Why the alternative
    universes of Figure~\ref{fig:summarytable} fall short, and how
    $\textbf{Cpo}$ compares: i.i.d.\ is not definable over $\textbf{Qbs}$
    (Theorem~\ref{qbscounterex}), and finality fails over $\textbf{Set}$
    (Proposition~\ref{set-no-final-coalgebra}).
    \item (\S\ref{sec:language}.) A lazy higher-order probabilistic
    language where each process is a short recursive program.
    \item (\S\ref{sec:semantics}.) Operational and denotational
    semantics, connected by adequacy (Theorem~\ref{adequacy}): the programs
    of \S\ref{sec:language} compute precisely the constructions of
    \S\ref{sec:stochastic-processes-in-omega}.
\end{enumerate}

\paragraph{A running example.} To keep the story in view, we follow one example throughout: the lazy program in Figure~\ref{fig:iid-in-lazyppl}. It denotes an infinite random object, which, read eagerly, doesn't terminate as its recursive call $\mathsf{iid}\,p$ never returns.
\begin{figure}[!t]
    \centering
\begin{lstlisting}[style=hask]
iid :: Prob A -> Prob (Stream A)
iid p = do {x <- p ; xs <- iid p ; return (x:xs)}
\end{lstlisting}
    \caption{The running example: i.i.d.\ sequences as a lazy recursive program (LazyPPL).}
    \label{fig:iid-in-lazyppl}
\end{figure}
We construct i.i.d. semantically as a random stream $\mathsf{iid}:P(X)\rightarrow P(\mathsf{Stream}(X))$ in $\omegaqbs$ and characterise it coinductively (\S\ref{section:omegaqbs-examples}), write it as the program $\mathsf{iid}$ of Figure~\ref{fig:iid-in-language} (\S\ref{sec:language}), trace its lazy execution seed-by-seed (Example~\ref{iidtruncation-example}), and finally read off an observable equation relating it to $n$-fold independent sampling (\S\ref{sec:adequacy}).

\section{The Semantic Universe: $\omegaqbs$ and Its Probability Monad}
\label{sec:semantic-universe}

This section fixes the semantic universe. We recall the domain theory and measure theory behind $\omegaqbs$, then construct the commutative probability monad $P$ and its Kleisli category, in which the theorems of \S\ref{sec:stochastic-processes-in-omega} are stated.

\paragraph{Domain theory.} An \emph{$\omega$-chain} in a poset $(|X|,\leq)$ is a sequence $(x_n)_n\subset X$ such that $x_n \leq x_{n+1}$ for all $n$. A poset is an \emph{Cpo} if every $\omega$-chain $(x_n)_n$ has a supremum $\sup_n x_n$. A Scott-continuous function $f:X\rightarrow Y$ between two Cpos is a monotone function $f:|X|\rightarrow |Y|$ such that for all $\omega$-chains $(x_n)_n$, $f(\sup_n x_n) = \sup_n f(x_n)$. An $\omega$cpo is \emph{pointed} if it has a least element $\bot$; every Scott-continuous endofunction $f$ on a pointed $\omega$cpo has a least fixed point $\mathrm{lfp}(f)=\sup_n f^n(\bot)$~\cite{abramsky-jung1994}.

\paragraph{Measure theory.} A \emph{measurable space} $(|X|, \Sigma)$ consists of a set $|X|$ and a set $\Sigma\subset \mathcal{P}(|X|)$ of subsets of $|X|$, called the \emph{$\sigma$-algebra}, such that it contains the empty set and is closed under complements and countable unions. Read $\Sigma$ as the collection of sets one is allowed to ask the probability of. A measurable function $f:X\rightarrow Y$ is a function $f:|X|\rightarrow |Y|$ such that $f^{-1}(U) \in \Sigma_X$ for all $U\in \Sigma_Y$. Measurable spaces and measurable functions form a category $\textbf{Meas}$~\cite{kallenberg}. A \emph{measure} on a measurable space $(|X|, \Sigma)$ is a function $\mu : \Sigma\rightarrow [0,\infty)$ such that $\mu(\emptyset)=0$ and $\mu\left(\biguplus_n U_n\right)=\sum_n \mu(U_n)$ for pairwise disjoint $U_n\in \Sigma$, and it is called a \emph{probability measure} if $\mu(|X|)=1$. The triple $(|X|, \Sigma,\mu)$ is called a \emph{measure space}.

\begin{example}
    $(|X|, \mathcal{P}(|X|))$ is called a \emph{discrete} measurable space.
\end{example}

\begin{example}
    Let $\Omega := [0,1]$. Define $\Sigma_\Omega$ to be the smallest $\sigma$-algebra on $\Omega$ containing the open intervals $(a,b)$. A measurable space is called \emph{standard-Borel} if it is measurably isomorphic to $(\Omega,\Sigma_\Omega)$ or is countable and discrete~\cite{kallenberg}. There exists a probability measure $\mathbb U$, called the \emph{uniform measure} on $[0,1]$, so that for any interval $(a,b)$, $\mathbb{U}((a,b)) = b-a$~\cite{kallenberg}. 
    
    $\Omega=[0,1]$ with the uniform measure is the paper's only concrete source of randomness: a single uniform seed. Standard-Borel spaces are exactly the spaces whose randomness can be generated from such a seed, which include $\mathbb R$, $\mathbb R^n$, countable sets etc.
\end{example}

\paragraph{Quasi-Borel spaces.} Quasi-Borel spaces are an alternative, Cartesian-closed axiomatisation of probability, introduced by Heunen et al.~\cite{qbspaper}. While a measurable space specifies which sets can be measured, a quasi-Borel space specifies which random elements $\Omega\rightarrow X$ are admissible: probability is axiomatised through its random variables rather than its events. A \emph{quasi-Borel space (qbs)} $(|X|, M_X)$ consists of a set $|X|$ and a set $M_X\subset [\Omega\rightarrow |X|]$ such that $M_X$ contains all constant functions, $M_X$ is closed under precomposition with measurable functions $\Omega\rightarrow \Omega$, and for all $(\alpha_n)_n\subset M_X$ and countable Borel partitions $\Omega=\biguplus_n U_n$ of $\Omega$, $[\alpha_n|_{U_n}]_n\in M_X$. A morphism $f:X\rightarrow Y$ is a function $f:|X|\rightarrow |Y|$ such that $f\circ \alpha \in M_Y$ for all $\alpha\in M_X$. Quasi-Borel spaces and their morphisms form a category $\textbf{Qbs}$.

\paragraph{$\omega$-quasi-Borel spaces.} Vákár et al.~\cite{V_k_r_2019} introduced $\omega$-quasi-Borel spaces ($\omega$qbs) as spaces compatibly combining the domain-theoretic structure of Cpos and the measurable structure of qbses.

\begin{definition}[$\omega\text{qbs}$ \cite{V_k_r_2019}]
    An $\omega\textit{qbs}$ is a triple $(|X|, M_X, \leq_X)$ where $(|X|, M_X)$ is a qbs, $(|X|, \leq_X)$ is an $\omega\text{cpo}$, and $M_X$ is closed under pointwise sups of $\omega$-chains.
    
    A \textit{morphism} between $\omega$qbses $f:X\rightarrow Y$ is a function $f:|X|\rightarrow |Y|$ such that it is a Scott-continuous function between their underlying cpos and a $\textbf{Qbs}$ morphism between their underlying $\textbf{Qbs}$ structures. $\omega$qbses and their morphisms form a category $\omegaqbs$.
\end{definition}

The order $\leq_X$ tells you what you can approximate; the random elements $M_X$ tell you what you can sample. Condition (3) says the two interact well: limits of increasingly-defined random elements are random elements.

\begin{example}[Real Values]
    $(\mathbb{R}, \textbf{Meas}(\Omega, \mathbb{R}), =_\mathbb{R})$ with the discrete order $=_\mathbb{R}$ represents a space of real values returned by computations.
\end{example}

\begin{example}[Real Weights]
\label{ex:weights}
    $\mathbb{W} := ([0,\infty], \textbf{Meas}(\Omega, [0,\infty]), \leq_{[0,\infty]})$ with the linear order represents the space of weights of computation traces.
\end{example}

\begin{example}[Lifting \cite{V_k_r_2019}]
    Define the \emph{lift functor} $(-)_\bot:\omegaqbs\rightarrow \omegaqbs$:
    \begin{align*}
        &|X_\bot | := |X|\cup \{\bot\},\qquad M_{X_\bot} := \{\alpha \mathds{1}_B + \bot\mathds{1}_{B^c}\mid B\in \Sigma_\Omega,\, \alpha\in M_X\},\\
        &\bot \leq_{X_\bot} x,\qquad (x\leq_{X_\bot}x'\iff x\leq_X x') \\
        &\forall f :X\rightarrow Y.\ f_\bot : X_\bot \rightarrow Y_\bot,\qquad f_\bot(x) := f(x),\qquad f_\bot(\bot) := \bot
    \end{align*}
\end{example}

\begin{theorem}[Section 3.3 \cite{V_k_r_2019}]
    $\omegaqbs$ is bi-Cartesian closed. Products and coproducts are componentwise; for function spaces, $|Y^X|:=\omegaqbs(X,Y)$ with $\alpha\in M_{Y^X}$ iff $\mathrm{uncurry}(\alpha)\in\omegaqbs(\Omega\times X,Y)$, ordered pointwise. The full structures are recalled in App. A, Figure~\appref{fig:omegaqbs-structures}{16}\ifextended\else\ in~\cite{park2027extended}\fi.
\end{theorem}

\subsection{A Probability Monad}
\label{sec:omegaqbs-pty-monad}

We use a commutative probability monad $P$ on $\omegaqbs$ obtained by the construction of~\cite{V_k_r_2019}: the $\omega$-closure, inside the continuation monad, of the expectation operators of probability measures. A measure is determined by the expectations $f\mapsto \int f$ it assigns, so we represent a measure $m$ by the operator sending each observable $f:X\rightarrow \mathbb W$ to its expected value; read $m(f)$ as $\mathbb{E}_{x\sim m}[f(x)]$. Our monad differs from the monad of~\cite{V_k_r_2019}: there, possibly-divergent computations are interpreted by the monad itself, while our $P$ consists of mass-one operators (Proposition~\ref{affinity}) and partiality enters separately, through the lifting $(-)_\bot$ in the type interpretation (\S\ref{sec:denotationalsemantics}). 

The continuation monad is $J(X) := (X\rightarrow \mathbb{W})\rightarrow \mathbb{W}$, with unit $\eta_X : X\rightarrow J(X)$ and bind $\triangleright_{X,Y}:J(Y)^X \rightarrow J(Y)^{J(X)}$ defined:
\begin{align*}
    \eta_X(x)(f):= f(x),\qquad (m \triangleright_{X,Y} t) (f) := m (\lambda x. t(x)(f))
\end{align*}
Inside $J(X)$ we single out the expectation operators:
\[
  S(X) := \Bigl\{\, f \mapsto \textstyle\int f \circ \alpha \ \Bigm|\ \alpha \in M_X \,\Bigr\}
  \ \subseteq\ J(X),
\]
with $M_{S(X)} := \{\alpha : \Omega \to S(X) \mid \exists\,\beta \in
\mathbf{Qbs}(\Omega^2, X).\ \alpha(\omega) = (f \mapsto \int f\circ\beta(\omega))\}$. Here $f$ ranges over $\omegaqbs(X,\mathbb W)$ and $\int f\circ \alpha$ is the Lebesgue integral over $(\Omega, \mathbb U)$: each $f\mapsto \int f\circ \alpha$ has mass one as $\mathbb U$ is a probability measure and $\alpha$ is total, and the closure preserves this (Proposition~\ref{affinity}).
$S(X)$ contains the laws of actual random elements: the distribution of $\alpha(\omega)$ for a uniformly random seed $\omega$.
The monad $P$ is the $\omega$-closure of $S(X)$ in $J(X)$: a closure of the expectation operators under limits so that recursively-defined distributions are included. Its random elements are closed under limits and under countable case-splits on the seed:
\[
  P(X) := \mathrm{Cl}^{J(X)}_\omega\!\bigl(S(X)\bigr),
  \qquad
  M_{P(X)} := \mathrm{Cl}^{P(X)^\Omega}\!\bigl(M_{S(X)}\bigr),
  \qquad
  {\le_{P(X)}} := {\le_{J(X)}}.
\]
where $\mathrm{Cl}_\omega$ denotes the least superset closed under suprema of $\omega$-chains, and $\mathrm{Cl}$ the least superset closed under pointwise suprema of $\omega$-chains and under countable gluings along measurable partitions of $\Omega$ (Lemma~\appref{lem:closure-induction}{B.1}\ofext{}).
Closing inside $J(X)$ yields an $\boldsymbol{\omega}$qbs while preserving commutativity, side-stepping the Jung--Tix problem~\cite{Jung1997TheTP}; see \cite{V_k_r_2019}. Proofs of the monadicity and affinity of $P$ are deferred to App. B\ofext{}. 

\begin{proposition}[Monad structure of $P$]
\label{prop:monad}
$P$ is a commutative monad on $\omegaqbs$: $P(X)$ is an $\omega$qbs, and the unit $\eta$ and bind $\triangleright$ of $J$ restrict to $P$.
\end{proposition}

\paragraph{Notation.} For $p\in P(X)$ and $q\in P(Y)$, define $p\otimes q := p\triangleright \lambda x. q\triangleright \lambda y. \eta(x,y)\in P(X\times Y)$.

\paragraph{Intuition.} $\eta(x)\in P(X)$ is the deterministic sample (Dirac measure at $x$), and $m\triangleright t$ reads: sample $x$ from $m$, then continue with $t(x)$. $\otimes$ is independent pairing.

\paragraph{Remark.} Standard Borel spaces embed fully faithfully into $\omegaqbs$ as discretely ordered spaces ($M_X$ the Borel maps $\Omega\to X$), and $P$ restricts on the image to the classical probability measures; the classical theory sits inside $\omegaqbs$ in this sense.

\begin{proposition}[Affinity]
\label{affinity}
    For all $v\in PX$ and $c\in \mathbb W$, $v(\lambda x. c) = c$.
\end{proposition}

The \emph{Kleisli category} $\mathsf{Kleisli}(P)$ is the category whose objects are $\omega$qbses, morphisms $X\rightarrow Y$ are $\omegaqbs$ morphisms $X\rightarrow P(Y)$ (representing \emph{probabilistic kernels}), the identity is $\eta$, and composition is $(g\bullet f)(x) := f(x)\triangleright g$. Every morphism $f:X\rightarrow Y$ in $\omegaqbs$ embeds as the deterministic kernel $\mathcal J (f) :=\eta\circ f$, giving an inclusion $\mathcal J : \omegaqbs \rightarrow \mathsf{Kleisli}(P)$. The coinductive theorems of Sections~\ref{subsec:finalcoalgebra} and~\ref{subsec:general} live in this category.

\section{Stochastic Processes as Random Streams and Trees}
\label{sec:stochastic-processes-in-omega}

This section contains the paper's main results. We prove the extension theorem (\S\ref{sec:extensiontheorem}), build the discrete-time processes it supports (\S\ref{section:omegaqbs-examples}), prove the coinduction principle that makes those processes the unique solutions of their guarded equations (Sections~\ref{subsec:finalcoalgebra} and~\ref{subsec:general}), and instantiate both at function spaces for continuous-time processes and trees (\S\ref{sec:applications-random-streams-of-functions}).

\subsection{Streams and Their Finite Approximants}

We first define the functor $\mathsf{Stream}:\boldsymbol{\omega}\textbf{Qbs}\rightarrow \boldsymbol{\omega}\textbf{Qbs}$.
\begin{align*}
    &\mathsf{Stream}(X) := \coprod_{n\geq 0}(X^n\times \{\bot\})\sqcup X^\mathbb{N},\qquad \mathsf{Stream}(f:X\rightarrow Y) := \coprod_{n\geq 0}(f^n\times \{\bot\})\sqcup f^\mathbb{N}
\end{align*}
An element of $\mathsf{Stream}(X)$ is either a finite prefix $(x_1,\dots,x_n,\bot)$, a stream observed to depth $n$, or a full infinite stream. $\mathsf{Stream}(X)$ has the qbs structure of $\coprod_{n\geq 0}(X^n\times \{\bot\})\sqcup X^\mathbb{N}$, and partial order
\begin{align*}
    \forall n,m\geq 0.\ (x_1,\dots,x_n,\bot)&\leq (y_1,\dots,y_m,\bot)\iff n\leq m\,\wedge\, x_i\leq y_i\ \text{for all}\ 1\leq i \leq n\\
    \forall n\geq 0.\ (x_1,\dots, x_n, \bot)&\leq (y_1,y_2,\dots)\iff x_i \leq y_i \ \text{for all}\ 1\leq i \leq n\\
    (x_1,x_2,\dots)&\leq (y_1,y_2,\dots)\iff x_i\leq y_i\ \text{for all}\ i\geq 1
\end{align*}

A stream is either undefined, or a head together with the rest. This gives us an isomorphism
\begin{align*}
    \mathsf{Stream}(X) &\cong (X\times \mathsf{Stream}(X))_\bot
\end{align*}

The functor $(X\times -)_\bot $ has a canonical solution which is simultaneously the initial algebra and final coalgebra, and $\mathsf{Stream}(X)$ is this solution~\cite{freyd1991algebraically,smyth1982category}.

We also define a functor $\mathsf{List}_n: \boldsymbol{\omega}\textbf{Qbs}\rightarrow \boldsymbol{\omega}\textbf{Qbs}$ to denote the partial lists of length $\leq n$.
\begin{align*}
    &\mathsf{List}_n(X) := \coprod_{k=0}^n X^k, \qquad \mathsf{List}_n(f:X\rightarrow Y):= \coprod_{k=0}^nf^k
\end{align*}
$\mathsf{List}_n(X)$ has the qbs structure of $\coprod_{k=0}^n X^k$, and partial order $$(x_1,\dots, x_k)\leq (y_1,\dots, y_l)\iff k\leq l\,\wedge\, \forall 0\leq i\leq k.\,x_i\leq y_i$$

For all $n$, we define $\mathsf{extend}_n:\mathsf{List}_n(X)\rightarrow \mathsf{Stream}(X)$ by $\mathsf{extend}_n(x_1,\dots,x_k):= (x_1,\dots,x_k, \bot)$, which pads a finite list with $\bot$ to realise it as a partial stream, and $\mathsf{approx}_n:\mathsf{Stream}(X)\rightarrow \mathsf{List}_n(X)$ by $\mathsf{approx}_n(x_1,x_2,\dots):= (x_1,\dots,x_n)$ and $\mathsf{approx}_n(x_1,\dots,x_k,\bot):= (x_1,\dots,x_{\min(n,k)})$, which keeps the first $n$ entries. It is easy to see that these are all $\omegaqbs$ morphisms.

\begin{proposition}[Approximation and extension]
\label{prop:approx}
    For all $n\geq 1$, $\mathsf{extend}_n$ and $\mathsf{approx}_n$ satisfy:
    \begin{enumerate}
        \item $\mathsf{approx}_n\circ \mathsf{extend}_n = \mathrm{id}_{\mathsf{List}_n(X)}$;
        \item $\mathsf{extend}_n\circ \mathsf{approx}_n \leq  \mathrm{id}_{\mathsf{Stream}(X)}$;
        \item $\sup_n (\mathsf{extend}_n\circ \mathsf{approx}_n) = \mathrm{id}_{\mathsf{Stream}(X)}$.
    \end{enumerate}
\end{proposition}

\begin{figure}[!t]
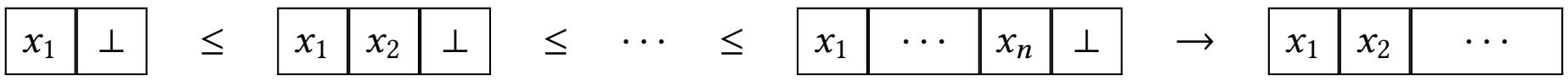

\small
    \centering
    \begin{align*}
        &\uniformbox{x_1}\uniformbox \bot \quad \leq \quad \uniformbox{x_1}\uniformbox{x_2}\uniformbox \bot\quad \leq \quad \cdots \quad \leq \quad \uniformbox{x_1}\uniformbox[2em] \cdots \uniformbox{x_n}\uniformbox\bot \quad \to \quad \uniformbox{x_1}\uniformbox{x_2}\uniformbox[3em]{\cdots}
    \end{align*}
    \caption{Proposition~\ref{prop:approx}(3), illustrated. An infinite stream is the limit of its padded prefixes.}
    \label{fig:prop:approx-3}
\end{figure}

We have defined $\mathsf{Stream}(X)$ and $\mathsf{List}_n(X)$ explicitly. They also arise canonically: the morphisms $\mathsf{extend}_n$ and $\mathsf{approx}_n$ (Proposition~\ref{prop:approx}) form an $\omega$-chain of embedding-projection pairs $\{\bot\}\leq \mathsf{List}_1(X)\leq \mathsf{List}_2(X)\leq \cdots$, and $\sup_n\mathsf{extend}_n\circ \mathsf{approx}_n=\mathrm{id}_{\mathsf{Stream}(X)}$ exhibits $\mathsf{Stream}(X)$ as its bilimit. By bilimit-compactness of the type-expression functors in $\omegaqbs$~\cite{V_k_r_2019, fioreplotkin}, this bilimit is the canonical solution of $A\cong (X\times A)_\bot$, simultaneously the initial algebra $\mu A.(X\times A)_\bot$ and final coalgebra $\nu A.(X\times A)_\bot$~\cite{freyd1991algebraically, smyth1982category}. We use the explicit description in what follows.

\subsection{Main Result I: Extension Theorem}
\label{sec:extensiontheorem}

The first main result of this paper is that a random stream in $\omegaqbs$ is exactly a consistent family of finite marginals: the marginal map is an isomorphism $P(\mathsf{Stream}(X))\cong\mathsf{Cons}(X)$ (Theorem~\ref{mono-ket}). This is the $\omegaqbs$ counterpart of the Kolmogorov extension theorem of classical measure theory, which extends consistent finite-dimensional distributions to a process when the underlying space is standard Borel~\cite{kallenberg}. Here, we prove it for arbitrary $\omega$qbses, with no standard-Borel hypothesis. The rest of the paper uses this theorem twice: each process of \S\ref{section:omegaqbs-examples} is built as a supremum of finite marginals, and the uniqueness half of the coinduction theorem (\S\ref{subsec:finalcoalgebra}) reduces equality of random streams to equality of marginals.

\begin{lemma}[Marginal decomposition]
\label{consistent-marginals-implies-is-limit-of-marginals}
    For $m\in P(\mathsf{Stream}(X))$, let $m_n := P(\mathsf{approx}_n)(m)\in P(\mathsf{List}_n(X))$ be the marginals of $m$. Then $m = \sup_n P(\mathsf{extend}_{n})(m_n)$.
\end{lemma}
\begin{proof}
Note $\sup_n m(f\circ \mathsf{extend}_n\circ \mathsf{approx}_n) = m\left(f \circ \sup_n (\mathsf{extend}_n\circ \mathsf{approx}_n)\right)$ for all $f\in \mathbb{W}^{\mathsf{Stream}(X)}$ by continuity and Proposition~\ref{prop:approx}. The right-hand-side equals $m(f)$ again by Proposition~\ref{prop:approx}, and the left-hand-side is $\sup_n P(\mathsf{extend}_{n})(m_n)(f)$ by definition.
\end{proof}

Write the inclusion $\mathsf{incl}_n : \mathsf{List}_n(X) \rightarrow \mathsf{List}_{n+1}(X)$, and the map $\mathsf{trunc}_n : \mathsf{List}_{n+1}(X)\to\mathsf{List}_n(X)$ which truncates a list up to length $n$: $\mathsf{trunc}_n(x_1,\dots,x_k) := (x_1,\dots,x_{\min(n,k)})$. It is easy to see that these are all $\omegaqbs$ morphisms.

\begin{proposition}[Truncation and inclusion]
For all $n\geq 1$, $\mathsf{incl}_n$ and $\mathsf{trunc}_n$ satisfy:
\begin{align*}
\begin{split}
    &\mathsf{extend}_{n+1} \circ \mathsf{incl}_n = \mathsf{extend}_n,\qquad \mathsf{approx}_n=\mathsf{trunc}_n\circ\mathsf{approx}_{n+1},\\
    &\mathsf{extend}_n\circ\mathsf{trunc}_n\le\mathsf{extend}_{n+1},\qquad \mathsf{incl}_n\circ \mathsf{trunc}_n \leq \mathrm{id}.
\end{split}
\end{align*}
\end{proposition}

Define $\mathsf{Cons}(X)\subset \prod_{n\ge1}P(\mathsf{List}_n(X))$ to be the sub-$\omega$qbs of \emph{consistent marginal families}:
\[
  \mathsf{Cons}(X)\ :=\ \Bigl\{(m_n)_{n\ge1}\in\textstyle\prod_{n\ge1}P(\mathsf{List}_n(X))
  \ \Bigm|\ \forall n.\ P(\mathsf{trunc}_n)(m_{n+1}) = m_n\Bigr\}
\]
Write
$\mathsf{marg}\colon P(\mathsf{Stream}(X))\to\prod_{n\ge1}P(\mathsf{List}_n(X))$, $\mathsf{marg}(m):=(P(\mathsf{approx}_n)(m))_{n\ge1}$ for the marginal map and $\mathsf{ext}\colon\mathsf{Cons}(X)\to P(\mathsf{Stream}(X))$, $\mathsf{ext}((m_n)_n):=\sup_{n\ge1}P(\mathsf{extend}_n)(m_n)$ for the extension map.

\begin{theorem}[Kolmogorov extension for $\omegaqbs$]\label{mono-ket}
  $\mathsf{marg}$ is an isomorphism of $\omega$qbses
  \[
    \mathsf{marg}\colon P(\mathsf{Stream}(X))\ \xrightarrow{\;\cong\;}\ \mathsf{Cons}(X),
    \qquad \mathsf{marg}^{-1}=\mathsf{ext}.
  \]
  Equivalently: a random stream is determined by its marginal family, and every consistent marginal family is realised by a unique such random stream.
\end{theorem}
\begin{proof}[Proof sketch]
$\mathsf{ext}\circ\mathsf{marg}=\mathrm{id}$ is Lemma~\ref{consistent-marginals-implies-is-limit-of-marginals}. For $\mathsf{marg}\circ\mathsf{ext}=\mathrm{id}$, consistency telescopes to $P(\mathsf{approx}_k\circ\mathsf{extend}_n)(m_n)=m_k$ for $n\ge k$, whence $P(\mathsf{approx}_k)(\mathsf{ext}(\vec m))=m_k$. See App. B\ofext{}. 
\end{proof}

Theorem~\ref{mono-ket} is the probabilistic analogue of $\mathsf{Stream}(X)$ being the limit of its finite prefixes: a distribution over streams is exactly a coherent family of distributions over prefixes.

\subsubsection{Ionescu--Tulcea Processes}
We now prove a version of the Ionescu--Tulcea theorem \cite{kallenberg} from standard measure theory in $\omegaqbs$, which states that any family of marginals $m_n\in P(\mathsf{List}_n(X))$ such that $m_{n+1}$ extends $m_n$ along a transition kernel can be uniquely extended to a stochastic process with the corresponding marginals.

Define the sub-$\omega$qbs of kernel-generated marginals:
\begin{align*}
 \mathsf{ITMarginals}(X):=\{& (m_n)_n\in \textstyle\prod_{n\geq 1} P(X^n)
   \mid \exists\, c_n \in P(X)^{X^n}.\\
    &m_{n+1} = m_n\triangleright \lambda \vec{y}.\,
      c_n(\vec{y})\triangleright\lambda z.\,\eta(\vec{y}, z)\}
\end{align*}
Write $\iota_n : X^n\hookrightarrow \mathsf{List}_n(X)$ for the
total-list inclusion.
Define the $\omega$qbs of Ionescu--Tulcea processes, $\mathsf{ITProc}(X) := \mathsf{ext}\{(P(\iota_n)(m_n))_n \mid
(m_n)_n\in\mathsf{ITMarginals}(X)\}$.
\begin{theorem}[Ionescu--Tulcea for $\omegaqbs$]
\label{ket-for-ionescutulcea}
We have an isomorphism
  \[
    \mathsf{marg}\colon \mathsf{ITProc}(X)\ \xrightarrow{\;\cong\;}\ \mathsf{ITMarginals}(X), \qquad \mathsf{marg}^{-1}=\mathsf{ext}.
  \]
\end{theorem}
\begin{proof}
    For all $m\in \mathsf{ITProc}(X)$, $\mathsf{marg}(m)\in \mathsf{ITMarginals}(X)$, and for all $\vec{m}\in \mathsf{ITMarginals}(X)$, $\mathsf{ext}(\vec{m})\in \mathsf{ITProc}(X)$. The fact that $\mathsf{marg}$ and $\mathsf{ext}$ are inverses of each other follows from Theorem~\ref{mono-ket}.
\end{proof}

\subsection{Discrete-Time Processes as Random Streams}
\label{section:omegaqbs-examples}

Theorem~\ref{ket-for-ionescutulcea} allows us to build a variety of discrete-time Ionescu--Tulcea stochastic processes in $\omegaqbs$. Each of the processes below is constructed recursively (as a sup of finite approximants) and then shown to be the unique solution of a guarded equation, proved directly from Theorem~\ref{ket-for-ionescutulcea} (independently of \S\ref{subsec:finalcoalgebra}); \S\ref{subsec:finalcoalgebra} then identifies these uniqueness results (Propositions~\ref{iid-uniqueness},
\ref{prod-uniqueness}, \ref{markov-uniqueness}) as instances of a
general coinduction principle (Theorem~\ref{finalcoalgebra}).

\subsubsection{I.i.d.\ Sequences}
We begin with the running example, i.i.d.\ sequences. The $n$-th marginal of an i.i.d.\ sequence of $p\in P(X)$ draws $n$ independent samples from $p$:
\begin{align*}
    &\mathsf{iid}_n : P(X)\rightarrow P(\mathsf{List}_n(X)),\qquad \mathsf{iid}_1(p) := p, \qquad \mathsf{iid}_{n+1}(p) := \mathsf{iid}_n(p)\triangleright \lambda l. p\triangleright \lambda y. \eta(l,y)
\end{align*}

The i.i.d.\ marginals are generated by the constant kernel $c_n:=\lambda l.\,p : X^n\rightarrow PX$: the recursion for $\mathsf{iid}_{n+1}$ is the step in the definition of $\mathsf{ITMarginals}$, so $(\mathsf{iid}_n(p))_n \in \mathsf{ITMarginals}(X)$ for all $p\in P(X)$. Define the i.i.d.\ sequence morphism $\mathsf{iid}:P(X)\rightarrow P(\mathsf{Stream}(X))$: $$\mathsf{iid} := \sup_{n\ge 1} P(\mathsf{extend}_n)\circ\mathsf{iid}_n$$ so that $\mathsf{iid}(p)$ has marginals $P(\mathsf{approx}_n)(\mathsf{iid}(p)) = \mathsf{iid}_n(p)$. Hence $\mathsf{iid}(p)\in \mathsf{ITProc}(X)$, the constant-kernel case of Ionescu--Tulcea processes.

\begin{proposition}[Uniqueness of i.i.d]
\label{iid-uniqueness}
    Suppose $m\in P(\mathsf{Stream}(X))$, and there exists $p\in PX$ such that $m= p\triangleright \lambda x.m\triangleright \lambda s. \eta(x,s)$. Then $m=\mathsf{iid}(p)$.
\end{proposition}
\begin{proof}[Proof sketch]
Unrolling the guarded equation $n$ times gives $P(\mathsf{approx}_n)(m)=p^{n\otimes}$, so $m\in\mathsf{ITProc}(X)$ with the same marginals as $\mathsf{iid}(p)$; the claim then follows from Thm.~\ref{ket-for-ionescutulcea} (See Appendix B\ofext{}.)
\end{proof}

\subsubsection{Product Measures and Markov Chains}
\label{subsec:prod}
\label{subsec:markov}

Two further processes follow the same pattern: the finite marginals, the supremum along $\mathsf{extend}_n$, and a characterising guarded equation. The constructions are deferred to App. B\ofext{}. \emph{Product measures} turn a stream of distributions into a random stream, $\mathsf{prod}:\mathsf{Stream}(P(X))\rightarrow P(\mathsf{Stream}(X))$, with $\mathsf{prod}(s)\in\mathsf{ITProc}(X)$ for every $s\in P(X)^{\mathbb N}$; \emph{Markov chains} advance a start state by one transition per step, $\mathsf{markov}:P(X)^X\rightarrow P(\mathsf{Stream}(X))^X$, with $\mathsf{markov}(t)(b)\in\mathsf{ITProc}(X)$. They are the unique morphisms satisfying their guarded equations:

\begin{proposition}[Uniqueness of product measures]
\label{prod-uniqueness}
    Let $q: \mathsf{Stream}(P(X))\rightarrow  P(\mathsf{Stream}(X))$ satisfy, for all~$n$,
    \[q(p_1,\dots,p_n,\bot) = P(\mathsf{extend}_n) (p_1\otimes \cdots \otimes p_n),\qquad q(p_1,p_2,\dots) = p_1\triangleright \lambda x.\, q(p_2,\dots)\triangleright \lambda s.\, \eta(x,s).\]
    Then $q=\mathsf{prod}$.
\end{proposition}

\begin{proposition}[Uniqueness of Markov chains]
\label{markov-uniqueness}
    Suppose $m: P(X)^X\rightarrow P(\mathsf{Stream}(X))^X$ such that $m(t)(b) = t(b)\triangleright \lambda y. m(t)(y)\triangleright \lambda s. \eta(b,s)$. Then $m= \mathsf{markov}$.
\end{proposition}

The proofs of Propositions \ref{prod-uniqueness}, \ref{markov-uniqueness} follow the pattern of Proposition~\ref{iid-uniqueness}: unroll the equation to read off the marginals, then apply Theorem~\ref{ket-for-ionescutulcea}.

Both $\mathsf{prod}$ and $\mathsf{markov}$ apply over any state space. In Sections~\ref{sec:brownian} and~\ref{sec:sde} we instantiate $\mathsf{prod}$ at function spaces for Brownian motion and stochastic differential equations, and in \S\ref{sec:sdp} we instantiate $\mathsf{markov}$ for switching diffusions.

\subsection{Main Result II: Coinduction for Random Streams}
\label{subsec:finalcoalgebra}

The second and central result is a coinduction principle: $\mathsf{Stream}(X)$ is the final $(X\times-)_\bot$-coalgebra in $\mathsf{Kleisli}(P)$ (Theorem~\ref{finalcoalgebra}). The uniqueness results of \S\ref{section:omegaqbs-examples} are its instances: the running example $\mathsf{iid}(p)$ is the unique solution of $m = p\triangleright \lambda x.\, m\triangleright \lambda s.\,\eta(x,s)$ (Proposition~\ref{iid-uniqueness}), and Propositions~\ref{prod-uniqueness} and~\ref{markov-uniqueness} likewise. Categorically, the finality of $\mathsf{Stream}(X)$ in $\omegaqbs$ survives the passage to $\mathsf{Kleisli}(P)$.

For an endofunctor $G$ on a category $\mathcal C$, a \emph{$G$-coalgebra} is a morphism $c:A\rightarrow G(A)$: a one-step behaviour. A coalgebra morphism $(A,c)\rightarrow (B,d)$ is $h:A\rightarrow B$ such that $d\circ h = G(h) \circ c$. A coalgebra is \emph{final} if it admits exactly one morphism from every coalgebra: finality is definition by corecursion, and its uniqueness clause is the coinduction principle we are after~\cite{rutten}. For the theorem to be well-posed, we lift $(X\times -)_\bot$ to an endofunctor on $\mathsf{Kleisli}(P)$, by $A\mapsto (X\times A)_\bot$ on objects, and $f\mapsto \bar f$ where $\bar f(\bot):= \eta(\bot)$, $\bar f(x,a) := f(a)\triangleright \lambda b.\, \eta(x,b)$ on morphisms. This lifting follows from the fact that $(X\times -)_\bot$ carries a distributive law $\lambda : (X\times P(-))_\bot\Rightarrow P((X\times -)_\bot)$~\cite{mulry1994lifting,hasuojacobssokolova2007}, which is a coherent way of pushing randomness out of a constructor: a pair of a value and a random tail becomes a random pair. Details are given in App. C\ofext{}.

\begin{theorem}[Coinduction for random streams]
\label{finalcoalgebra}
    For any $\omega$qbs $X$, $\mathsf{Stream}(X)$ is the final $(X\times-)_\bot$-coalgebra in $\mathsf{Kleisli}(P)$.
\end{theorem}
\begin{proof}[Proof sketch]
Existence: $\mathsf{final}(c):=\sup_n\mathsf{finalop}^n(\lambda c.\lambda a.\eta(\bot))$ is the least fixed point of the guarded operator $\mathsf{finalop}$ (App. B\ofext{}), and satisfies the coalgebra-morphism square. Uniqueness: any coalgebra morphism $d$ obeys the same depth-$n$ marginal recurrence as $\mathsf{final}(c)$, obtained by pushing $P(\mathsf{approx}_{n+1})$ through the coalgebra equation, so $\mathsf{marg}(d(a))=\mathsf{marg}(\mathsf{final}(c)(a))$ and Theorem~\ref{mono-ket} gives $d=\mathsf{final}(c)$. Details in App. B\ofext{}.
\end{proof}

\begin{figure}[!t]
\small
\centering
\begin{tikzcd}[column sep=huge, row sep=large]
A \arrow[r, dashed, "\exists !\, h"] \arrow[d, "c"'] &
\mathsf{Stream}(X) \arrow[d, "\cong"] \\
(X\times A)_\bot \arrow[r, "(X\times h)_\bot"'] &
(X\times\mathsf{Stream}(X))_\bot
\end{tikzcd}
\caption{Theorem~\ref{finalcoalgebra}: every coalgebra $c$ in $\mathsf{Kleisli}(P)$ admits a unique $h$ making the square commute in $\mathsf{Kleisli}(P)$.}
\end{figure}
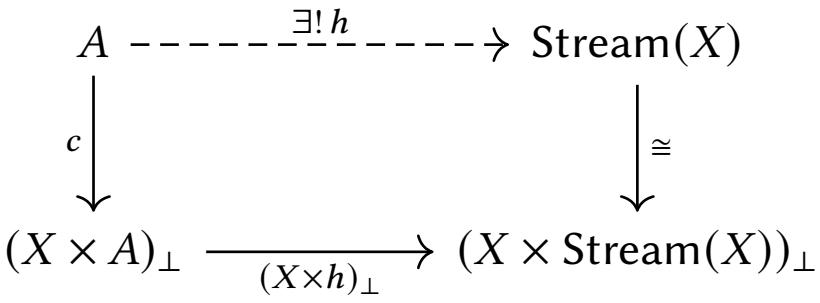

\subsection{Beyond Streams: Locally Continuous Functors and Random Trees}
\label{subsec:general}

The extension theorem (Theorem~\ref{mono-ket}) and final coalgebra result (Theorem~\ref{finalcoalgebra}) are stated for the functor $(X\times -)_\bot$, but the argument uses only that $\mathsf{Stream}(X)$ is the bilimit of a chain of finite approximations and that $P$ is continuous. This is the probabilistic, $\omegaqbs$-specific instance of the general phenomenon that infinite behaviours by finality are recovered by amalgamating coherent finite approximations~\cite{peressotti2025infinite}. We now record the general statement for lifted locally continuous functors $F:\omegaqbs\rightarrow \omegaqbs$ and defer proofs to App. B\ofext{}.

A functor $F:\omegaqbs\to\omegaqbs$ is \emph{locally continuous} if its action on morphisms is Scott-continuous: $F(\sup_n f_n) = \sup_n F(f_n)$ for $\omega$-chains in the pointwise order. Call $F$ \emph{lifted} if $F=(G(-))_\bot$ for a locally continuous $G:\omegaqbs \to \omegaqbs$

Let $F:\omegaqbs\to\omegaqbs$ be lifted and locally continuous. Then each $F(D_n)$ has a least element and the chain below is a chain of embedding--projection pairs; its bilimit is a canonical fixed point $\alpha : F(\mu F)\cong \mu F$.
\[
  D_0:=\{\bot\},\qquad D_{n+1}:=F(D_n),\qquad
  e_n:D_n\rightleftarrows D_{n+1}:p_n\quad(p_n\circ e_n=\mathrm{id},\ e_n\circ p_n\le\mathrm{id}),
\]
We have cone morphisms $\mathsf{extend}_n:D_n\to\mu F$ and $\mathsf{approx}_n:\mu F\to D_n$. Set $\pi_n:=\mathsf{extend}_n\circ\mathsf{approx}_n$ and $\rho_n:=\mathsf{approx}_n\circ\mathsf{extend}_{n+1}$. Read $e_n$ and $p_n$ as inclusion and truncation: $D_n$ sits inside $D_{n+1}$ as its depth-$n$ approximants, where truncating an included element recovers it, and including a truncation only loses definedness. The bilimit $\mu F$ is the space whose every element is the supremum of its truncations, $\sup_n \pi_n = \mathrm{id}$.

For $m\in P(\mu F)$ put $\mathsf{marg}(m):=(P(\mathsf{approx}_n)(m))_n$, and for a family $(m_n)_n\in\prod_n P(D_n)$ put $\mathsf{ext}((m_n)):=\sup_n P(\mathsf{extend}_n)(m_n)$ when the supremum exists. Let
\[
  \mathsf{Cons}(\mu F):=\Bigl\{(m_n)_n\in\textstyle\prod_n P(D_n)\ \Bigm|\
    \forall n.\ P(p_n)(m_{n+1})=m_n\Bigr\}.
\]

\begin{theorem}[Extension theorem for lifted functors]\label{thm:ext-app}
For every lifted locally continuous $F:\omegaqbs\to\omegaqbs$, $\mathsf{marg}:P(\mu F)\xrightarrow{\ \cong\ }\mathsf{Cons}(\mu F)$ is an isomorphism of $\omega$qbses, with inverse $\mathsf{ext}$.
\end{theorem}

If $F$ moreover has a distributive law over $P$, $F$ lifts to a functor $\bar F : \mathsf{Kleisli}(P)\rightarrow \mathsf{Kleisli}(P)$~\cite{hasuojacobssokolova2007}, and the finality result carries over as well. Write $\mathcal{J}:\omegaqbs\rightarrow \mathsf{Kleisli}(P)$ for the inclusion functor.

\begin{theorem}[Coinduction for lifted functors]
\label{thm:final-app}
Let $F:\omegaqbs\to\omegaqbs$ be lifted locally continuous and equipped with a distributive law $\lambda:FP\Rightarrow PF$. Then $(\mu F,\mathcal J(\mathsf{out}))$ is the final $\bar F$-coalgebra in $\mathsf{Kleisli}(P)$.
\end{theorem}

In particular, the generalised results above allow us to define tree-like stochastic processes such as branching processes in $\omegaqbs$.

\begin{example}[Galton--Watson branching processes]
\label{ex:galtonwatson}
Consider $F_X(A) := \bigl(X\times \coprod_{k\ge0}A^k\bigr)_\bot$, so that $\mathsf{Tree}(X):=\mu(F_X)$ is the space of partial and infinite finitely-branching trees with $X$-labelled nodes. $F_X$ is locally continuous and carries a distributive law over $P$, assembled from the strength of $P$ (finite products, as in App. C\ofext{}) together with the evident laws for countable coproducts and lifting; hence Theorems~\ref{thm:ext-app} and~\ref{thm:final-app} apply.

Given an offspring kernel $t : X\rightarrow P(\coprod_{k\ge0}X^k)$, sending a particle's state to a random tuple of offspring states, the associated branching process is the tree analogue of $\mathsf{markov}$ (\S\ref{subsec:markov}): by finality (Theorem~\ref{thm:final-app}) it is the unique solution of the guarded equation
\begin{align*}
    &\mathsf{galtonwatson}(t)(x)\ =\ t(x) \triangleright\lambda (x_1,\dots,x_k).\\
    &\qquad \Bigl(\textstyle\bigotimes_{i=1}^{k}\mathsf{galtonwatson}(t)(x_i)\Bigr)
    \triangleright \lambda (s_1,\dots,s_k).\ \eta\bigl(x,(s_1,\dots,s_k)\bigr).
\end{align*}
The empty tuple ($k=0$) indicates extinction of that line. Taking $X=1$, so that $t$ is a distribution on offspring counts, recovers the classical Galton--Watson process~\cite{kallenberg}.
\end{example}

\begin{example}[Rose trees with potentially infinite depth and width]
    Consider $F_X(A) := (X\times \mathsf{Stream}(A))_\bot$. $F_X$ is locally continuous, and moreover it holds a distributive law over $P$ via $\mathsf{prod}: \mathsf{Stream}(P(A))\rightarrow P(\mathsf{Stream}(A))$ from \S\ref{section:omegaqbs-examples}, by Proposition~\ref{prod-distributive-law} (proof deferred to App. B\ofext{}). $\mu(F_X)$ denotes the space of rose trees with potentially infinite depth or width.
    \begin{proposition}[Naturality of $\mathsf{prod}$]
    \label{prod-distributive-law}
        For all $f:A\rightarrow B$, $$\mathsf{prod}\circ\mathsf{Stream}(Pf)=P(\mathsf{Stream}(f))\circ \mathsf{prod}$$
    \end{proposition}
\end{example}

\begin{example}[Non-example]
\label{nonexample-functor}

For $F(X) := X^{\mathbb N}$, there is no distributive law $\lambda : FP\Rightarrow PF$ that restricts to the countable product on $\Omega$, i.e.\ with $\lambda_\Omega ((u_n)_n)=[\mathrm{id}^\mathbb{N}, \mathbb U^{\mathbb N}]$ where $u=[\mathrm{id}, \mathbb U]$, the value any law modelling i.i.d.\ sampling must take at the seed space. The obstruction is that naturality applied to the two representatives $\alpha,\beta$ of a single measure from Theorem~\ref{qbscounterex} (\S\ref{sec:alternative-semantics}) forces $\lambda$ to take two different values at one argument; the computation is in App. B\ofext{}.
    
\end{example}

\subsection{Applications: Continuous-Time Processes as Random Streams of Functions}
\label{sec:applications-random-streams-of-functions}

$\omegaqbs$ being Cartesian closed, the monad $P$ supports random streams over function spaces such as $\mathbb R^{[0,T]}$ on a time interval $[0,T]$, and the constructions of Sections~\ref{section:omegaqbs-examples} and~\ref{subsec:general} instantiate there. Continuous-time processes arise in three ways:
\begin{enumerate}
    \item as \emph{refinement streams}, via $\mathsf{prod}$: refining a single path, as in L\'evy's construction of Brownian motion (\S\ref{sec:brownian}), or refining a discretisation mesh, as in Euler--Maruyama schemes for stochastic differential equations (\S\ref{sec:sde});
    \item as \emph{Markov chains of functions}, via $\mathsf{markov}$: each state a path segment, the trajectory recovered by concatenation, as for switching diffusions (\S\ref{sec:sdp});
    \item as \emph{random trees of functions}, via the branching pattern of Example~\ref{ex:galtonwatson}: each node a particle's trajectory, as for branching Brownian motion (\S\ref{sec:bbm}).
\end{enumerate}

\begin{figure}[!t]
\small
\centering
\begin{tikzpicture}[x=1mm, y=1mm, font=\footnotesize,
  cell/.style={rounded corners=1mm, draw, thin},
  thumb/.style={thick, line join=round},
  mode/.style={thick, dashed},
  st/.style={->, thin}]

\node[align=left, anchor=west] at (0,6.5)
  {\textbf{bmseq} (\S3.6.1)\\[-1pt] corrections, summed};
\begin{scope}[shift={(34,0)}]
  \draw[cell] (0,0) rectangle (14,13);
  \draw[thumb] (1,2) -- (7,9) -- (13,2);
\end{scope}
\draw[st] (48.5,6.5) -- (51.5,6.5);
\begin{scope}[shift={(52,0)}]
  \draw[cell] (0,0) rectangle (14,13);
  \draw[thumb] (1,2) -- (4,7) -- (7,2) -- (10,7) -- (13,2);
\end{scope}
\draw[st] (66.5,6.5) -- (69.5,6.5);
\begin{scope}[shift={(70,0)}]
  \draw[cell] (0,0) rectangle (14,13);
  \draw[thumb] (1,2) -- (2.5,5.5) -- (4,2) -- (5.5,5.5) -- (7,2)
             -- (8.5,5.5) -- (10,2) -- (11.5,5.5) -- (13,2);
\end{scope}
\node at (87.5,6.5) {$\cdots$};
\draw[st] (90,6.5) -- (94,6.5);
\begin{scope}[shift={(95,0)}]
  \draw[cell] (0,0) rectangle (36,13);
  \draw[thumb] plot coordinates
    {(2,3) (5,5) (8,4.5) (11,7) (14,6) (17,8.5) (20,7.5) (23,9)
     (26,8) (29,9.5) (32,9) (34,10)};
  \node[anchor=west] at (0,-3.5) {$\sum_n \varphi_n$: a Brownian path};
\end{scope}

\begin{scope}[shift={(0,-28)}]
\node[align=left, anchor=west] at (0,6.5)
  {\textbf{sdeseq} (\S3.6.2)\\[-1pt] approximants, refined};
\begin{scope}[shift={(34,0)}]
  \draw[cell] (0,0) rectangle (14,13);
  \draw[thumb] (1,2) -- (7,10) -- (13,6);
\end{scope}
\draw[st] (48.5,6.5) -- (51.5,6.5);
\begin{scope}[shift={(52,0)}]
  \draw[cell] (0,0) rectangle (14,13);
  \draw[thumb] (1,2) -- (4,6) -- (7,8) -- (10,5.5) -- (13,6.5);
\end{scope}
\draw[st] (66.5,6.5) -- (69.5,6.5);
\begin{scope}[shift={(70,0)}]
  \draw[cell] (0,0) rectangle (14,13);
  \draw[thumb] (1,2) -- (2.5,4) -- (4,5.5) -- (5.5,7) -- (7,6.5)
             -- (8.5,5.5) -- (10,5) -- (11.5,6) -- (13,5.5);
\end{scope}
\node at (87.5,6.5) {$\cdots$};
\draw[st] (90,6.5) -- (94,6.5);
\begin{scope}[shift={(95,0)}]
  \draw[cell] (0,0) rectangle (36,13);
  \draw[thumb] plot coordinates
    {(2,3) (6,5) (10,7) (14,8) (18,7.5) (22,6.5) (26,7) (30,8) (34,7.5)};
  \node[anchor=west] at (0,-3.5) {$\lim_n \varphi_n$: the SDE solution};
\end{scope}
\end{scope}

\begin{scope}[shift={(0,-56)}]
\node[align=left, anchor=west] at (0,6.5)
  {\textbf{switching} (\S3.6.3)\\[-1pt] segments, concatenated};
\begin{scope}[shift={(34,0)}]
  \draw[cell] (0,0) rectangle (14,13);
  \draw[thumb] (1,6) -- (4,9) -- (7,7) -- (10,10) -- (13,8);
\end{scope}
\draw[st] (48.5,6.5) -- (51.5,6.5);
\begin{scope}[shift={(52,0)}]
  \draw[cell] (0,0) rectangle (14,13);
  \draw[mode] (1,8) -- (4,5) -- (7,6.5) -- (10,4) -- (13,5.5);
\end{scope}
\draw[st] (66.5,6.5) -- (69.5,6.5);
\begin{scope}[shift={(70,0)}]
  \draw[cell] (0,0) rectangle (14,13);
  \draw[thumb] (1,6) -- (4,8.5) -- (7,7) -- (10,9) -- (13,7.5);
\end{scope}
\node at (87.5,6.5) {$\cdots$};
\draw[st] (90,6.5) -- (94,6.5);
\begin{scope}[shift={(95,0)}]
  \draw[cell] (0,0) rectangle (36,13);
  \draw[thumb] (2,8) -- (5,10) -- (8,8.5) -- (11,10.5) -- (13,9.5);
  \draw[mode]  (13,9.5) -- (16,7) -- (19,8) -- (22,6) -- (25,7);
  \draw[thumb] (25,7) -- (28,9) -- (31,8) -- (34,9.5);
  \node[anchor=west] at (0,-3.5) {$\varphi_0\cdot\varphi_1\cdot\varphi_2\cdots$: one trajectory};
\end{scope}
\end{scope}
\end{tikzpicture}
\caption{Continuous-time processes as random streams of functions, in three idioms. Each $\varphi_n$ is a random function in $\mathbb{R}^{[0,T]}$; the stream assembles to the process by running sums (\S3.6.1), by convergence of successive approximants (\S3.6.2), or by concatenation of segments (\S3.6.3).}
\label{fig:stream-of-functions-idioms}
\end{figure}
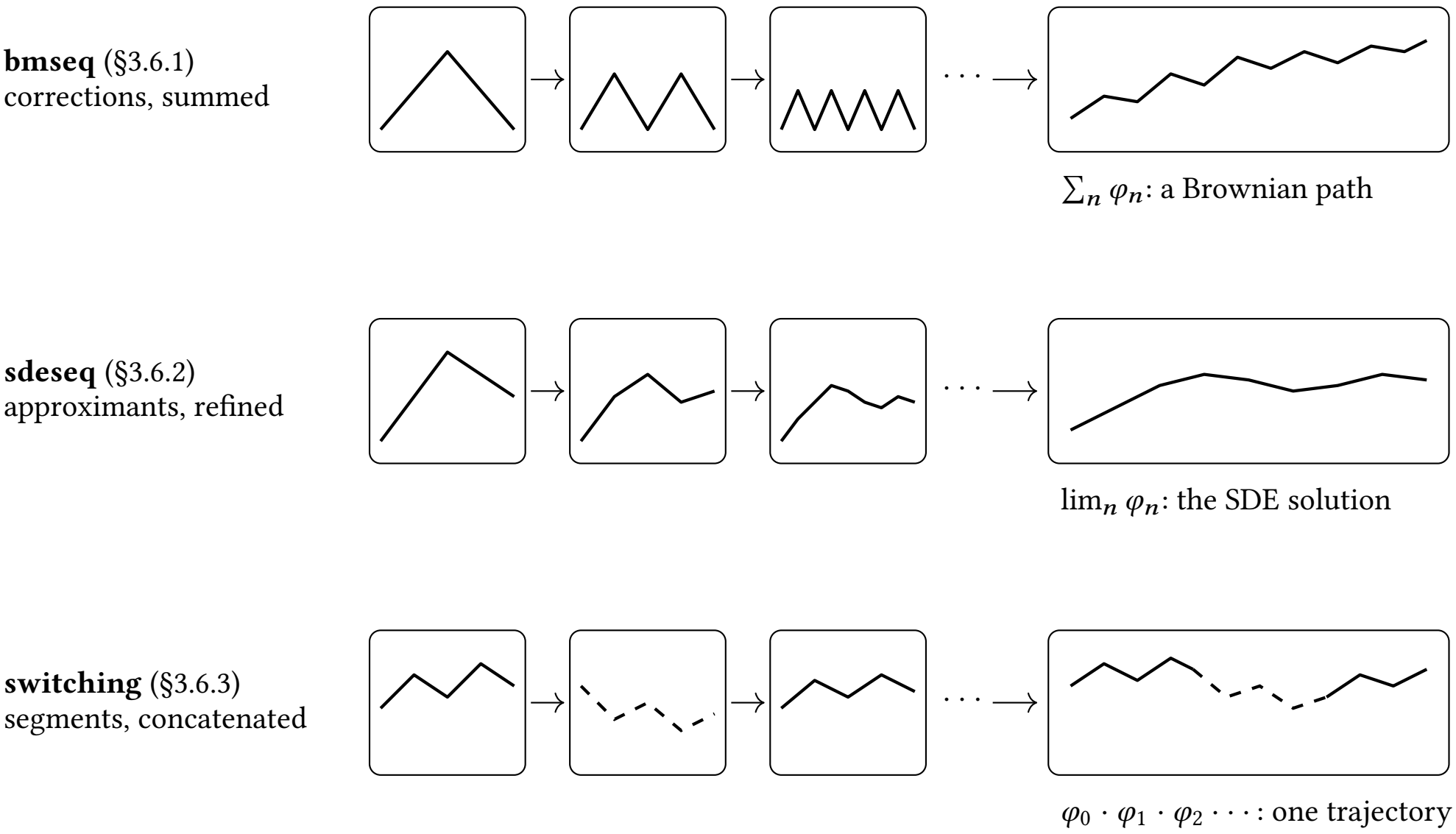

For the refinement streams, Propositions~\ref{prop:bm-cvg} and~\ref{prop:em-convergence} assert convergence in law, in a form that requires no measure-theoretic vocabulary to read: for every bounded observable $f$, continuous under pointwise convergence of paths, the expected value of $f$ under the $n$-th entry converges to its value under the limiting process. In every case the function-space structure is supplied by the ambient Cartesian-closed category, rather than handled by hand on a concretely chosen path space.

\subsubsection{Brownian Motion, by Path Refinement}
\label{sec:brownian}

\textit{Brownian motion} on $[0,T]$ is the process $(B_t)_{t\in[0,T]}$ with $B_0=0$, independent increments, and $B_t-B_s\sim\mathcal N(0,t-s)$ for $s<t$; its law is a distribution on the space of continuous functions. A domain-theoretic construction of this law is given in~\cite{bilokonedalat2014brownian}, over the interval domain; see \S\ref{sec:alternative-semantics}. L\'evy's construction realises this law as a uniform, almost-sure limit of piecewise-linear refinements along the dyadic grids $D^T_n := \{k2^{-n}\mid k\in\mathbb N\}\cap[0,T]$: a first stage $f_0$, the piecewise-linear interpolation of a random walk on the integer grid with independent $\mathsf{normal}(0,1)$ steps, then independent corrections $f_{n+1}$, piecewise linear on $D^T_{n+1}$ and vanishing on $D^T_n$, whose partial sums $f_0+\cdots+f_n$ converge to a Brownian path~\cite{Karatzas}.

We mirror this coinductively: $\mathsf{bmseq}\in P(\mathsf{Stream}(\mathbb R^{[0,T]}))$ is the infinite product measure of the corrections, post-composed with the running sum: an instance of $\mathsf{prod}$ (\S\ref{subsec:prod}) at a function space. Its $n$-th entry is distributed as the $n$-th L\'evy approximant, so almost every sample converges uniformly to a Brownian path (Figure~\ref{fig:bm}); Proposition~\ref{prop:bm-cvg} states the induced convergence of laws. Writing $\mathsf{interpolate}_n:\mathbb R^{D^T_n}\to\mathbb R^{[0,T]}$ for piecewise-linear interpolation, the first stage interpolates a standard random walk on the integer grid:
\begin{equation}
\label{eq:f0-for-bmseq}
      f_0 := \bigotimes_{k\in D^T_0,\,k\ge1}\mathsf{normal}(0,1)
  \ \triangleright\ \lambda (x_k)_k.\
  \eta\Bigl(\mathsf{interpolate}_0\bigl(k \mapsto
  \textstyle\sum_{i\le k} x_i\bigr)\Bigr),
\end{equation}

where $\mathsf{normal}(\mu,\sigma^2)$ denotes the normal distribution with mean $\mu$ and variance $\sigma^2$. Figure~\ref{fig:bm-in-omegaqbs} defines the refinement stages $f_{n+1}$ and assembles $\mathsf{bmseq}$ from them by $\mathsf{prod}$ and the running sum $\mathsf{incrementadd}:(f_0,f_1,\dots)\mapsto (f_0,\,f_0{+}f_1,\,f_0{+}f_1{+}f_2,\dots)$.

\begin{figure}[!t]
    \centering
    \small
    \begin{align*}
    &f_{n+1} \in P(\mathbb{R}^{[0,T]}), \qquad \qquad \mathsf{bmseq} \in P(\mathsf{Stream}(\mathbb{R}^{[0,T]}))\\
    &f_{n+1} := \bigotimes_{\frac{k}{2^{n+1}}\in D^T_{n+1}}\mathsf{normal}(0,2^{-(n+2)})\triangleright \lambda (x_r)_{r\in D^T_{n+1}}.\eta\left( \mathsf{interpolate}_{n+1}\left( \frac{k}{2^{n+1}} \mapsto \begin{cases}
        x_{\frac{k}{2^{n+1}}} &k\ \text{odd}\\
        0 &k\ \text{even}
    \end{cases} \right) \right)\\
    &\mathsf{bmseq} := P(\mathsf{incrementadd})(\mathsf{prod}((f_n)_{n\geq 0}))
\end{align*}
    \caption{$\mathsf{bmseq}$: the correction measures $f_n$ of Lévy's construction, combined into a random stream by $\mathsf{prod}$ and a running sum. The first stage $f_0$ is defined in the text (Equation~\ref{eq:f0-for-bmseq}); the display defines $f_{n+1}$ for $n\geq 0$.}
    \label{fig:bm-in-omegaqbs}
\end{figure}

Call a morphism $f:\mathbb{R}^{[0,T]}\rightarrow \mathbb{W}$ \emph{bounded continuous} if $\sup_{g\in \mathbb{R}^{[0,T]}}f(g)<\infty$ and $f(g_n)\to f(g)$ for any $g_n,g\in \mathbb{R}^{[0,T]}$ such that $g_n(t)\to g(t)$ for all $t\in [0,T]$. Bounded continuous observables are the standard test class for convergence in law: boundedness makes the dominated convergence theorem applicable, and continuity under pointwise convergence is the topology under which the piecewise-linear stages of L\'evy's construction converge to the Brownian path. Let $\pi_n: \mathsf{Stream}(\mathbb{R}^{[0,T]})\rightarrow(\mathbb{R}^{[0,T]})_\bot$ return the $n$-th element of a stream if it has length $\geq n$, and $\bot$ otherwise. 
For every morphism $f:\mathbb{R}^{[0,T]}\rightarrow \mathbb{W}$, define its lift $\tilde{f}:(\mathbb{R}^{[0,T]})_\bot\rightarrow \mathbb W$ by $\tilde{f}(\bot):= 0$, $\tilde{f}(g):= f(g)$.

\begin{proposition}[Convergence to Brownian motion]
\label{prop:bm-cvg}
    For every bounded continuous $f$, $P(\pi_n)(\mathsf{bmseq})(\tilde{f})\to\mathbb{E}[f(W)]$ as $n\to\infty$, where $W$ is the law of Brownian motion.
\end{proposition}
\noindent Proof deferred to App. B\ofext{}.

\subsubsection{Stochastic Differential Equations, by Mesh Refinement}
\label{sec:sde}

Here we construct a random stream of functions approximating the solution to a stochastic differential equation, reusing the construction $\mathsf{prod}$ from \S\ref{subsec:prod} on the function space $\mathbb{R}^{[0,T]}$, in the same idiom as L\'evy's construction (\S\ref{sec:brownian}).

A \textit{stochastic differential equation (SDE)} 
\begin{equation}
\label{sde-equation}
    dX_t \;=\; \beta(t, X_t)\,dt \;+\; \sigma(t, X_t)\,dB_t,
  \qquad X_0 = x_0
\end{equation}
specifies a process $X$ as a solution of the integral equation $X_t =x_0 + \int_0^t \beta(s, X_s)\,ds
        + \int_0^t \sigma(s, X_s)\,dB_s $, 
where the second integral is the It\^o integral against the Brownian path~\cite{Karatzas}. Read $\beta$ as the deterministic \emph{drift} (where the state is pushed) and $\sigma$ as the \emph{noise amplitude} (how strongly it is perturbed by the Brownian increments $dB_t$); a solution is a random path that locally follows the drift while accumulating scaled noise. When $\beta$ and $\sigma$ are Lipschitz with linear growth, Equation~\ref{sde-equation} has a unique strong solution, and a standard approximation scheme is the \textit{Euler--Maruyama} method~\cite{kloedenplaten1992}: for mesh $2^{-n}$, advance along the drift $\beta$ for time $2^{-n}$, then add a normal increment of variance $2^{-n}$ scaled by $\sigma$; as the mesh shrinks, the discretised processes converge to the solution.

The scheme is coinductive in exactly the sense of \S\ref{sec:brownian}: the solution is represented by a stream of random functions whose $n$-th entry is the discretisation at mesh $2^{-n}$. Figure~\ref{fig:sde-in-omegaqbs} defines the $n$-th approximant $\mathsf{em}_n$ and the random stream $\mathsf{sdeseq}$. The grid values $x^n_k$ are defined by primitive recursion from arithmetic and evaluation morphisms, so $\mathsf{em}_n$, and hence $\mathsf{sdeseq}$, is an $\omegaqbs$ morphism. An illustration of an approximation to an example SDE using this scheme implemented in LazyPPL is given in Figure~\ref{fig:illustrations-of-processes}. As the marginal law is exactly the law of the mesh-$2^{-n}$ Euler--Maruyama approximation, convergence holds at the level of laws.

\begin{figure}[!t]
\small
    \centering
\begin{align*}
&\mathsf{em}_n : \mathbb{R}\times \mathbb{R}^{[0,T]\times\mathbb{R}}
   \times \mathbb{R}^{[0,T]\times\mathbb{R}} \rightarrow P(\mathbb{R}^{[0,T]}),\qquad \mathsf{sdeseq} : \mathbb{R}\times \mathbb{R}^{[0,T]\times\mathbb{R}}
   \times \mathbb{R}^{[0,T]\times\mathbb{R}} \rightarrow P(\mathsf{Stream}(\mathbb{R}^{[0,T]}))\\
&\mathsf{em}_n(x_0,\sigma,\beta) :=
   \bigotimes_{\frac{k}{2^n}\in D^T_n,\ k\geq 1}\mathsf{normal}(0,2^{-n})
   \ \triangleright\ \lambda (z_k)_k.\
   \eta\!\left(\mathsf{interpolate}_n\!\left(\tfrac{k}{2^n}\mapsto x^n_k\right)\right)\\
&\qquad\text{where}\qquad  x^n_0 := x_0,\qquad
   x^n_{k+1} := x^n_k
   + \beta\!\left(\tfrac{k}{2^n}, x^n_k\right)\cdot 2^{-n}
   + \sigma\!\left(\tfrac{k}{2^n}, x^n_k\right)\cdot z_{k+1}\\
&\mathsf{sdeseq}(x_0,\sigma,\beta) :=
   \mathsf{prod}\bigl((\mathsf{em}_n(x_0,\sigma,\beta))_{n\geq 0}\bigr)
\end{align*}
    \caption{$\mathsf{sdeseq}$: Euler--Maruyama discretisations $\mathsf{em}_n$ per mesh $2^{-n}$, combined into a random stream by $\mathsf{prod}$.}
    \label{fig:sde-in-omegaqbs}
\end{figure}

\begin{proposition}[Euler--Maruyama convergence]
\label{prop:em-convergence}
    Suppose $\sigma,\beta \in \mathbb{R}^{[0,T]\times \mathbb{R}}$ are globally Lipschitz, continuous in time, and of linear growth. Then for every bounded continuous $f$, we have that $P(\pi_{n})(\mathsf{sdeseq}(x_0,\sigma,\beta))(\tilde f)\to\mathbb{E}[f(X)]$ as $n\to\infty$, where $X$ is the unique strong solution of the SDE Equation~\ref{sde-equation} on $[0,T]$.
\end{proposition}
\begin{proof}
    By construction the $n$-th marginal $P(\pi_n)(\mathsf{sdeseq}(x_0,\sigma,\beta)) = \mathsf{em}_{n-1}(x_0,\sigma,\beta)$ is the law of the Euler--Maruyama approximation $X^{(n)}$ at mesh $2^{-(n-1)}$. Under the hypotheses, $X^{(n)}\to X$ in $L^2$ uniformly on
    $[0,T]$~\cite[Theorem~10.2.2]{kloedenplaten1992} (linear interpolation
    contributes an error of the same order), hence uniformly in probability,
    and so $\mathbb{E}[f(X^{(n)})]\to\mathbb{E}[f(X)]$ for bounded continuous
    $f$ by dominated convergence along almost-surely convergent subsequences.
\end{proof}

\subsubsection{Switching Diffusion Processes, as a Markov Chain of Functions}
\label{sec:sdp}

The switching diffusion reuses two earlier constructions: the Markov morphism $\mathsf{markov}$ (\S\ref{subsec:markov}) over a function-space state, and the morphism $\mathsf{sdeseq}$ approximating solutions to SDEs (\S\ref{sec:sde}). A \emph{switching diffusion process} evolves as a diffusion process whose coefficients are indexed by a discrete mode; at a state-dependent rate the mode jumps, and the diffusion continues from its current position under the new coefficients~\cite{shao2015strongsolutionsstrongfeller}. It is a Markov chain whose state carries the current path segment, hence can be represented as a \emph{Markov chain of functions} in $\omegaqbs$.

Fix a countable set of modes $M$. On the hybrid state space $S:=[0,\infty]\times M\times\mathbb R^{[0,T]}$, where a state $(t, i, \varphi)$ represents the elapsed time $t$, current mode $i$, and current path segment $\varphi$, one switching step is the kernel $\mathsf{step}:S\to P(S)$, which races the integrated switching hazard along the current segment against a unit exponential, then samples a new mode and path segment using $\mathsf{em}_N$ from \S\ref{sec:sde} from the switch position; a race outlasting the time interval $[0,T]$ splices in a same-mode continuation, which is law-preserving by memorylessness of the exponential clock and the Markov property of the diffusion. Write $\mathsf{sde}_i(x_0):= \mathsf{em}_N(x_0,\sigma_i,\beta_i)$ for the Euler--Maruyama segment under mode $i$'s coefficients. The switching diffusion started from $(i_0, x_0)$ is then
\[
  \mathsf{sdp}(i_0,x_0):=\mathsf{sde}_{i_0}(x_0)\triangleright\lambda\varphi_0.\
  \mathsf{markov}(\mathsf{step})\bigl((0,i_0,\varphi_0)\bigr)\in
  P(\mathsf{Stream}(S)),
\]
and a morphism $\mathsf{glue}:\mathsf{Stream}(S)\to\mathbb{R}_\bot^{[0,\infty)}\times M_\bot^{[0,\infty)}$ concatenates the segments into the path and mode trajectories, almost surely total if the rates are uniformly bounded. The definitions of $\mathsf{step}$ and $\mathsf{glue}$ and the totality lemma are given in App. C.2\ofext{}.

\emph{Piecewise-deterministic Markov processes}~\cite{durmus2021piecewisedeterministicmarkovprocesses} are the special case in which the segments are deterministic ODE flows, so only the jumps are random.

\subsubsection{Branching Brownian Motion, as a Random Tree of Functions}
\label{sec:bbm}

\emph{Branching Brownian motion} (BBM) models a population of diffusing, reproducing particles~\cite{kallenberg}. A particle performs a Brownian motion; after an exponential lifetime it dies and is replaced by a random number of offspring, each starting from the parent's terminal position and evolving independently. It is naturally a \emph{random tree of functions}, a tree whose nodes carry the trajectory of one particle. We reuse the branching pattern of Example~\ref{ex:galtonwatson}, with nodes labelled by a segment duration and a path over~$[0,T]$:
\[
  F(A) := \Bigl(\bigl((0,T]\times\mathbb R^{[0,T]}\bigr)\times
          \textstyle\coprod_{k\ge0}A^{k}\Bigr)_\bot,
  \qquad
  \mathsf{BBMTree} := \mu A.\,F(A),
\]
with $F$ locally continuous and lifted to $\mathsf{Kleisli}(P)$ as in Example~\ref{ex:galtonwatson}, so Theorems~\ref{thm:ext-app}--\ref{thm:final-app} apply.

The branching kernel $\mathsf{branch}:\mathbb R\to P\Bigl(\bigl((0,T]\times\mathbb R^{[0,T]}\bigr)\times\textstyle\coprod_k\mathbb R^{k}\Bigr)$ samples a lifetime, a Brownian segment (a finite L\'evy approximant, \S\ref{sec:brownian}), and an offspring count, placing all children at the death position, with the same horizon splice as in \S\ref{sec:sdp}. Branching Brownian motion $\mathsf{bbm}$ is the unique solution of the $\mathsf{galtonwatson}$ equation for this kernel, by finality (Theorem~\ref{thm:final-app}). Offspring count $0$ gives extinction of a line; on survival the tree is infinite, accommodated by $\mu F$ exactly as infinite streams are by $\mathsf{Stream}(X)$. A guarded-recursive morphism $\mathsf{alive}_t$ reads off the positions of the particles alive at time $t$ (almost surely finitely many when the offspring mean is finite). The definitions of $\mathsf{branch}$ and $\mathsf{alive}_t$ are in App. C.3\ofext{}.

\paragraph{Scope of examples}
The examples of this section between them express a broad range of probabilistic models. Random streams give i.i.d.\ sequences, product measures, and Markov chains (\S\ref{section:omegaqbs-examples}), history-dependent kernels (Ionescu--Tulcea, \S\ref{sec:extensiontheorem}), and likewise exchangeable sequences and P\'olya urns~\cite{kallenberg}. Streams of functions realise continuous-time processes, by path refinement as for Brownian motion (\S\ref{sec:brownian}) or mesh refinement as for It\^o diffusions (\S\ref{sec:sde}); the same idioms cover Gaussian processes via Karhunen--Lo\`eve expansions and L\'evy processes via the L\'evy--It\^o decomposition~\cite{Karatzas,kallenberg}. Markov chains of functions give hybrid and function-valued dynamics: switching diffusions (\S\ref{sec:sdp}), piecewise-deterministic Markov processes~\cite{davis1984pdmp}, functional autoregressions, and time-stepped stochastic PDEs. Random trees of functions give Galton--Watson and multitype branching processes, probabilistic-grammar derivations, and branching Brownian motion (\S\ref{subsec:general}). Models with a section reference are carried out here; the rest fit the same idioms.

\section{Alternative Semantic Universes}
\label{sec:alternative-semantics}

We now substantiate Figure~\ref{fig:summarytable}: finality fails over $\textbf{Set}$ (Proposition~\ref{set-no-final-coalgebra}), and over $\textbf{Qbs}$ the i.i.d.\ construction is not even well-defined (Theorem~\ref{qbscounterex}). We briefly compare with $\textbf{Cpo}$, where our main theorems hold. 

\subsection{Meas and Sbs: Measure Theory Without Function Spaces}
\label{sec:alt-meas}
$\textbf{Meas}$, with the Giry monad~\cite{giry}, is the default universe of classical probability, with $\mathbb R$ native and kernels composing. However, $\textbf{Meas}$ is not Cartesian-closed~\cite{aumann}. 
Moreover, on arbitrary measurable spaces the Kolmogorov extension theorem fails: consistent marginal families need not extend, and extension theorems require either kernel-generated families (Ionescu--Tulcea) or standard-Borel hypotheses~\cite{kallenberg}. The full subcategory $\textbf{Sbs}$ repairs the second column: Kerstan and K\"onig's final coalgebras in the Kleisli category of the Giry monad live here~\cite{konigkerstan}. But it also shares the failure of no function spaces, as Aumann's counterexample is already about Borel spaces~\cite{aumann}.

\subsection{Set: No Final Coalgebra for Finite Distributions}

Let $D$ be the finite-support probability distribution monad on $\textbf{Set}$, and for a set $X$ let $F(A) := (X\times A)+1$ (the \textbf{Set}-analogue of $(X\times -)_\bot$), lifted to $\bar F$ on $\mathsf{Kleisli}(D)$ by the distributive law $\lambda(x,d). \sum_a d(a)\cdot \delta_{(x,a)}$, $\lambda \bot.\delta_\bot$. Let $\mathsf{Stream}(X):= \coprod_n (X^n\times \{\bot\})\sqcup X^\mathbb{N}$ with $\mathsf{out}: \mathsf{Stream}(X)\cong (X\times \mathsf{Stream}(X))+1$. Let $\eta$ be the unit of $D$.

\begin{proposition}[Failure of finality over \textbf{Set}]
\label{set-no-final-coalgebra}
For $X:=\{H,T\}$, $(\mathsf{Stream}(X), \eta\circ \mathsf{out})$ is not a final $\bar F$-coalgebra in $\mathsf{Kleisli}(D)$.
\end{proposition}
\begin{proof}[Proof sketch]
A fair-coin coalgebra $c(*):=\tfrac12\delta_{(H,*)}+\tfrac12\delta_{(T,*)}$ on the one-state space forces any mediating $h:\{*\}\to D(\mathsf{Stream}(X))$ to assign each length-$n$ cylinder mass $2^{-n}$, so every single stream is $h(*)$-null, which is impossible for a finitely supported distribution. (See App. B\ofext{}).
\end{proof}


\subsection{Qbs: Probability on $X^{\mathbb N}$ Is Not Determined by Finite Marginals}

$\textbf{Qbs}$ reconciles higher-order functions with continuous distributions~\cite{qbspaper} and supports a natural representation of $\mathbb R$, but carries no order structure, hence neither general recursion nor the partial values from which infinite random streams arise as limits. In fact, there is a quasi-Borel space with exactly one probability measure whose sequence space carries more than one, so no morphism can send a measure to its i.i.d.\ power (Theorem~\ref{qbscounterex}).

Recall that $\textbf{Qbs}$ has a strong probability monad $P$, where $P(X)=(M_X\times P(\Omega))/\sim$ where $(\alpha, \mu)\sim (\alpha', \mu')$ if and only if for all $f\in \textbf{Qbs}(X, [0,\infty))$, $\int (f\circ \alpha)d\mu = \int (f\circ \alpha')d\mu'$~\cite{qbspaper}. Write $[\alpha,\mu]$ for the equivalence class of $(\alpha,\mu)$.

\begin{theorem}[No i.i.d.\ construction in \textbf{Qbs}]
\label{qbscounterex}
    There exists a qbs $X$ such that there is no morphism $\mathsf{iid}:P(X)\rightarrow P(X^\mathbb{N})$ satisfying $\mathsf{iid}([\alpha, \mathbb U])= [\alpha^\mathbb{N}, \mathbb U^\mathbb{N}]$.
\end{theorem}
\begin{proof}[Proof sketch]
    Let $X$ have underlying set $\mathbb N$ and admissible random elements
    $$M_X := \{\alpha:\Omega\to\mathbb N \mid \exists\ \text{Borel}\ b:\Omega\to\mathbb N.\ \forall r\in\Omega.\ |\alpha(r)-b(r)|\le 1\},$$
    the maps that stay within distance one of some Borel map. The $\sigma$-algebra $\Sigma_{M_X}$ is trivial: any non-Borel subset of $\Omega$ can hide inside the unit slack between $\alpha$ and $b$, so no proper nonempty subset of $\mathbb N$ is measurable, and $P(X)$ is a single point. On $X^\mathbb{N}$, however, the event $\sup_n x_n=\infty$ is measurable, because the unit slack cannot change whether a supremum is infinite. For instance, take $\alpha := \lambda\omega.0$ and $\beta$ with geometric tails: the event has mass zero under $[\alpha^\mathbb{N}, \mathbb U^\mathbb{N}]$, the sequence being constantly $0$, and mass one under $[\beta^\mathbb{N}, \mathbb U^\mathbb{N}]$ by Borel--Cantelli; so $\mathsf{iid}$ would have to send the single point of $P(X)$ to two distinct values. Full details are in App. B\ofext{}.
\end{proof}

In $\textbf{Qbs}$ the two i.i.d.\ measures $[\alpha^\mathbb{N}, \mathbb U^\mathbb{N}]$ and $[\beta^\mathbb{N}, \mathbb U^\mathbb{N}]$ disagree although they share every finite marginal $[\alpha^n, \mathbb U^n]=[\beta^n, \mathbb U^n]$. Pushed forward along the inclusion $X^\mathbb{N}\hookrightarrow\mathsf{Stream}(X)$ in $\omegaqbs$, they become equal random streams, since Theorem~\ref{mono-ket} determines a random stream by its finite marginals. The counterexample is thus a foil to the extension theorem: without the order structure, finite marginals do not determine a distribution on $X^{\mathbb N}$; that is, the analogue of Theorem~\ref{mono-ket} fails in $\textbf{Qbs}$.

\paragraph{Remark.} Theorem~\ref{qbscounterex} is a counterexample to a claim in our early-ideas abstract for CALCO 2025.

\subsection{Cpo: Coinduction Holds, Over Interval Reals}
Theorems~\ref{thm:ext-app} and~\ref{thm:final-app} are not specific to $\omegaqbs$: the proofs only use that lifted locally continuous functors have canonical fixed points as bilimits of embedding--projection pairs, and that $P$ is a commutative, affine probability monad that is locally continuous, with Kleisli hom-posets pointed by $\lambda x.\eta(\bot)$. These are also available in $\textbf{Cpo}$: the commutative monad $V_m$ of minimal valuations~\cite{dcpoptymonad,jia2021commutative}, restricted to mass-one valuations, meets these hypotheses, so the extension theorem and the finality of $\mu F$ hold in the corresponding Kleisli category by the same arguments. 

\begin{theorem}[Coinduction in \textbf{Cpo}]
\label{finalcoalgebrathm-for-cpo}
For all $X\in \textbf{Cpo}$, $\mathsf{Stream}(X)$ is the final $(X\times -)_\bot$-coalgebra in $\mathsf{Kleisli}(V_m)$ (where $\mathsf{Stream}(X)$ is the corresponding bilimit in \textbf{Cpo}).
\end{theorem}
\begin{proof}[Proof note] Analogous to Theorem~\ref{finalcoalgebra}.\end{proof}

The theorems hold in both settings, and the random streams of functions of Sections~\ref{sec:brownian}--\ref{sec:sdp} have \textbf{Cpo} analogues. In $\omegaqbs$, $\omegaqbs(\mathbb R,\mathbb R)$ is \emph{exactly} the set of Borel measurable functions and distributions on $\mathbb R^{[0,T]}$ are distributions on actual real-valued paths, so the correctness statements of our examples ($\mathsf{bmseq}$ converges to the law of Brownian motion, $\mathsf{sdeseq}$ to the law of the SDE solution) are the classical statements, with the classical proofs imported unchanged. In $\textbf{Cpo}$ the corresponding hom-set $\textbf{Cpo}(\mathbf{I}\mathbb{R}_\bot,\mathbf{I}\mathbb{R}_\bot)$ is a different class of maps, the Scott-continuous maps on the interval domain, which model computation with partial information about a real; the classical reals appear as the maximal elements of $\mathbf{I}\mathbb{R}$, and classical measures relate to interval valuations through that embedding. The interval domain exposes the computational content of a real, and suits computability and exact real arithmetic; the standard-Borel line is the setting of classical measure theory. Our adequacy theorem (Theorem~\ref{adequacy}) equates operational and denotational laws, which are Borel measures, so we develop the theory where these laws live; in $\textbf{Cpo}$ the corresponding statements go through the interval-domain correspondence above.

\section{A Higher-Order Lazy Probabilistic Language}
\label{sec:language}

We now give a language in which the stochastic processes constructed by our main theorems (\S\ref{sec:stochastic-processes-in-omega}) can be written directly as recursive programs.  The language is a call-by-value computational metalanguage~\cite{moggi1991notions}: a higher-order functional calculus with sums, products, and iso-recursive types~\cite{fioreplotkin}, together with a commutative probability monad whose suspended computations form a thunk type $\mathsf{Prob}(A)$, where $\mathsf{thunk}$ and $\mathsf{force}$ are the value/computation maps in the sense of call-by-push-value~\cite{Levy2022Callbypushvalue}. Laziness here is a property of values, not of an on-demand evaluation strategy: the deterministic layer is non-strict (values $\bot$-padded, constructors lazy) and $\mathsf{thunk}$ suspends sampling, making recursive definitions of infinite random structures productive, in the idiom of LazyPPL~\cite{affinemonads}. The evaluators of \S\ref{sec:operationalsemantics} unfold eagerly to fuel depth; what laziness buys is that finite observations of infinite outputs succeed at finite fuel (Example~\ref{ex:0.5-example}).

The types and terms are in Figure~\ref{fig:thelanguage}. We write the syntactic-sugar recursive type $$\mathsf{Stream}(X):= \mu A. X\times A$$ which denotes the $\mathsf{Stream}(X)$ space under the denotational semantics operator $\llbracket -\rrbracket$, to be defined in \S\ref{sec:denotationalsemantics}. The typing rules distinguish \textit{deterministic} typing $\Gamma\vdash_d e:A$, for expressions that evaluate to a value, and \textit{probabilistic} typing $\Gamma\vdash_p t:A$, for terms that denote a probabilistic computation; the characteristic rules are those relating the two judgements and the suspension boundary (Figure~\ref{fig:key-typing}), the rest being standard (App. A\ofext{}).

\begin{figure}[!t]
    \centering
    \small
\begin{align*}
    & \mathsf{iid}: \mathsf{Prob}(A)\rightarrow  \mathsf{Prob}(\mathsf{Stream}(A)) \\
    &\mathsf{iid}(t) := \mu m. \mathsf{thunk}(\mathsf{do}\{x\leftarrow \mathsf{force}(t);\ s\leftarrow \mathsf{force}(m);\ \mathsf{return}(\mathsf{roll}(x,s))\})
\end{align*} 
    \caption{The running example as a program: $\mathsf{iid}$ transcribes its guarded equation (Proposition~\ref{iid-uniqueness}), with $\mathsf{thunk}$/$\mathsf{force}$ making the recursion productive.}
    \label{fig:iid-in-language}
\end{figure}

\begin{example}
    The running example of i.i.d.\ sequences becomes the program $\mathsf{iid}$ of Figure~\ref{fig:iid-in-language}: it transcribes the guarded equation $m = p\triangleright \lambda x. m \triangleright \lambda s. \eta(x,s)$, with $\mathsf{thunk}$ and $\mathsf{force}$ supplying the laziness that makes the recursion productive. $\mathsf{prod}$ and $\mathsf{markov}$ from \S\ref{sec:stochastic-processes-in-omega} can be written as the programs of Figure~\appref{fig:processes-in-language}{17} (App. A\ofext{}).
\end{example}

\paragraph{Remark.} The core calculus is deliberately minimal. We can add arithmetic and indeed any Borel function $\mathbb{R}^n\to\mathbb{R}$, as well as parameterised distributions such as $\mathsf{normal}(\mu,\sigma^2)$, interpreted by the corresponding $\omegaqbs$ morphisms. A concrete contrast with the interval-domain reals: equality $({=}):\mathbb R\times\mathbb R\to\mathsf{Bool}$ is Borel measurable and plays a role in Church's $\mathsf{DPmem}$~\cite{goodman2008church}, but extends to no Scott-continuous map on $\mathbf I\mathbb R_\bot\times\mathbf I\mathbb R_\bot$. With these primitives, the continuous-time constructions of Sections~\ref{sec:brownian}--\ref{sec:sdp} are programs in this guarded-recursion idiom. Conditioning is also omitted. Scoring calls for unnormalised measures, whose monad is not affine~\cite{affinemonads} and so does not support the Ionescu--Tulcea constructions of \S\ref{sec:extensiontheorem}; the interaction of conditioning with infinite lazy structures is a question we leave open.

\begin{figure}[!t]
\centering

\small
\begin{align*}
    \textit{Types:}\quad A,B ::=\ & \mathbb{Z}\mid \mathbb{R} \mid 1\mid \mathsf{Bool}\mid A\rightarrow B \mid \mathsf{Prob}(A) \mid A\times B \mid \textstyle\sum_{i\in I}A_i \mid \mu A.B\\
    \textit{Expressions:}\quad e ::=\ &x\mid * \mid \lambda x.e \mid e(e)\mid (e,e)\mid (i,e)\mid \pi_j(e) \mid \mathsf{case}\ e\ \mathsf{of}\ \{(i,x)\Rightarrow e_i\} \mid \mu x.e\mid \mathsf{roll}(e)\\
    &\mid\mathsf{case}\ e\ \mathsf{of}\ (x,y)\Rightarrow e\mid \mathsf{case}\ e\ \mathsf{of}\ \mathsf{roll}(x)\Rightarrow e \mid (>0.5) (t) \mid  \mathsf{thunk}(t)\\
    &\mid \bot \mid \mathsf{tt}\mid \mathsf{ff}\mid n\mid r\mid \mathsf{if}\ e\ \mathsf{then}\ e\ \mathsf{else}\ e\\
    \textit{Terms:}\quad  t,u::=&\ \mathsf{return}(e)\mid \mathsf{do}\{x\leftarrow t;\ u\} \mid \mathsf{flip}\mid \mathsf{uniform}\mid \mathsf{normal}\mid \mathsf{force}(e)
\end{align*}

\caption{The language: types, deterministic expressions, and probabilistic terms.}
\label{fig:thelanguage}
\end{figure}

\begin{figure}[!t]

\centering
\small
\begin{bprooftree}
\AxiomC{$\Gamma\vdash_d t:A$}
\UnaryInfC{$\Gamma\vdash_p \mathsf{return}(t):A$}
\end{bprooftree}\qquad
\begin{bprooftree}
\AxiomC{$\Gamma\vdash_p t:A,\quad \Gamma, x:A\vdash_p u:B$}
\UnaryInfC{$\Gamma\vdash_p \mathsf{do}\{x\leftarrow t;\ u\}: B$}
\end{bprooftree}
\vspace{6pt}

\begin{bprooftree}
\AxiomC{$\Gamma\vdash_p t:A$}
\UnaryInfC{$\Gamma\vdash_d \mathsf{thunk}(t):\mathsf{Prob}(A)$}
\end{bprooftree}\qquad
\begin{bprooftree}
\AxiomC{$\Gamma\vdash_d t:\mathsf{Prob}(A)$}
\UnaryInfC{$\Gamma\vdash_p \mathsf{force}(t):A$}
\end{bprooftree}\qquad
\begin{bprooftree}
\AxiomC{$\Gamma\vdash_p t:1$}
\UnaryInfC{$\Gamma\vdash_d (>0.5)(t):1$}
\end{bprooftree}

\caption{The characteristic typing rules: the two judgement forms ($\mathsf{return}$, $\mathsf{do}$), suspension ($\mathsf{thunk}$, $\mathsf{force}$), and the threshold $({>}0.5)$. $(>0.5)(t)$ evaluates to $*$ iff the termination probability of $t$ exceeds $\frac{1}{2}$ (Example~\ref{ex:0.5-example}). The sampling primitives $\mathsf{uniform}$, $\mathsf{normal}$, $\mathsf{flip}$, recursion $\mu x$, and the standard rules for the call-by-value core (sums, products, functions, iso-recursive types) are in App. A\ofext{}, Figure~\appref{fig:typingjudgements}{19}.}
\label{fig:key-typing}
\end{figure}

\paragraph{Evaluation strategy.} The language is call-by-value: Moggi's metalanguage discipline~\cite{moggi1991notions} aligns directly with the strong monad $P$, making adequacy (Theorem~\ref{adequacy}) a clean comparison of executions with denotations. The laziness that carries semantic content is the productive corecursion supplied by $\mathsf{thunk}$/$\mathsf{force}$, recovered as suprema of finite approximants. LazyPPL is call-by-need, but $\mathsf{Prob}(A)$ is a deterministic function of a seed tree, which our $\mathsf{run}_k$/$\mathsf{splitTree}$ semantics mirrors. Hence sharing affects efficiency, not the induced measures; a call-by-need presentation would buy no expressible processes or provable equations at the cost of explicit sharing in the operational semantics and adequacy proof.

\paragraph{General coinductive programs.}
The programs in Figure~\appref{fig:processes-in-language}{17} (App. A\ofext{}) instantiate one idiom: a coinductive probabilistic process is a $\mu$-recursive program guarded by $\mathsf{thunk}$, with $\mathsf{force}$ driving each unfolding. The idiom is not tied to streams. For binary branching with extinction, take $\mathsf{BinTree}(A):=\mu X.\,A\times(1+(X\times X))$ and an offspring kernel $t:A\rightarrow\mathsf{Prob}(1+(A\times A))$ that either kills the particle or produces two offspring; the branching process follows exactly as $\mathsf{markov}$ yields a chain (full definition given in App. A\ofext{}, Figure~\appref{fig:gw-process-full-defn}{18}):
\begin{align*}
&\mathsf{galtonwatson}:(A\rightarrow\mathsf{Prob}(1+(A\times A)))\rightarrow A\rightarrow\mathsf{Prob}(\mathsf{BinTree}(A))
\end{align*}
and any recursive type $\mu X.B$ carries its analogue. Because the operational semantics, denotational model, and adequacy theorem (\S\ref{sec:semantics}) are stated for arbitrary types and terms, every such program is automatically covered: the syntactic counterpart of the functor-generality of \S\ref{subsec:general}.

\section{Semantics and Adequacy}
\label{sec:semantics}

This section shows that the language computes the processes of \S\ref{sec:stochastic-processes-in-omega}. We give an operational semantics (\S\ref{sec:operationalsemantics}), which treats closed terms, and a denotational semantics in $\omegaqbs$ (\S\ref{sec:denotationalsemantics}), which treats open terms via environments. The adequacy theorem (\S\ref{sec:adequacy}) relates the two. Contextual equivalence uses closing contexts, and the fundamental lemma handles open terms by closing substitutions.

\subsection{Operational Semantics}
\label{sec:operationalsemantics}

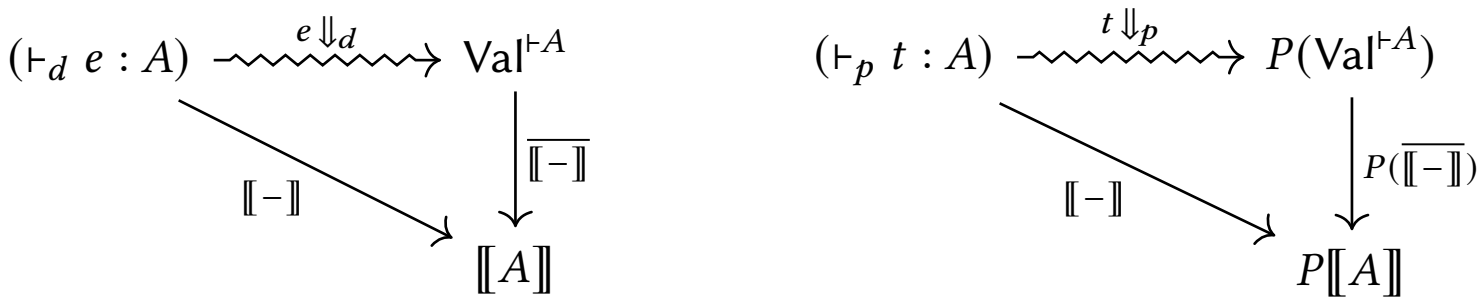
\begin{figure}[!t]
\small
    \centering
\[
\begin{tikzcd}[column sep=huge, row sep=large]
(\vdash_d e : A) \arrow[r, rightsquigarrow, "e\,\Downarrow_d"]
                 \arrow[dr, "\llbracket - \rrbracket"'] &
\mathsf{Val}^{\vdash A} \arrow[d, "\overline{\llbracket - \rrbracket}"] \\
& \llbracket A \rrbracket
\end{tikzcd}
\qquad\qquad
\begin{tikzcd}[column sep=huge, row sep=large]
(\vdash_p t : A) \arrow[r, rightsquigarrow, "t\,\Downarrow_p"]
                 \arrow[dr, "\llbracket - \rrbracket"'] &
P(\mathsf{Val}^{\vdash A}) \arrow[d, "P(\overline{\llbracket - \rrbracket})"] \\
& P\llbracket A \rrbracket
\end{tikzcd}
\]
    \caption{Operational and denotational semantics, schematically.}
    \label{fig:operational-and-denotational-semantics}
\end{figure}

The value spaces constructed here carry an $\omegaqbs$ structure: soundness and the logical relation for adequacy (\S\ref{sec:adequacy}) are stated at all types, so the operational side must live where the denotations do; concretely, $\overline{\llbracket - \rrbracket}: \mathsf{Val}^{\vdash A}\rightarrow \llbracket A\rrbracket$ must be an $\omegaqbs$ morphism, and $t\Downarrow_p$ a measure on values, compared with $\llbracket t \rrbracket \in P\llbracket A \rrbracket $ type by type. This is illustrated in Figure~\ref{fig:operational-and-denotational-semantics}. The order supplies the suprema; the qbs structure supplies the measures; hence $\mathsf{Val}^{\vdash A}$ must be an $\omegaqbs$. This differs from~\cite{V_k_r_2019}, where the $\omega$cpo structure lives on the distributions themselves, and their monad is subprobability-like. Ours is probability (mass one, Proposition~\ref{affinity}), so the order must live on values instead, with mass migrating up the definedness order; subdistributions over unordered values would yield a finite-trace semantics (\S\ref{sec:related}).

\subsubsection{Operationally Defined Value Spaces}
\label{sec:value-spaces}

We build the $\omega$qbs of values $\mathsf{Val}^{\vdash A}$ entirely within the operational semantics, without any reference to the denotational interpretation $\llbracket -\rrbracket$ of \S\ref{sec:denotationalsemantics}. Consequently $\llbracket -\rrbracket:\mathsf{Val}^{\vdash A}\rightarrow \llbracket A\rrbracket$ relates two independently defined $\omega$qbses, and the adequacy theorem (Theorem~\ref{adequacy}) is a genuine comparison of the operational and denotational semantics rather than a tautology.

Let $V_A$ denote the finite closed values of type $A$, defined by induction on the typing judgment:
\[
  v ::= \bot \mid * \mid \mathsf{tt}\mid \mathsf{ff}\mid n \mid r \mid (v,v) \mid (i,v) \mid \mathsf{roll}(v)
      \mid \lambda x.e \mid \mathsf{thunk}(t).
\]
We equip each $V_A$ a preorder $\sqsubseteq_A$ and random elements $M_A \subseteq (\Omega \to V_A)$, then quotient and complete to obtain $\mathsf{Val}^{\vdash A}$.

\paragraph{Contexts and embedded values.}
A \emph{value context} $C$ is an expression or term with finitely many holes $\square_1,\dots,\square_m$, each occurring at a value position and annotated with a type $C_i$. We write $C[v_1,\dots,v_m]$ for the result of plugging $v_i \in V_{C_i}$ into $\square_i$. Every expression or term arises as $C[\vec v]$ for some context and embedded values (possibly with $m=0$).

\paragraph{Prestructures.}
An \emph{$\omega$qbs prestructure} on the value grammar is a family $\rho = (R_A, M_A)_A$ with $R_A \subseteq V_A \times V_A$ and $M_A \subseteq (\Omega \to V_A)$, the raw material of an $\omega$qbs structure on each $V_A$: a would-be order and a would-be set of random elements.
A prestructure $(R_A, M_A)_A$ is \emph{admissible} if for every $A$:
\begin{enumerate}
\item $R_A$ is reflexive and $(\bot, v) \in R_A$ for all $v \in V_A$;
\item $M_A$ contains the constant maps and is closed under precomposition with measurable $\phi : \Omega \to \Omega$ and under countable gluing along measurable partitions of $\Omega$.
\end{enumerate}
Admissible prestructures, ordered by componentwise inclusion, are closed under
arbitrary intersections and thus form a complete lattice $\mathcal{L}$.

Define $\Theta : \mathcal{L} \to \mathcal{L}$ on admissible prestructures, $\Theta(\rho) = (R'_A, M'_A)_A$, by structural recursion on types. At the data types ($1$, $\mathbb Z$, $\mathbb R$, products, sums, $\mu X.B$) the clauses are the expected ones: $R'_A$ relates $\bot$ to everything and defined values componentwise, and $M'_A$ consists of Borel random elements, glued componentwise along countable measurable partitions of $\Omega$. The characteristic clauses are at function and suspension types, where syntactic values are compared through their \emph{value contexts}:
\[
\begin{aligned}
R'_{A\to B}
  &:= \{(\bot,v)\} \cup \{(\lambda y.C[\vec v],\ \lambda y.C[\vec v\,']) \mid
       C \text{ a value context},\ (v_i,v_i')\in R_{C_i}\}\\
R'_{\mathsf{Prob}(A)}
  &:= \{(\bot,v)\} \cup \{(\mathsf{thunk}\,C[\vec v],\ \mathsf{thunk}\,C[\vec v\,']) \mid
       C \text{ a value context},\ (v_i,v_i')\in R_{C_i}\}
\end{aligned}
\]
The remaining clauses are given in full in App. A\ofext{},
Figure~\appref{fig:theta-transformer}{20}.

\begin{lemma}\label{lem:theta-tarski}
$\Theta$ is monotone and preserves admissibility. Hence we obtain $(\sqsubseteq_A, M_A)_A := \mathrm{lfp}\,\Theta$ in $\mathcal{L}$.
\end{lemma}

\begin{lemma}\label{lem:preorder}
Each $\sqsubseteq_A$ is a preorder: reflexive and transitive.
\end{lemma}
\noindent The proof is in App. B\ofext{}; the one subtlety is transitivity at function and thunk types, where the two witnessing contexts admit a common refinement, value positions forming a forest.

\paragraph{Quotient and completion.}
Set $V_A^{\approx} := V_A/{\approx_A}$, where $v \approx_A v' \iff v \sqsubseteq_A v' \wedge v' \sqsubseteq_A v$; the preorder descends to a partial order, and the random elements to $M_A^{\approx} := \{q \circ \alpha \mid \alpha \in M_A\}$ for $q$ the quotient map, preserving admissibility. $(V_A^{\approx}, \sqsubseteq_A)$ is not $\omega$-complete: the chain of partial streams $\bot \leq \mathsf{roll}(a_1,\bot)\leq \mathsf{roll}(a_1,\mathsf{roll}(a_2,\bot))\leq \cdots$ has no supremum among finite values. Hence we take $\mathsf{Val}^{\vdash A}$ to be its \emph{$\sigma$-ideal completion}: the Cpo of downward closures of $\omega$-chains in $V_A^{\approx}$, ordered by inclusion, with finite values embedded as principal ideals ${\downarrow}v := \{w\mid w\sqsubseteq_A v\}$~\cite{abramsky-jung1994,gierz-et-al2003}. Equivalently, this is the Cpo of ideals with a \emph{countable cofinal chain}: a chain $(c_n)_n\subseteq I$ such that every element of $I$ is below some $c_n$ (every countable directed set has one, by taking successive upper bounds of an enumeration). This is the free cpo on $V_A^{\approx}$, conservative on finite values, the non-principal ideals being exactly the infinite values: the chain above acquires the infinite stream as its supremum. Finally, the random elements of $\mathsf{Val}^{\vdash A}$ are the closure, in the sense of Lemma~\appref{lem:closure-induction}{B.1}(2)\ofext{}, of the principal-ideal random elements, $M_{\mathsf{Val}^{\vdash A}} := \mathrm{Cl}\bigl(\{({\downarrow}-)\circ\alpha \mid \alpha\in M_A^{\approx}\}\bigr)$ inside $(\mathsf{Val}^{\vdash A})^\Omega$; in particular every pointwise-ascending sequence $(\alpha_n)_n$ in $M_A^{\approx}$ yields $\sup_n({\downarrow}-)\circ\alpha_n\in M_{\mathsf{Val}^{\vdash A}}$, which is how memberships are exhibited in \S\ref{sec:operationalsemantics}.

\begin{theorem}[Value spaces are $\omega$qbses]
\label{thm:val-omegaqbs}
$\mathsf{Val}^{\vdash A} = (|\mathsf{Val}^{\vdash A}|, M_{\mathsf{Val}^{\vdash A}}, \subseteq)$ is an ${\omega}$qbs.
\end{theorem}
\begin{proof}[Proof sketch]
Suprema of chains of ideals are unions; gluing and compatibility hold by construction of the closure; constants and precomposition follow by closure induction (Lemma~\appref{lem:closure-induction}{B.1}(2)\ofext{}). Details in App. B\ofext{}.
\end{proof}

Hence we obtain an $\omega$qbs of values $\mathsf{Val}^{\vdash A}$. The order is definedness of syntax; the random elements are syntactic values with measurable leaves.

\subsubsection{The Construction of $\Downarrow_d$ and $\Downarrow_p$}

Define $\mathsf{Expr}^{\Gamma\vdash_d A}$ and $\mathsf{Trm}^{\Gamma\vdash_p A}$ to be the set of expressions $\Gamma\vdash_d e:A$ and $\Gamma\vdash_pt:A$ respectively. 

An \emph{infinite} binary tree of i.i.d. seeds $\mathcal{T} := [0,1]^{2^*}$ is used so that every branch of the computation, including unboundedly many recursive calls, receives its own independent randomness. As $2^*$ is countable, $\mathcal{T}$ is a standard-Borel space with the Borel $\sigma$-algebra $\mathcal{B}([0,1])^{2^*\otimes}$ \cite{kallenberg}. $\mathcal{T}$ comes with a measure-preserving measurable map $\mathsf{splitTree} : \mathcal{T}\cong \mathcal{T}\times \mathcal{T}$, i.e.\ $\mathsf{splitTree}_*\mathbb U^{2^*}=\mathbb U^{2^*}\otimes\mathbb U^{2^*}$, so that the two subtrees carry independent seeds, which is all the rules and adequacy require. The seed tree $\mathcal{T}$ plays the role of the random tape of a randomized algorithm (cf.~\cite{borgstrom2016lambda}), pre-split so that laziness never causes two subcomputations to share randomness.

For all closed $\vdash_d e:A$ and $\vdash_p t:A$, we inductively define the \emph{finite-fuel} evaluators:
$$e\Downarrow_d^k\;\in V_A,\qquad\mathsf{run}_k(t):\mathcal{T}\rightarrow V_A$$
Evaluation is defined on closed terms only; closedness is preserved because every rule substitutes closed values at binding sites before descending. Statements about open terms (e.g. Lemma~\ref{evaluator-monotonicity}) quantify over closing substitutions. Figure~\ref{fig:finite-operationalsemantics} gives the characteristic rules, and the remaining structural rules are standard (App. A\ofext{}, Figure~\appref{fig:opsem-structural}{21}). 
The stratification by $k$ reconciles eager big-step evaluation with lazy, infinite outputs. $\Downarrow_d^k$ and $\mathsf{run}_k$ evaluate to derivation depth $k$ and \emph{always} return a finite value, with $\bot$ marking wherever the fuel ran out. 

\paragraph{Remark.} In Figure~\ref{fig:finite-operationalsemantics}, the fuel decrement at $\mathsf{force}$ is what makes the evaluators well defined by recursion on fuel: the body $t$ is retrieved from the computed value $e\Downarrow_d^k=\mathsf{thunk}(t)$, not from a subterm of $\mathsf{force}(e)$, so no structural measure decreases there (the same applies at application). It also calibrates fuel so that one unit unfolds one thunk.

By Proposition~\ref{index-monotonicity} below, $(e\Downarrow_d^k)_k,\;(\mathsf{run}_k(t)(T))_k\subset V_A$ form ascending chains of finite truncations whose suprema, ideals in $\mathsf{Val}^{\vdash A}$, are their semantics.

\begin{figure}[!t]
\centering

\small
\[
\begin{aligned}[t]
  &t\Downarrow_d^0\, := \bot
  \qquad\qquad
  \mathsf{thunk}(t) \Downarrow_d^{k+1}\, := \mathsf{thunk}(t)
  \qquad\qquad
  \mu x. t\Downarrow_d^{k+1}\, := t[x\mapsto \mu x.t\Downarrow_d^k]\Downarrow_d^{k+1}\\[2pt]
  &(>0.5)(t) \Downarrow_d^{k+1}\, :=
  \begin{cases}
      * &\text{if}\ \int (\chi_{*}\circ \mathsf{run}_k(t))\, d\mathbb{U}^{2^*}>0.5\\
      \bot &\text{otherwise}
  \end{cases}
\end{aligned}
\]
\vspace{4pt}
\[
\begin{aligned}[t]
  &\mathsf{run}_k(\mathsf{return}(e))(T) := e\Downarrow_d^k \\
  &\mathsf{run}_{k}(\mathsf{do}\{x\leftarrow t;\ u\})(T) :=
     \mathsf{run}_k(u[x\mapsto \mathsf{run}_k(t)(T_1)])(T_2)
     &&\text{where}\ (T_1,T_2)= \mathsf{splitTree}(T)\\
  &\mathsf{run}_k(\mathsf{flip})(T) := \begin{cases}
      \mathsf{tt} &\text{if}\ \mathsf{root}(T)\leq 1/2\\
      \mathsf{ff} &\text{if}\ \mathsf{root}(T)> 1/2
  \end{cases} \\
  &\mathsf{run}_{k}(\mathsf{uniform})(T) := \mathsf{root}(T)\\
  &\mathsf{run}_{k}(\mathsf{normal})(T) := F^{-1}(\mathsf{root}(T))
     &&\text{where}\ F(z) := \tfrac{1}{\sqrt{2\pi}}\textstyle\int_{-\infty}^z e^{-\frac{y^2}{2}}dy\\
  &&&\text{and}\ F^{-1}(0)=F^{-1}(1):=0\\
  &\mathsf{run}_0(\mathsf{force}(e))(T) := \bot \\
  &\mathsf{run}_{k+1}(\mathsf{force}(e))(T) := \begin{cases}
      \mathsf{run}_k(t)(T) &\text{if}\ e\Downarrow_d^k\;=\mathsf{thunk}(t)\\
      \bot &\text{if}\ e\Downarrow_d^k\;=\bot
  \end{cases}
\end{aligned}
\]

\caption{The characteristic rules of the finite-fuel evaluators: fuel exhaustion, suspension, recursion, thresholding, and the probabilistic evaluator $\mathsf{run}_k$ over the seed tree $\mathcal{T}$. The remaining clauses of $\Downarrow_d^k$ (unit, functions, pairs, sums, iso-recursive types) are the standard call-by-value rules, indexed by fuel, given in App. A\ofext{}, Figure 21.}
\label{fig:finite-operationalsemantics}
\end{figure}

\begin{lemma}[Evaluator monotonicity]
\label{evaluator-monotonicity}
    If $v\sqsubseteq_A v'$ in $V_A$, then for all $k\geq 0$, $T\in\mathcal{T}$,
$\vec{y}{:}\vec{C},\,x{:}A\vdash_d e:B$, $\vec{y}{:}\vec{C},\,x{:}A\vdash_p t:B$,
and closed values $\vec{w}\in V_{\vec C}$,
\begin{align*}
    &e[\vec{y}\mapsto\vec{w},x\mapsto v]\Downarrow_d^k\;\sqsubseteq_B
  e[\vec{y}\mapsto\vec{w},x\mapsto v']\Downarrow_d^k\\
  &\mathsf{run}_k(t[\vec{y}\mapsto\vec{w},x\mapsto v])(T)\sqsubseteq_B
  \mathsf{run}_k(t[\vec{y}\mapsto\vec{w},x\mapsto v'])(T)
\end{align*}
\end{lemma}

\begin{proposition}[Index monotonicity]
\label{index-monotonicity}
    For all $k\geq 0$, $e\in \mathsf{Expr}^{\vdash_d A}$, $t \in \mathsf{Trm}^{\vdash_p A}$, and $T\in \mathcal{T}$,
    \begin{align*}
        e\Downarrow_d^k\;\sqsubseteq_A e\Downarrow_d^{k+1},\qquad \mathsf{run}_k(t)(T)\sqsubseteq_A \mathsf{run}_{k+1}(t)(T)
    \end{align*}
\end{proposition}

By monotonicity of the embedding $({\downarrow}-): V_A\rightarrow {\mathsf{Val}^{\vdash A}}$, ${\downarrow}(e\Downarrow_d^k)\;\subseteq\; {\downarrow}(e\Downarrow_d^{k+1})\in {\mathsf{Val}^{\vdash A}}$, we define the \emph{operational semantics for deterministic terms} $\vdash_d e:A$ as
\begin{align*}
    e\Downarrow_d\, := \sup_k{\downarrow}(e\Downarrow_d^k)\in {\mathsf{Val}^{\vdash A}}
\end{align*}

For $x{:}A\vdash_d e:B$ and $I\in\mathsf{Val}^{\vdash A}$, define $e[x\mapsto I]\Downarrow_d\; := \sup_{v\in I}\, e[x\mapsto v]\Downarrow_d$. This is well defined: $I$ has a countable cofinal chain ($\sigma$-ideal), and $v\mapsto e[x\mapsto v]\Downarrow_d$ is monotone by Lemma~\ref{evaluator-monotonicity}, so the supremum is over an $\omega$-chain. It is Scott-continuous in $I$, since suprema of chains of ideals are unions.

Furthermore, the stratification by derivation depth also delivers measurability by induction.

\begin{lemma}[Measurability of evaluation]
\label{run-is-qbs-morphism}
    For all $k$, for all $\beta_i \in M_{C_i}$, and every measurable $T:\Omega\rightarrow \mathcal{T}$,
    \begin{enumerate}
        \item $\omega\mapsto e[\vec{y}\mapsto\vec\beta (\omega)]\Downarrow_d^k\;\in M_A$ for all $\vec{y}:\vec{C}\vdash_d e:A$;
        \item $\omega\mapsto \mathsf{run}_k(t[\vec{y}\mapsto \vec\beta(\omega)])(T(\omega))\in M_A$ for all $\vec{y}:\vec{C}\vdash_p t:A$.
    \end{enumerate}
    In particular, taking $\vdash_p t:A$ and $T:\Omega\cong \mathcal{T}$ the measurable isomorphism between standard-Borel spaces, we have that $\mathsf{run}_k(t)\circ T \in M_A$, which implies that $({\downarrow}-)\circ \mathsf{run}_k(t)\in \omegaqbs(\mathcal{T}, {\mathsf{Val}^{\vdash A}})$. Indeed $({\downarrow}-)\circ \mathsf{run}_k(t)$ composed with any random element of $\mathcal{T}$ is a principal-ideal generator of $M_{\mathsf{Val}^{\vdash A}}$.
\end{lemma}
\begin{proof}
    Simultaneous induction on $k$ and $t$.
\end{proof}

The standard-Borel space $\mathcal{T}=[0,1]^{2^*}$ can be equipped with the product $\mathbb{U}^{2^*}$ of the uniform measure $\mathbb{U}$. For all $k$ and terms $\Gamma\vdash_p t:A$, by Lemma~\ref{run-is-qbs-morphism}, the law of $({\downarrow}-)\circ \mathsf{run}_k(t)$ lies in $P({\mathsf{Val}^{\vdash A}})$, which we will define as $t\Downarrow_p^k$:
\begin{align*}
    &t\Downarrow_p^k \;\in P({\mathsf{Val}^{\vdash A}}),\qquad t\Downarrow_p^k \;:= (({\downarrow}-)\circ\mathsf{run}_k(t))_*\mathbb{U}^{2^*}
\end{align*}

\begin{lemma}[Index monotonicity for laws]
    For all $t\in \mathsf{Trm}^{\vdash_pA}$ and $k$, $t\Downarrow_p^k\;\leq t\Downarrow_p^{k+1}$.
\end{lemma}
\begin{proof}
    For all $f\in \omegaqbs({\mathsf{Val}^{\vdash A}}, \mathbb{W})$, as $f$ is monotone and $\mathsf{run}_k(t)\sqsubseteq \mathsf{run}_{k+1}(t)$, $f\circ({\downarrow}-)\circ \mathsf{run}_k(t)\leq f\circ ({\downarrow}-)\circ\mathsf{run}_{k+1}(t)$. Hence, by monotonicity of the integral, we have 
    $(t\Downarrow_p^k)(f) = \int (f\circ ({\downarrow}-)\circ\mathsf{run}_k(t))d\mathbb{U}^{2^*}\leq \int (f\circ ({\downarrow}-)\circ\mathsf{run}_{k+1}(t))d\mathbb{U}^{2^*} = (t\Downarrow_p^{k+1})(f)$.
\end{proof}

Hence we define the \emph{operational semantics for probabilistic terms $\vdash_p t:A$ as}
$$t\Downarrow_p\; := \sup_k t\Downarrow_p^k\;\in P({\mathsf{Val}^{\vdash A}})$$
This mirrors the sup-of-finite marginals constructions of \S\ref{sec:stochastic-processes-in-omega}.

\begin{example}[i.i.d.\ sequences]\label{iidtruncation-example}
We trace $\mathsf{run}_k(\mathsf{force}(\mathsf{iid}(t)))(T)$ for the
program $\mathsf{iid}$ of Figure~\ref{fig:iid-in-language}, with $t=\mathsf{thunk}(\mathsf{flip})$. Fuel is spent both on unfolding the recursive thunk and on re-evaluating returned values: for $k=1,2,3$ we get $\bot$, $\mathsf{roll}(\bot)$ and $\mathsf{roll}(\bot,\bot)$, and then each further entry costs two units of fuel,
\[
  k=2n{+}2:\quad \mathsf{roll}(v_1,\mathsf{roll}(v_2,\dots,\mathsf{roll}(v_n,\mathsf{roll}(\bot)))),
\]
where the $v_i$ are independent fair coins, each read from its own
$\mathsf{splitTree}$ subtree of $T$. The stages increase with~$k$ (Proposition~\ref{index-monotonicity}), and pushing forward along $\mathbb U^{2^*}$
gives an ascending chain in $P(\mathsf{Val}^{\vdash\mathsf{Stream}(A)})$
with supremum $\mathsf{force}(\mathsf{iid}(t))\Downarrow_p$. Denotationally, $\llbracket\mathsf{force}(\mathsf{iid}(t))\rrbracket$ is a least fixed point of the guarded equation, so it equals $\mathsf{iid}(\llbracket\mathsf{force}(t)\rrbracket)$ by Proposition~\ref{iid-uniqueness}, and adequacy (Theorem~\ref{adequacy}) relates the two suprema.
\end{example}

\begin{example}[The $>0.5$ construct]
\label{ex:0.5-example}
The threshold construct is exercised in App. A\ofext{}: a program $\mathsf{flipUntilOne}$ searches an i.i.d.\ stream of fair coins for a $1$, and $(>0.5)(\mathsf{force}(\mathsf{flipUntilOne}))\Downarrow_d$ evaluates to $*$ precisely because the probability of eventual success exceeds $0.5$. This gives the observation about an \emph{infinite} computation reached as the supremum of its finite-fuel stages.

\end{example}

\subsubsection{Contextual Equivalence}

The operational semantics in \S\ref{sec:operationalsemantics} provides us with a notion of contextual equivalence between terms. Contexts $C[-]$ are terms with a single hole, generated by the term grammar of Figure~\ref{fig:thelanguage} extended with a hole $[-]$. We write $C:(\Gamma\vdash_j A)\Rightarrow (\vdash_p \mathsf{Bool})$ when $\vdash_p C[t]:\mathsf{Bool}$ for every term $t$ with $\Gamma\vdash_j t:A$, for $j\in \{d,p\}$. The hole may occur under binders for the variables of $\Gamma$, so such a $C$ \emph{closes} its argument. Since the evaluators act on closed terms, there are exactly the contexts whose observations are defined.

\begin{definition}[Contextual equivalence]
\label{def:contextualequivalence}
    Let $t$ and $s$ be terms with $\Gamma\vdash_j t:A$ and $\Gamma\vdash_j s:A$ for the same judgement $j\in \{d,p\}$ and type $A$. Say $t=_\mathrm{ctx}s$ if and only if for every closing context $C:(\Gamma\vdash_j A)\Rightarrow (\vdash_p \mathsf{Bool})$, we have $(C[t]\Downarrow_p)(\chi_{\mathsf{tt}}) = (C[s]\Downarrow_p)(\chi_{\mathsf{tt}})$.
\end{definition}

\paragraph{Remark.}
Recording only $\chi_{\mathsf{tt}}$ loses nothing. With
$\mathsf{not}:=\lambda b.\mathsf{if}\ b\ \mathsf{then}\ \mathsf{ff}\ \mathsf{else}\ \mathsf{tt}$ and
$C'[-]:=\mathsf{do}\{b\leftarrow C[-];\ \mathsf{return}(\mathsf{not}\,b)\}$ we have $(C'[t]\Downarrow_p)(\chi_{\mathsf{tt}})=(C[t]\Downarrow_p)(\chi_{\mathsf{ff}})$, so $t=_{\mathrm{ctx}}s$ also equates all $\chi_{\mathsf{ff}}$-observations, and by affinity (Proposition~\ref{affinity}) the total mass of the remaining, partial outcomes is then equated as well. Restricting observations to $\mathsf{Bool}$ is likewise standard: any other type is observed only through
contexts that return a $\mathsf{Bool}$.

\subsection{Denotational Semantics}
\label{sec:denotationalsemantics}

We now provide a denotational semantics to the language in \S\ref{sec:language} in $\omegaqbs$. Types $A$ are interpreted as $\boldsymbol{\omega}\textbf{Qbs}$es $\llbracket A\rrbracket$, defined inductively:
\[
\begin{aligned}[t]
  &\llbracket \mathbb{Z} \rrbracket := \mathbb{Z}_\bot
  &\qquad
  &\llbracket A\times B \rrbracket := (\llbracket A\rrbracket\times \llbracket B\rrbracket)_\bot
  &\qquad
  &\llbracket A\rightarrow B\rrbracket := \llbracket B \rrbracket^{\llbracket A \rrbracket}\\
  &\llbracket \mathbb{R} \rrbracket := \mathbb{R}_\bot
  &\qquad
  &\textstyle\left\llbracket \sum_i A_i \right\rrbracket := \left(\sum_i \llbracket A_i \rrbracket\right)_\bot
  &\qquad
  &\llbracket \mu A. B\rrbracket := \mu \llbracket A\rrbracket. \llbracket B\rrbracket\\
  &\llbracket 1 \rrbracket := \{*, \bot\}
  &\qquad
  &\llbracket \mathsf{Prob}(A) \rrbracket := P\llbracket A \rrbracket
  &\qquad 
  &\llbracket \mathsf{Bool}\rrbracket := \{\bot, *_0, *_1\}
\end{aligned}
\]
This interpretation is extended to contexts by
$\llbracket x_1:A_1,\dots,x_n:A_n \rrbracket := \prod_{i=1}^n\llbracket A_i\rrbracket$.
\paragraph{Remark.} In the clause for $\mu A.B$, open types are interpreted relative to an environment $\rho$ mapping type variables to $\omegaqbs$es, and $\llbracket \mu A.B\rrbracket\rho$ is the canonical fixed point (minimal invariant) of the locally continuous functor $Y\mapsto\llbracket B\rrbracket\rho[A\mapsto Y]$, which exists because every type is interpreted by a pointed $\omega$qbs and the type constructors are locally continuous. The display above shows the closed case, $\rho$ suppressed.

Deterministic expressions $\Gamma\vdash_d e:A$ are interpreted as $\omegaqbs$ morphisms
$\llbracket e\rrbracket \in\omegaqbs(\llbracket \Gamma\rrbracket, \llbracket A\rrbracket)$ and probabilistic terms $\Gamma \vdash_p t:A$ as
$\llbracket t\rrbracket \in \omegaqbs(\llbracket \Gamma\rrbracket, P\llbracket A\rrbracket)$, inductively. Figure~\ref{fig:denotationalsemantics} gives the characteristic clauses, and the remaining structural clauses are standard (App. A\ofext{}, Figure 24).

\begin{figure}[!t]
\centering

\small
\begin{minipage}[t]{.48\textwidth}
\[
\begin{aligned}[t]
  &\llbracket \mathsf{thunk}(t) \rrbracket_\gamma := \llbracket t\rrbracket_\gamma\\
  &\llbracket \mathsf{force}(t) \rrbracket_\gamma := \llbracket t\rrbracket_\gamma \\
  &\llbracket \mu x.t\rrbracket_\gamma := \mathrm{lfp}\,(\lambda a. \llbracket t\rrbracket_{\gamma, a})\\
  &\llbracket (>0.5)(t)\rrbracket_\gamma := \begin{cases}
      *&\text{if}\ \llbracket t\rrbracket_\gamma(\chi_{*})>0.5\\
      \bot &\text{otherwise}
  \end{cases}
\end{aligned}
\]
\end{minipage}%
\hfill
\begin{minipage}[t]{.48\textwidth}
\[
\begin{aligned}[t]
  &\llbracket \mathsf{return}(t) \rrbracket_\gamma := \eta(\llbracket t \rrbracket_\gamma) \\
  &\llbracket \mathsf{do}\{x\leftarrow t;\ u\} \rrbracket_\gamma :=
     \llbracket t \rrbracket_\gamma\triangleright \lambda a. \llbracket u\rrbracket_{\gamma, a}\\
  &\llbracket \mathsf{flip} \rrbracket_\gamma := \mathrm{Bernoulli}(0.5) \\
  &\llbracket \mathsf{uniform} \rrbracket_\gamma := \mathbb{U}
  \qquad
  \llbracket \mathsf{normal} \rrbracket_\gamma := \mathcal{N}(0,1)
\end{aligned}
\]
\end{minipage}

\caption{The characteristic clauses of the denotational semantics: suspension, recursion, thresholding, and the probabilistic fragment. The remaining clauses (variables, unit, functions, pairs, sums, iso-recursive types) are standard and given in App. A\ofext{}, Figure 24.}
\label{fig:denotationalsemantics}
\end{figure}

The denotational semantics have the following properties:

\begin{lemma}[Substitution]
\label{lemma:sub}
    For all values $\vdash v_x:A_x,\, (x:A_x)\in \Gamma$, and $\Gamma\vdash_j t:A$ for $j\in \{d,p\}$,
    $\llbracket t[(x\mapsto v_x)_{x\in \Gamma}]\rrbracket = \llbracket t\rrbracket((\llbracket v_x\rrbracket)_{x\in \Gamma}) $.
\end{lemma}

\begin{lemma}[Compositionality]
\label{compositionality}
    Let $t$ and $s$ be terms with $\Gamma\vdash_j t:A$ and $\Gamma\vdash_j s:A$ for the same judgement $j\in \{d,p\}$ and type $A$. Let $C[-]$ be a context such that $C[u]$ is well-typed, with one common typing judgement, for every term $\Gamma\vdash_j u:A$. Then 
    $\llbracket t\rrbracket = \llbracket s \rrbracket \implies \llbracket C[t]\rrbracket = \llbracket C[s]\rrbracket$.
\end{lemma}

We can moreover extend the denotational semantics to ${\mathsf{Val}^{\vdash A}}$.

\begin{lemma}[Monotonicity of denotation]
\label{denotational-is-monotone}
$\llbracket -\rrbracket : (V_A, \sqsubseteq_A )\rightarrow \omegaqbs(\llbracket \Gamma \rrbracket, \llbracket A\rrbracket)$ is monotone, and for all $v\approx v'$, $\llbracket v \rrbracket = \llbracket v' \rrbracket$.
\end{lemma}
\begin{proof}
    By induction on $e,t$.
\end{proof}

As ${\mathsf{Val}^{\vdash A}}$ is the free Cpo structure on $V_A^\approx$, Lemma~\ref{denotational-is-monotone} allows $\llbracket - \rrbracket $ to be extended to an $\omega$-continuous map $\overline{\llbracket - \rrbracket}: {\mathsf{Val}^{\vdash A}}\rightarrow \omegaqbs(\llbracket \Gamma \rrbracket, \llbracket A\rrbracket)$.

\begin{lemma}[Denotation of values]
\label{denotational-is-morphism}
    For all types $A$, $\overline{\llbracket - \rrbracket}: {\mathsf{Val}^{\vdash A}}\rightarrow \llbracket A\rrbracket$ is an $\omegaqbs$ morphism.
\end{lemma}
\begin{proof}
    Scott-continuity holds by construction: $\overline{\llbracket - \rrbracket}$ is the continuous extension along the free cpo. Preservation of random elements is a closure induction (App. B\ofext{}).
\end{proof}

Hence we also obtain an $\omegaqbs$ morphism $\overline{\llbracket - \rrbracket}_P := P(\overline{\llbracket - \rrbracket}) : P({\mathsf{Val}^{\vdash A}})\rightarrow P(\llbracket A\rrbracket)$.

\subsection{Soundness and Adequacy}
\label{sec:adequacy}

Adequacy connects the language back to the main results. It ensures that the programs of \S\ref{sec:language} compute precisely the processes constructed by Theorems~\ref{mono-ket} and~\ref{finalcoalgebra}: the operational law of $\mathsf{iid}$ traced in Example~\ref{iidtruncation-example} corresponds to the random stream $\mathsf{iid}$ of \S\ref{section:omegaqbs-examples}, and likewise for each construction of \S\ref{sec:stochastic-processes-in-omega}. We show that for all $e\in \mathsf{Expr}^{\vdash_d A}$ and $t \in \mathsf{Trm}^{\vdash_p A}$, $\overline{\llbracket e\Downarrow_d\rrbracket}= \llbracket e \rrbracket$, and that $\overline{\llbracket t\Downarrow_p\rrbracket}_P$ and $\llbracket t \rrbracket$ agree on all relation-respecting observables -- at the observation type $\mathsf{Bool}$, on all observables (Lemma~\ref{lem:bool-respecting}). One direction is proved by induction, the other by a logical relation.

\begin{lemma}[Finite-stage soundness]
\label{finitestagemonotone}
    For all $k\geq0$, for all $e\in \mathsf{Expr}^{\vdash_d A}$ and $t \in \mathsf{Trm}^{\vdash_p A}$, ${\llbracket e\Downarrow_d^k\;\rrbracket} \leq \llbracket e\rrbracket$ and $\overline{\llbracket t\Downarrow_p^k\;\rrbracket}_P \leq \llbracket t\rrbracket$.
\end{lemma}

\begin{theorem}[Computational soundness]
\label{soundness}
    \begin{align*}
        \forall e\in \mathsf{Expr}^{\vdash_d A}.\ \overline{\llbracket e\Downarrow_d\rrbracket}\leq \llbracket e \rrbracket,\qquad \forall t \in \mathsf{Trm}^{\vdash_p A}.\ \overline{\llbracket t\Downarrow_p\rrbracket}_P\leq\llbracket t \rrbracket
    \end{align*}
\end{theorem}
\begin{proof}
Follows from Lemma~\ref{finitestagemonotone}, Lemma~\ref{denotational-is-monotone}, Lemma~\ref{denotational-is-morphism}, and the construction of $\overline{\llbracket -\rrbracket}$.
\end{proof}

To prove the other direction, we construct a logical relation using a variation of Pitts' minimal invariant relations method in bilimit compact categories~\cite{Levy2022Callbypushvalue,pitts1996relational}. We define relations $\trianglelefteq^{\Gamma\vdash A}_d$ on
$\omegaqbs(\llbracket\Gamma\rrbracket,\llbracket A\rrbracket)\times\mathsf{Expr}^{\Gamma\vdash_d A}$ and $\trianglelefteq^{\Gamma\vdash A}_p$ on $\omegaqbs(\llbracket\Gamma\rrbracket,P\llbracket A\rrbracket)\times\mathsf{Trm}^{\Gamma\vdash_p A}$. The logical relation pairs a denotation with a term at each type, defined so that relatedness means the denotation is bounded by the operational law. 

The lifting to measures is by \emph{paired observables}: $m$ is related to a
term $t$ when $m(g)\le (t\Downarrow_p)(h)$ for every pair of observables
$g\in\omegaqbs(\llbracket A\rrbracket,\mathbb W)$,
$h\in\omegaqbs(\mathsf{Val}^{\vdash A},\mathbb W)$ that is
\emph{compatible} with the value relation, meaning $g(a)\le h(I)$ whenever
$(a,I)$ are related values. Call $f\in\omegaqbs(\llbracket A\rrbracket,\mathbb W)$
\emph{respecting} if the diagonal pair
$(f,\ f\circ\overline{\llbracket-\rrbracket})$ is compatible. The full
clauses, at all types, are in Figure~\appref{fig:relations}{25}
(App. A\ofext{}).

\begin{lemma}[Denotation at $\mathsf{Bool}$]
\label{denot-for-bool-is-iso}
   $\overline{\llbracket-\rrbracket} : {\mathsf{Val}^{\vdash \mathsf{Bool}}}
\rightarrow \llbracket\mathsf{Bool}\rrbracket$ is an isomorphism, and so is
$\overline{\llbracket-\rrbracket}_P : P({\mathsf{Val}^{\vdash \mathsf{Bool}}})
\rightarrow P(\llbracket\mathsf{Bool}\rrbracket)$.
\end{lemma}

\begin{lemma}[Fundamental lemma]
\label{lem:logicalrelation}\label{fundamental}
    For every context $\Gamma$ and type $A$, the relations $\trianglelefteq^{\Gamma\vdash A}_d\;\subset \omegaqbs(\llbracket \Gamma \rrbracket, \llbracket A \rrbracket)\times \mathsf{Expr}^{\Gamma\vdash_d A}$ and $\trianglelefteq^{\Gamma\vdash A}_p\;\subset \omegaqbs(\llbracket \Gamma \rrbracket, P\llbracket A \rrbracket)\times \mathsf{Trm}^{\Gamma\vdash_p A}$ defined in App. B\ofext{} (Figure 25 in App. A) satisfy, for any $e\in \mathsf{Expr}^{\Gamma\vdash _dA}$ and $t\in \mathsf{Trm}^{\Gamma\vdash_p A}$:
    \begin{align*}
        \llbracket e\rrbracket \trianglelefteq^{\Gamma\vdash A}_d\; e,\qquad \llbracket t\rrbracket \trianglelefteq^{\Gamma\vdash A}_p\; t
    \end{align*}
\end{lemma}
\begin{proof}
The two properties are proved simultaneously by induction on the typing derivation; the open cases follow from the closed ones by the substitution clauses, so we treat related closing instances
$\bigl((a_x, I_x)\in{\trianglelefteq_{A_x}}\bigr)_{x\in\Gamma}$ implicitly,
with substitution by ideals read via the ideal-substituted evaluator. In every case, the domination conjunct is discharged componentwise from the induction hypotheses. The key cases are in App. B.9.2\ofext{}, where we spell out domination only at $x$ and $\mathsf{thunk}$.
\end{proof}

In particular, for all closed $e$ and $t$: $\llbracket e\rrbracket = \overline{\llbracket e\Downarrow_d\rrbracket}$, and $\llbracket t\rrbracket(f) = \overline{\llbracket t\Downarrow_p\rrbracket}_P(f)$ for every $\trianglelefteq$-respecting $f$: the inequality $\le$ by the fundamental lemma, and $\ge$ by computational soundness (Theorem~\ref{soundness}), which holds for all observables.

\begin{lemma}\label{lem:bool-respecting}
Every $f\in\omegaqbs(\llbracket\mathsf{Bool}\rrbracket,\mathbb W)$ is
$\trianglelefteq_{\mathsf{Bool}}$-respecting. For closed
$\vdash_p t:\mathsf{Bool}$, we have
${\llbracket t\rrbracket = \overline{\llbracket t\Downarrow_p\rrbracket}_P}$.
\end{lemma}
\begin{proof}
$\trianglelefteq_{\mathsf{Bool}}$ relates $\bot$ below everything and
$\mathsf{tt},\mathsf{ff}$ to their principal ideals, on which
$\overline{\llbracket-\rrbracket}$ is the identity; so the respecting
condition is monotonicity. The equality then holds on all observables.
\end{proof}

\begin{theorem}[Adequacy]
\label{adequacy}
    Let $t$ and $s$ be terms with $\Gamma\vdash_j t:A$ and $\Gamma\vdash_j s:A$ for the same judgement $j\in \{d,p\}$ and type $A$. Then if $\llbracket t \rrbracket = \llbracket s \rrbracket$, we have $t=_\mathrm{ctx}s$.
\end{theorem}
\begin{proof}
Assume $\llbracket t\rrbracket = \llbracket s\rrbracket$, and let $C[-]$ be a
closing context for $\Gamma\vdash_j A$. Then $C$ satisfies the hypothesis of
Lemma~\ref{compositionality} with common typing judgement
$\vdash_p \mathsf{Bool}$, so
$\llbracket C[t]\rrbracket = \llbracket C[s]\rrbracket$. The terms $C[t]$
and $C[s]$ are closed, so Lemma~\ref{lem:bool-respecting} applies:
$\overline{\llbracket C[t]\Downarrow_p\rrbracket}_P = \llbracket C[t]\rrbracket
 = \llbracket C[s]\rrbracket
 = \overline{\llbracket C[s]\Downarrow_p\rrbracket}_P$
as elements of $P\llbracket\mathsf{Bool}\rrbracket$. By
Lemma~\ref{denot-for-bool-is-iso}, applying $\chi_{\mathsf{tt}}$ gives
$(C[t]\Downarrow_p)(\chi_{\mathsf{tt}}) =
 (C[s]\Downarrow_p)(\chi_{\mathsf{tt}})$; as $C$ was an arbitrary closing context,
$t=_\mathrm{ctx}s$.
\end{proof}

\paragraph{Remark (reasoning denotationally).} 
Adequacy replaces fuel-indexed operational reasoning by equational reasoning
in $\omegaqbs$. For the running example: for all $p\in P(A)$,
\begin{align*}
    &\mathsf{iid}(p)\triangleright \lambda s.\ \eta(\pi_{(i_1,\dots,i_n)}(s)) = p^{n\otimes}
\end{align*}
where $\pi_{(i_1,\dots,i_n)}$ takes the $(i_1,\dots,i_n)$-th entries of a
stream ($1\leq i_1<\cdots<i_n$). By Theorem~\ref{adequacy}, sampling a lazy
i.i.d.\ stream at $n$ positions is  contextually equivalent to $n$
independent draws:
\begin{align*}
    &\mathsf{thunk}(\mathsf{do}\{s\leftarrow \mathsf{force}(\mathsf{iid}(t));\
    \mathsf{return}(s\mathbin{!!}i_1,\dots,s\mathbin{!!}i_n)\})
    =_\mathrm{ctx} \mathsf{repeat}(n,t)
\end{align*}
where $\mathsf{repeat}(n,t)$ draws $n$ independent samples from $t$.

The same sort of reasoning gives that reordering finitely many
entries 
is contextually invisible.

\begin{proposition}[Exchangeability of $\mathsf{iid}$]\label{prop:exchangeability}
For a permutation $\sigma$ of $\{1,\dots,n\}$, let
$\mathsf{perm}_\sigma:\mathsf{Stream}(X)\rightarrow\mathsf{Stream}(X)$ permute the
first $n$ entries of a stream by $\sigma$ and fix the remaining entries; on
streams with fewer than $n$ defined entries it yields $\bot$. Then
$\mathsf{iid}(p)\triangleright\lambda s.\,\eta(\mathsf{perm}_\sigma(s))=\mathsf{iid}(p)$
for all $p\in P(X)$, and hence by Theorem~\ref{adequacy}
\begin{align*}
    &\mathsf{iid}(t) =_\mathrm{ctx}
    \mathsf{thunk}(\mathsf{do}\{s\leftarrow \mathsf{force}(\mathsf{iid}(t));\
    \mathsf{return}(\mathsf{permute}_\sigma(s))\}),
\end{align*}
where $\mathsf{permute}_\sigma$ is the program permuting the first $n$ entries.
\end{proposition}
The denotational proof (App. B.9.3\ofext{}) is a straightforward marginal computation, using commutativity of $P$. 
An operational proof would instead have to exhibit a
measure-preserving re-indexing of the seed tree, since $\mathsf{splitTree}$
fixes which subtree feeds which stream entry.

\section{Related Work and Concluding Remarks}
\label{sec:related}

\emph{Higher-order probability: quasi-Borel spaces and domains.} Quasi-Borel spaces provide a Cartesian-closed setting for higher-order probability \cite{qbspaper} and semantics-inspired Bayesian inference \cite{scibior2018}; Cpo structure was added for recursion and recursive types \cite{V_k_r_2019}. We build on that $\omegaqbs$ model with a mass-one variant of its monad; the coinduction principle for random streams and its continuous-time applications are new here. Measurable cones with stable functions are another Cartesian-closed model of continuous probability with recursion \cite{ehrhardpaganitasson2018cones}; random infinite objects have not yet been developed there. 
The purely domain-theoretic route is partly obstructed by the Jung--Tix problem: no Cartesian-closed category of continuous domains is known to be closed under the probabilistic powerdomain \cite{jonesplotkin1989,Jung1997TheTP}. Our monad side-steps this by $\omega$-closing expectation operators inside $J(X)$ \cite{V_k_r_2019}, needing $\omega$-completeness and quasi-Borel integration rather than domain continuity. Stochastic process laws have also been constructed domain-theoretically, as suprema of valuations over interval-valued paths: discrete-time and Markov processes \cite{edalat1995stochastic}, the Wiener measure \cite{bilokonedalat2014brownian}, and Polish-space probability \cite{mislove2018domains}. This is the closest work to \S\ref{sec:applications-random-streams-of-functions}, and we differ in two ways: our approximants live over the standard-Borel reals, so the suprema are the classical laws directly, where the interval constructions recover them on the maximal elements (\S\ref{sec:alternative-semantics}); and, more importantly, the space of streams is a final coalgebra (Theorem~\ref{finalcoalgebra}), so the processes are programs, with coinduction to reason about them (\S\ref{sec:language}).

\emph{Coalgebraic and Kleisli trace semantics.} Streams as a final coalgebra originate in coalgebraic semantics \cite{rutten}. Theorem~\ref{finalcoalgebra} is reminiscent of the recipe of finite trace semantics in Kleisli categories: lift the functor along a distributive law and solve by least fixed points in ordered homs \cite{mulry1994lifting,hasuojacobssokolova2007}. There the monad is subprobability, where our mass-one $P$ captures the infinite object at full mass (see also~\cite{urabehasuo2018infinite,cirsteaetal2025infinitetrace}). 

\emph{Infinite behaviour by finality.} Recovering infinite behaviours from finite approximations has a recent sheaf-theoretic account \cite{peressotti2025infinite}, amalgamating coherent families of finite observations. It is not yet a semantics for a programming language; ours is (\S\ref{sec:semantics}).
Extension theorems have been internalised in other categorical settings: Kolmogorov products in Markov categories \cite{fritz2020synthetic,fritzrischel2020infinite}, and a functorial Bochner extension theorem over Polish spaces \cite{danosgarnier2015dirichlet}. Neither setting has the function spaces that D1 requires.

\emph{Lazy probabilistic languages.} Lazy evaluation underlies LazyPPL \cite{affinemonads}, whose idiom motivates our language; lazy knowledge compilation instead exploits laziness to accelerate inference for discrete programs \cite{stochastic-lazy-knowledge}. The language is a call-by-value computational metalanguage \cite{moggi1991notions} whose $\mathsf{thunk}$/$\mathsf{force}$ realise the value/computation discipline of call-by-push-value \cite{Levy2022Callbypushvalue}. Probabilistic call-by-push-value has a fully abstract model in probabilistic coherence spaces \cite{ehrhardtasson2019probabilistic}, in a discrete setting without the continuous and function-valued distributions we require; a call-by-need presentation \cite{probcbneed} would match Haskell more literally but leaves the measures unchanged (\S\ref{sec:language}).

\emph{Conclusion.} Our main results are (1) an extension theorem establishing that random streams in $\omegaqbs$ correspond exactly to consistent families of finite marginals (Theorem~\ref{mono-ket}), and (2) a coinduction principle stating that $\mathsf{Stream}(X)$ is the final $(X\times-)_\bot$-coalgebra in $\mathsf{Kleisli}(P)$, and likewise $\mu F$ for every locally continuous $F$ with a distributive law over $P$ (Theorems~\ref{finalcoalgebra} and~\ref{thm:final-app}). These theorems allow i.i.d.\ sequences, Markov chains, L\'evy's construction of Brownian motion, Euler--Maruyama schemes, switching diffusions, and branching Brownian motion to all arise as unique solutions of guarded equations, as random streams or trees of functions. By the impossibility results of \S\ref{sec:alternative-semantics}, these could not have so arisen over $\textbf{Set}$ or $\textbf{Qbs}$ (Proposition~\ref{set-no-final-coalgebra}, Theorem~\ref{qbscounterex}). The coinduction principle also holds in $\textbf{Cpo}$ (Theorem~\ref{finalcoalgebrathm-for-cpo}); we develop the theory in $\omegaqbs$, where the reals are the standard-Borel reals and the laws above are classical laws. Finally, adequacy (Theorem~\ref{adequacy}) guarantees that our lazy higher-order probabilistic language computes precisely these objects.

\begin{acks}
We thank Ohad Kammar for helpful discussions on quasi-Borel spaces, and Matthijs V\'ak\'ar and Hongseok Yang for earlier discussions about some of the questions here. We also thank the POPL and CALCO 2025 reviewers for their careful reviews and suggestions. This work was supported by the Advanced Research + Invention Agency (ARIA) Safeguarded AI Programme, ERC Grant BLAST, and AFOSR under award number FA9550-21-1-0038. Seo Jin Park was supported by a Croucher Scholarship for Doctoral Study from the Croucher Foundation.

\end{acks}

\section*{Disclosure of Use of AI in Research}
The authors used AI assistants to check proofs, search for errors in draft arguments, and explore candidate counterexamples. The authors take full responsibility for all aspects of the paper.

\section*{Data Availability Statement}
The contributions of this paper are mathematical and no software artifact accompanies the paper. The figures of example processes implemented in LazyPPL~\cite{affinemonads} are illustrative only.

\bibliographystyle{ACM-Reference-Format}
\bibliography{sample-base}

\ifextended
\clearpage
\appendix
\relpenalty=10000 \binoppenalty=10000 \emergencystretch=3em 

\section{Deferred Definitions}
\label{app:definitions}

\subsection{The Structures in~$\omegaqbs$}

\begin{figure}[H]
    \begin{tabular}{c c c c}
         $X_1\times X_2$ & $|X_1|\times |X_2|$ &  $\{\alpha :\Omega\rightarrow X_1\times X_2\mid \pi_j\circ \alpha\in M_{X_j}\}$ & \makecell{$(x_1,x_2)\leq (x'_1,x'_2)$ \\ $\iff x_1\leq_{X_1} x'_1\wedge x_2 \leq_{X_2} x'_2$}   \\
         \vspace{5pt}
         $\sum_iX_i$ & $\sum_i|X_i|$ & \makecell{$\{\alpha : \Omega\rightarrow \sum_i X_i\mid\alpha^{-1}\{i\}\in \Sigma_\Omega\,$ \\$\wedge\, \alpha|_{\alpha^{-1}\{i\}}\in M_{X_i}\}$} & $(i,x)\leq (i,x')\iff x\leq_{X_i} x'$  \\
         \vspace{5pt}
         $Y^X$ & $\omegaqbs(X,Y)$ &\makecell {$\{\alpha:\Omega\rightarrow Y^X \mid\mathrm{uncurry}(\alpha)$ \\$\in \omegaqbs(\Omega\times X, Y)\}$} &   $f\leq f'\iff \forall x.f(x)\leq f'(x)$
    \end{tabular}
    \caption{Products, coproducts and function spaces in $\omegaqbs$.}
    \label{fig:omegaqbs-structures}
\end{figure}

\subsection{The Language and Its Constructions}
\subsubsection{Discrete-Time Processes as Programs}\mbox{}

\begin{figure}[H]
    \centering
    \small
\begin{align*}
    & \mathsf{iid}: \mathsf{Prob}(A)\rightarrow  \mathsf{Prob}(\mathsf{Stream}(A)) \\
    &\mathsf{iid}(t) := \mu m. \mathsf{thunk}(\mathsf{do}\{x\leftarrow \mathsf{force}(t);\ s\leftarrow \mathsf{force}(m);\ \mathsf{return}(\mathsf{roll}(x,s))\})\\[6pt]
    &\mathsf{prod}: \mathsf{Stream}(\mathsf{Prob}(A))\rightarrow \mathsf{Prob}(\mathsf{Stream}(A))\\
    &\mathsf{prod} := \mu m. \lambda s. \mathsf{case}\ s\ \mathsf{of}\ \mathsf{roll}(y) \Rightarrow \mathsf{case}\ y\ \mathsf{of}\ (p,s')\\
    &\qquad \Rightarrow \mathsf{thunk}(\mathsf{do}\{x\leftarrow \mathsf{force}(p);\ t\leftarrow \mathsf{force}(m(s'));\ \mathsf{return}(\mathsf{roll}(x,t))\})\}\\
    &\mathsf{markov}:(A\rightarrow\mathsf{Prob}(A))\rightarrow A\rightarrow \mathsf{Prob}(\mathsf{Stream}(A))\\
    &\mathsf{markov}(t) := \mu m.\lambda b. \mathsf{thunk}(\mathsf{do}\{y\leftarrow \mathsf{force}(t(b));\ s\leftarrow \mathsf{force}(m(y));\ \mathsf{return}(\mathsf{roll}(b,s))\})
\end{align*} 
    \caption{The processes of \S\ref{section:omegaqbs-examples} as programs: $\mathsf{iid}$, $\mathsf{prod}$, $\mathsf{markov}$.}
    \label{fig:processes-in-language}
\end{figure}

\subsubsection{The Galton--Watson Branching Process as a Recursive Program}\mbox{}

\begin{figure}[H]
\small
    \centering
\begin{align*}
    &\mathsf{galtonwatson}:(A\rightarrow\mathsf{Prob}(1+(A\times A)))\rightarrow A\rightarrow\mathsf{Prob}(\mathsf{BinTree}(A))\\
    &\mathsf{galtonwatson}(t):=\mu m.\,\lambda b.\,\mathsf{thunk}(\mathsf{do}\{w\leftarrow\mathsf{force}(t(b));\\
&\qquad \mathsf{force}(\mathsf{case}\ w\ \mathsf{of}\ \{
 (0,\_)\Rightarrow \mathsf{thunk}(\mathsf{return}(\mathsf{roll}(b,(0,*)))),\\
&\qquad\qquad (1,(y_1,y_2))\Rightarrow \mathsf{thunk}(\mathsf{do}\{l\leftarrow\mathsf{force}(m(y_1));\ r\leftarrow\mathsf{force}(m(y_2));\\
&\qquad\qquad\qquad\mathsf{return}(\mathsf{roll}(b,(1,(l,r))))\})\})\})
\end{align*}
    \caption{The Galton--Watson process program in \S\ref{sec:language}.}
    \label{fig:gw-process-full-defn}
\end{figure}

\clearpage

\subsubsection{Typing Judgements}\mbox{}
\begin{figure}[H]

\centering
\small
\begin{bprooftree}
\AxiomC{}
\UnaryInfC{$\Gamma,x:A,\Gamma'\vdash_d x : A$}
\end{bprooftree}\qquad
\begin{bprooftree}
\AxiomC{}
\UnaryInfC{$\Gamma\vdash_d * : 1$}
\end{bprooftree} \qquad
\begin{bprooftree}
\AxiomC{$\Gamma\vdash_d t: A_i$}
\RightLabel{$(i\in I)$}
\UnaryInfC{$\Gamma\vdash_d (i,t):\sum_{i\in I}A_i$}
\end{bprooftree}
\vspace{10pt}

\begin{bprooftree}
\AxiomC{}
\UnaryInfC{$\Gamma\vdash_d \mathsf{tt}:\mathsf{Bool}$}
\end{bprooftree}\qquad
\begin{bprooftree}
\AxiomC{}
\UnaryInfC{$\Gamma\vdash_d \mathsf{ff}:\mathsf{Bool}$}
\end{bprooftree}\qquad
\begin{bprooftree}
\AxiomC{$\Gamma\vdash_d b:\mathsf{Bool},\qquad \Gamma\vdash_d e_1:A,\qquad \Gamma\vdash_d e_2:A$}
\UnaryInfC{$\Gamma\vdash_d \mathsf{if}\ b\ \mathsf{then}\ e_1\ \mathsf{else}\ e_2 : A$}
\end{bprooftree}
\vspace{10pt}

\begin{bprooftree}
\AxiomC{$\Gamma\vdash_d t: \sum_{i\in I}A_i,\qquad(\Gamma,x:A_i \vdash_d u_i : B)_{i\in I}$}
\UnaryInfC{$\Gamma\vdash_d \mathsf{case}\ t\ \mathsf{of}\ \{(i,x)\Rightarrow u_i\}_{i\in I}:B$}
\end{bprooftree}\qquad
\begin{bprooftree}
\AxiomC{$\Gamma\vdash_d t: A,\qquad\Gamma \vdash_d u : B$}
\UnaryInfC{$\Gamma\vdash_d (t,u):A\times B$}
\end{bprooftree}
\vspace{10pt}

\begin{bprooftree}
\AxiomC{$\Gamma\vdash_d t:A_1\times A_2$}
\UnaryInfC{$\Gamma\vdash_d \pi_j(t):A_j$}
\end{bprooftree}\qquad
\begin{bprooftree}
\AxiomC{$\Gamma, x:A\vdash_d t:B$}
\UnaryInfC{$\Gamma\vdash_d \lambda x.t : A\rightarrow B$}
\end{bprooftree}\qquad
\begin{bprooftree}
\AxiomC{}
\UnaryInfC{$\Gamma\vdash_d \bot:A$}
\end{bprooftree}\qquad
\begin{bprooftree}
\AxiomC{}
\UnaryInfC{$\Gamma\vdash_d n:\mathbb{Z}$}
\end{bprooftree}\qquad
\begin{bprooftree}
\AxiomC{}
\UnaryInfC{$\Gamma\vdash_d r:\mathbb{R}$}
\end{bprooftree}
\vspace{10pt}

\begin{bprooftree}
\AxiomC{$\Gamma\vdash_d t : A \rightarrow B,\qquad\Gamma\vdash_d u:A$}
\UnaryInfC{$\Gamma\vdash_d t(u) : B$}
\end{bprooftree}\qquad
\begin{bprooftree}
\AxiomC{$\Gamma, x:A\vdash_d t: A$}
\UnaryInfC{$\Gamma\vdash_d \mu x .t : A$}
\end{bprooftree}\qquad
\begin{bprooftree}
\AxiomC{$\Gamma\vdash_d t:A$}
\UnaryInfC{$\Gamma\vdash_p \mathsf{return}(t):A$}
\end{bprooftree}
\vspace{10pt}

\begin{bprooftree}
\AxiomC{$\Gamma\vdash_p t:A,\qquad \Gamma, x:A\vdash_p u:B$}
\UnaryInfC{$\Gamma\vdash_p \mathsf{do}\{x\leftarrow t;\ u\}: B$}
\end{bprooftree}\qquad
\begin{bprooftree}
\AxiomC{$\Gamma\vdash_d t : B[A\mapsto \mu A. B]$}
\UnaryInfC{$\Gamma\vdash_d \mathsf{roll}(t): \mu A. B$}
\end{bprooftree}
\vspace{10pt}

\begin{bprooftree}
\AxiomC{$\Gamma\vdash_d t:A\times B,\qquad \Gamma,x:A,y:B\vdash_d u:C$}
\UnaryInfC{$\Gamma\vdash_d \mathsf{case}\ t\ \mathsf{of}\ (x,y)\Rightarrow u:C$}
\end{bprooftree}\qquad
\begin{bprooftree}
\AxiomC{$\Gamma\vdash_d t:\mu A.B,\qquad\Gamma, x: B[A\mapsto \mu A.B]\vdash_d u:C$}
\UnaryInfC{$\Gamma\vdash_d \mathsf{case}\ t\ \mathsf{of}\ \mathsf{roll}(x)\Rightarrow u:C$}
\end{bprooftree}
\vspace{10pt}

\begin{bprooftree}
\AxiomC{}
\UnaryInfC{$\Gamma\vdash_p \mathsf{flip}:\mathsf{Bool}$}
\end{bprooftree}\qquad
\begin{bprooftree}
\AxiomC{$\Gamma\vdash_p t : 1$}
\UnaryInfC{$\Gamma\vdash_d (>0.5)(t): 1$}
\end{bprooftree}\qquad
\begin{bprooftree}
\AxiomC{}
\UnaryInfC{$\Gamma\vdash_p \mathsf{uniform}:\mathbb{R}$}
\end{bprooftree}\qquad
\begin{bprooftree}
\AxiomC{}
\UnaryInfC{$\Gamma\vdash_p \mathsf{normal}:\mathbb{R}$}
\end{bprooftree}
\vspace{10pt}

\begin{bprooftree}
\AxiomC{$\Gamma\vdash_p t:A$}
\UnaryInfC{$\Gamma\vdash_d \mathsf{thunk}(t):\mathsf{Prob}(A)$}
\end{bprooftree}\qquad
\begin{bprooftree}
\AxiomC{$\Gamma\vdash_d t:\mathsf{Prob}(A)$}
\UnaryInfC{$\Gamma\vdash_p \mathsf{force}(t):A$}
\end{bprooftree}

\caption{The full typing rules of the language.}
\label{fig:typingjudgements}
\end{figure}

\clearpage

\subsection{Semantics of the Language}

\subsubsection{The Value-Space Transformer}\mbox{}

\begin{figure}[H]
\small
    \centering
\[
\begin{aligned}
R'_{1},\,R'_{\mathbb{Z}},\,R'_{\mathbb{R}},\,R'_{\mathsf{Bool}}
  &:= \{(\bot,v)\} \cup \{(c,c)\}\\
R'_{A_1\times A_2}
  &:= \{(\bot,v)\} \cup \{((a_1,a_2),(a_1',a_2')) \mid (a_j,a_j')\in R_{A_j}\}\\
R'_{\Sigma_i A_i}
  &:= \{(\bot,v)\} \cup \{((i,a),(i,a')) \mid (a,a')\in R_{A_i}\}\\
R'_{\mu X.B}
  &:= \{(\bot,v)\} \cup \{(\mathsf{roll}\,v,\mathsf{roll}\,v') \mid
       (v,v')\in R_{B[X\mapsto\mu X.B]}\}\\
R'_{A\to B}
  &:= \{(\bot,v)\} \cup \{(\lambda y.C[\vec v],\ \lambda y.C[\vec v\,']) \mid
       C \text{ a value context},\ (v_i,v_i')\in R_{C_i}\}\\
R'_{\mathsf{Prob}(A)}
  &:= \{(\bot,v)\} \cup \{(\mathsf{thunk}\,C[\vec v],\ \mathsf{thunk}\,C[\vec v\,']) \mid
       (v_i,v_i')\in R_{C_i}\}
\end{aligned}
\]
\[
\begin{aligned}
M'_{\mathbb{R}} &:= \{\alpha : \Omega \to \mathbb{R}_\bot \mid \alpha \text{ Borel measurable}\},
  \quad\text{and analogously at } 1, \mathbb{Z}, \mathsf{Bool};\\
M'_{A_1\times A_2} &:= \{\omega \mapsto (\alpha_1(\omega),\alpha_2(\omega)) \mid \alpha_j \in M_{A_j}\}
  \text{, glued with } \bot \text{ along measurable partitions};\\
M'_{\Sigma_i A_i},\ M'_{\mu X.B} &: \text{analogous, via injections and } \mathsf{roll};\\
M'_{A\to B} &:= \bigl\{\alpha \bigm| \exists \text{ meas.\ partition } (\Omega_n)_{n\in\mathbb{N}},
  \text{ contexts } C_n,\ \beta_{n,i} \in M_{(C_n)_i}, \\
  &\qquad\qquad \alpha|_{\Omega_n}(\omega) = \lambda y.\,C_n[\vec\beta_n(\omega)]
  \ \text{or}\ \alpha|_{\Omega_n} = \bot \bigr\},
  \quad\text{and analogously at } \mathsf{Prob}(A).
\end{aligned}
\]
    \caption{The value-space transformer $\Theta$: all relation and random-element clauses (\S\ref{sec:value-spaces}).}
    \label{fig:theta-transformer}
\end{figure}

\clearpage
\subsubsection{Operational Semantics: Structural Rules}\mbox{}

\begin{figure}[H]
\centering

\small
\begin{minipage}[t]{.48\textwidth}
\[
\begin{aligned}[t]
  &t\Downarrow_d^0\, := \bot \\
  &\bot \Downarrow_d^k\, := \bot \\
  &* \Downarrow_d^{k+1}\, := *\\
  &n \Downarrow_d^{k+1}\, := n \qquad r \Downarrow_d^{k+1}\, := r\\
  &\mathsf{tt} \Downarrow_d^{k+1}\, :=\mathsf{tt}\\
  &\mathsf{ff} \Downarrow_d^{k+1}\, :=\mathsf{ff}\\
  &\lambda x.t \Downarrow_d^{k+1}\,:= \lambda x.t \\
  &(t,u)\Downarrow_d^{k+1}\, := (t\Downarrow_d^k, u\Downarrow_d^k) \\
  &(i,t)\Downarrow_d^{k+1}\, := (i, t\Downarrow_d^k) \\
  &\pi_j(t)\Downarrow_d^{k+1}\, := \begin{cases}
      v_j& \text{if}\ t\Downarrow_d^k\;= (v_1,v_2)\\
      \bot &\text{if}\ t\Downarrow_d^k\;=\bot
  \end{cases} \\
  &t(u) \Downarrow_d^{k+1} := \begin{cases}
      s[x\mapsto u\Downarrow_d^k]\Downarrow_d^k &\text{if}\ t\Downarrow_d^k\;= \lambda x. s\\
      \bot &\text{if}\ t\Downarrow_d^k\;=\bot
  \end{cases} \\
  &\mathsf{roll}(t) \Downarrow_d^{k+1}\, := \mathsf{roll}(t\Downarrow_d^{k})\\
  &\mathsf{if}\ b\ \mathsf{then}\ e_1\ \mathsf{else}\ e_2\Downarrow_d^{k+1} := \begin{cases}
      \bot&b\Downarrow_d^k\;= \bot\\
      e_1\Downarrow_d^k&b\Downarrow_d^k\;= \mathsf{tt}\\
      e_2\Downarrow_d^k&b\Downarrow_d^k\;= \mathsf{ff}
  \end{cases}
\end{aligned}
\]
\end{minipage}%
\hfill
\begin{minipage}[t]{.48\textwidth}
\[
\begin{aligned}[t]
   &\mathsf{case}\ t\ \mathsf{of}\ \{(i,x)\Rightarrow u_i\} \Downarrow_d^{k+1}\, := \\
  &\qquad\begin{cases}
       u_i[x\mapsto v_i]\Downarrow_d^k& \text{if}\ t\Downarrow_d^k\;= (i,v_i)\\
       \bot &\text{if}\ t\Downarrow_d^k\;=\bot
  \end{cases}\\
  &\mathsf{case}\ t\ \mathsf{of}\ (x,y)\Rightarrow u \Downarrow_d^{k+1}\, := \\
  &\qquad \begin{cases}
      u[x\mapsto v_1,y\mapsto v_2]\Downarrow_d^k& \text{if}\ t\Downarrow_d^{k} = (v_1,v_2)\\
      \bot &\text{if}\ t\Downarrow_d^{k} = \bot
  \end{cases} \\
  &\mathsf{case}\ t\ \mathsf{of}\ \mathsf{roll}(x)\Rightarrow u \Downarrow_d^{k+1}\, := \\
  &\qquad \begin{cases}
      u[x\mapsto v]\Downarrow_d^k& \text{where}\ t\Downarrow_d^k\;= \mathsf{roll}(v)\\
      u[x\mapsto \bot]\Downarrow_d^k &\text{if}\ t\Downarrow_d^k\;= \bot
  \end{cases}  \\
  &\mathsf{thunk}(t) \Downarrow_d^{k+1}\, := \mathsf{thunk}(t)\\
  &(>0.5)(t) \Downarrow_d^{k+1}\, := \\
  &\qquad \begin{cases}
      *&\int (\chi_{*}\circ \mathsf{run}_k(t)) d\mathbb{U}^{2^*}>0.5\\
      \bot &\text{otherwise}
  \end{cases}\\
  &\mu x. t\Downarrow_d^{k+1} := t[x\mapsto \mu x.t\Downarrow_d^k]\Downarrow_d^{k+1}
\end{aligned}
\]
\end{minipage}
\vspace{10pt}
\[
\begin{aligned}[t]
  &\mathsf{run}_k(\mathsf{return}(e))(T) := e\Downarrow_d^k \\
  &\mathsf{run}_{k}(\mathsf{do}\{x\leftarrow t;\ u\})(T) := \mathsf{run}_k(u[x\mapsto \mathsf{run}_k(t)(T_1)])(T_2) &&\text{where}\ (T_1,T_2)= \mathsf{splitTree}(T)\\
  &\mathsf{run}_k(\mathsf{flip})(T) := \begin{cases}
      \mathsf{tt} &\text{if}\ \mathsf{root}(T)\leq 1/2\\
      \mathsf{ff} &\text{if}\ \mathsf{root}(T)> 1/2
  \end{cases} \\
  &\mathsf{run}_{k}(\mathsf{uniform})(T) := \mathsf{root}(T)\\
  &\mathsf{run}_{k}(\mathsf{normal})(T) := F^{-1}(\mathsf{root}(T)) &&\text{where}\ F(z) := \frac{1}{\sqrt{2\pi}}\int_{-\infty}^z e^{-\frac{y^2}{2}}dy  \\
  &&&\text{and}\ F^{-1}(0)=F^{-1}(1):=0\\
  &\mathsf{run}_0(\mathsf{force}(e)) := \bot \\
  &\mathsf{run}_{k+1}(\mathsf{force}(e))(T) := \begin{cases}
      \mathsf{run}_k(t)(T) &\text{if}\ e\Downarrow_d^k\;=\mathsf{thunk}(t)\\
      \bot &\text{if}\ e\Downarrow_d^k\;=\bot
  \end{cases}
\end{aligned}
\]

\caption{The structural rules of the finite-fuel evaluators, completing Figure~\ref{fig:finite-operationalsemantics}.}
\label{fig:opsem-structural}
\end{figure}

\clearpage
\subsubsection{Operational Semantics: Worked Examples}\mbox{}

\begin{figure}[H]
\small

\begin{align*}
    &\mathsf{run}_1(\mathsf{force}(\mathsf{iid}(t)))(T)\\
    &= \bot \qquad \because \mathsf{iid}(t)\Downarrow_d^0\; = \bot\\[10pt]
    &\mathsf{run}_2(\mathsf{force}(\mathsf{iid}(t)))(T)\\
    &= \mathsf{run}_1(\mathsf{do}\{x\leftarrow \mathsf{force}(t); s\leftarrow \mathsf{force}(\mathsf{iid}(t)\Downarrow_d^0); \mathsf{return}(\mathsf{roll}(x,s))\})(T)\\
    &= \mathsf{run}_1( \mathsf{do}\{s\leftarrow \mathsf{force}(\bot); \mathsf{return}(\mathsf{roll}(\mathsf{run}_1(\mathsf{force}(t))(T_1), s))\} )(T_2)\\
    &= \mathsf{run}_1(\mathsf{return}(\mathsf{roll}( \mathsf{run}_1(\mathsf{force}(t))(T_1), \mathsf{run}_1(\mathsf{force}(\bot))(T_{21}) )))(T_{22})\\
    &= \mathsf{roll}( \mathsf{run}_1(\mathsf{force}(t))(T_1), \bot )\\[10pt]
    &\mathsf{run}_3(\mathsf{force}(\mathsf{iid}(t)))(T)\\
    &= \mathsf{run}_2(\mathsf{do}\{x\leftarrow \mathsf{force}(t); s\leftarrow \mathsf{force}(\mathsf{iid}(t)\Downarrow_d^1); \mathsf{return}(\mathsf{roll}(x,s))\})(T)\\
    &= \mathsf{run}_2\left( \mathsf{do}\{s\leftarrow \mathsf{force}( \mathsf{iid}(t)\Downarrow_d^1 ); \mathsf{return}(\mathsf{roll}(\mathsf{run}_2(\mathsf{force}(t))(T_1), s))\} \right)(T_2)\\
    &= \mathsf{run}_2\left(\mathsf{return}(\mathsf{roll}( \mathsf{run}_2(\mathsf{force}(t))(T_1), \mathsf{run}_2(\mathsf{force}( \mathsf{iid}(t)\Downarrow_d^1 ))(T_{21}) ))\right)(T_{22})\\
    &= \mathsf{roll}( \mathsf{run}_2(\mathsf{force}(t))(T_1), \mathsf{run}_2(\mathsf{force}( \mathsf{iid}(t)\Downarrow_d^1 ))(T_{21}) )\\
    &= \mathsf{roll}( \mathsf{run}_2(\mathsf{force}(t))(T_1), \mathsf{run}_1(  \mathsf{do}\{ x\leftarrow \mathsf{force}(t); s\leftarrow \mathsf{force}(\bot);\mathsf{return}(\mathsf{roll}(x,s)) \}   )(T_{21}) )\\
    &= \mathsf{roll}( \mathsf{run}_2(\mathsf{force}(t))(T_1), \mathsf{run}_1( \mathsf{do}\{ s\leftarrow \mathsf{force}(\bot); \mathsf{return}(  \mathsf{roll}(\mathsf{run}_1(\mathsf{force}(t))(T_{211}), s  )) \} )(T_{212}) )\\
    &= \mathsf{roll}( \mathsf{run}_2(\mathsf{force}(t))(T_1), \mathsf{run}_1( \mathsf{return}( \mathsf{roll}( \mathsf{run}_1(\mathsf{force}(t))(T_{211}), \mathsf{run}_1 (\mathsf{force}(\bot))(T_{2121}) ) ) )(T_{2122}))\\
    &= \mathsf{roll}( \mathsf{run}_2(\mathsf{force}(t))(T_1),  \mathsf{roll}( \mathsf{run}_1(\mathsf{force}(t))(T_{211}), \bot ) )\\[10pt]
    &\text{Notation: Write}\ (T_1,T_2)\ \text{for}\ \mathsf{splitTree}(T)
\end{align*}

    \caption{The i.i.d. example in Example~\ref{iidtruncation-example}: the unrollings for $k=1,2,3$.}
    \label{fig:iid-truncation-unrolling}
\end{figure}

\begin{figure}[H]
\small
    \begin{align*}
        &\mathsf{hasOne}: \mathsf{Stream}(\mathsf{Bool})\rightarrow 1 \\
        &\mathsf{hasOne}:= \mu f.\lambda s.\ \mathsf{case}\ s\ \mathsf{of}\
\mathsf{roll}(y)\Rightarrow \mathsf{case}\ y\ \mathsf{of}\ (x,s')
\Rightarrow \mathsf{if}\ x\ \mathsf{then}\ *\ \mathsf{else}\ f(s')\\
        & \mathsf{flipUntilOne}:\mathsf{Prob}(1)\\
        &\mathsf{flipUntilOne}:= \mathsf{thunk}(\mathsf{do}\{s \leftarrow \mathsf{force}(\mathsf{iid}(\mathsf{thunk}(\mathsf{flip})));\ \mathsf{return}(\mathsf{hasOne}(s))\})
    \end{align*}

    \caption{The $>0.5$ example in Example~\ref{ex:0.5-example}: By a similar reasoning to Example~\ref{iidtruncation-example}, it can be shown that $(>0.5)(\mathsf{force}(\mathsf{flipUntilOne}))\Downarrow_d^{k+1}$ is $*$ (terminates) if and only if the probability that there is at least one $1$ in an i.i.d.\ sequence of $k$ Bernoulli(0.5) trials exceeds 0.5. Then $(>0.5)(\mathsf{force}(\mathsf{flipUntilOne}))\Downarrow_d\;:= \sup_k (>0.5)(\mathsf{force}(\mathsf{flipUntilOne}))\Downarrow_d^{k+1}$ is $*$ if and only if the probability that there is at least one $1$ in an \textit{infinite} i.i.d.\ sequence of Bernoulli(0.5) trials exceeds 0.5.}
    \label{fig:0.5-example-unrolling}
\end{figure}

\clearpage

\subsubsection{Denotational Semantics: Structural Clauses}\mbox{}

\begin{figure}[H]
\centering

\small
\begin{minipage}[t]{.52\textwidth}
\[
\begin{aligned}[t]
  &\llbracket \bot \rrbracket_\gamma := \bot\\
  &\llbracket x \rrbracket_{\gamma, a, \gamma'} := a\\
  &\llbracket * \rrbracket_\gamma := *\\
  &\llbracket n \rrbracket_\gamma := n \qquad \llbracket r \rrbracket_\gamma := r\\
  &\llbracket \mathsf{ff} \rrbracket_\gamma := *_0 \\
  &\llbracket \mathsf{tt} \rrbracket_\gamma := *_1 \\
  &\llbracket (i,t) \rrbracket_{\gamma} := (i,\llbracket t \rrbracket_\gamma)\\
  &\llbracket (t,u) \rrbracket_\gamma := (\llbracket t \rrbracket_\gamma, \llbracket u \rrbracket_\gamma)\\
  &\llbracket \lambda x.t \rrbracket_\gamma := \lambda a. \llbracket t\rrbracket_{\gamma,a}\\
  &\llbracket t(u) \rrbracket_\gamma := \llbracket t \rrbracket_\gamma( \llbracket u \rrbracket_\gamma)\\
  &\llbracket \mathsf{roll}(t)\rrbracket_\gamma := \mathsf{roll}(\llbracket t \rrbracket_\gamma)\\
  &\llbracket \pi_j(t) \rrbracket_\gamma := \begin{cases}
      \pi_j(\llbracket t \rrbracket_\gamma) &\llbracket t \rrbracket_\gamma\neq \bot\\
      \bot & \llbracket t \rrbracket_\gamma = \bot
  \end{cases}\\
  &\llbracket \mu x.t\rrbracket_\gamma := \mathrm{lfp}\,(\lambda a. \llbracket t\rrbracket_{\gamma, a})\\
  &\llbracket \mathsf{if}\ b\ \mathsf{then}\ e_1\ \mathsf{else}\ e_2 \rrbracket_\gamma := \begin{cases}
      \bot &\llbracket b\rrbracket_\gamma = \bot\\
      \llbracket e_1\rrbracket_\gamma &\llbracket b\rrbracket_\gamma = *_1\\
      \llbracket e_2\rrbracket_\gamma &\llbracket b\rrbracket_\gamma = *_0
  \end{cases}
\end{aligned}
\]
\end{minipage}%
\hfill
\begin{minipage}[t]{.46\textwidth}
\[
\begin{aligned}[t]
  &\llbracket \mathsf{case}\ t\ \mathsf{of}\ \{(i,x)\Rightarrow u_i\}_{i\in I} \rrbracket_\gamma := \\
  &\qquad\begin{cases}
      \llbracket u_i\rrbracket_{\gamma, a} &\llbracket t\rrbracket_\gamma = (i,a)\\
      \bot &\llbracket t\rrbracket_\gamma=\bot
  \end{cases} \\
  &\llbracket \mathsf{case}\ t\ \mathsf{of}\ (x,y)\Rightarrow u \rrbracket_\gamma := \\
  &\qquad\begin{cases}
      \llbracket u\rrbracket_{\gamma, a, b}& \llbracket t\rrbracket_\gamma = (a,b)\\
      \bot &\llbracket t\rrbracket_\gamma=\bot
  \end{cases} \\
  &\llbracket \mathsf{case}\ t\ \mathsf{of}\ \mathsf{roll}(x)\Rightarrow u
\rrbracket_\gamma := \llbracket u\rrbracket_{\gamma,\,
\mathsf{roll}^{-1}(\llbracket t\rrbracket_\gamma)}\\
  &\llbracket \mathsf{return}(t) \rrbracket_\gamma := \eta(\llbracket t \rrbracket_\gamma) \\
  &\llbracket \mathsf{do}\{x\leftarrow t;\ u\} \rrbracket_\gamma := \llbracket t \rrbracket_\gamma\triangleright \lambda a. \llbracket u\rrbracket_{\gamma, a}\\
  &\llbracket \mathsf{thunk}(t) \rrbracket_\gamma := \llbracket t\rrbracket_\gamma\\
  &\llbracket \mathsf{force}(t) \rrbracket_\gamma := \llbracket t\rrbracket_\gamma \\
  &\llbracket \mathsf{flip} \rrbracket_\gamma := \mathrm{Bernoulli}(0.5) \\
  &\llbracket \mathsf{uniform} \rrbracket_\gamma := \mathbb{U}\\
  &\llbracket \mathsf{normal} \rrbracket_\gamma := \mathcal{N}(0,1)\\
  &\llbracket (>0.5)(t)\rrbracket_\gamma := \begin{cases}
      *&\llbracket t\rrbracket_\gamma(\chi_{*})>0.5\\
      \bot &\text{otherwise}
  \end{cases}
\end{aligned}
\]
\end{minipage}

\caption{The structural clauses of the denotational semantics, completing Figure~\ref{fig:denotationalsemantics}.}
\label{fig:denotational-structural}
\end{figure}

\subsubsection{The Logical Relation}\mbox{}

\begin{figure}[H]
    \centering
    \small
\begin{align*}
    &*\trianglelefteq^{\Gamma\vdash 1}_d\;* \qquad n\trianglelefteq^{\Gamma\vdash \mathbb Z}_d\;n \qquad r\trianglelefteq^{\Gamma\vdash \mathbb R}_d\;r \qquad
    \mathsf{tt}\trianglelefteq^{\Gamma\vdash \mathsf{Bool}}\mathsf{tt}\qquad 
    \mathsf{ff}\trianglelefteq^{\Gamma\vdash \mathsf{Bool}}\mathsf{ff}\\
    &(a_1,a_2)\trianglelefteq^{\vdash A_1\times A_2}_d\; (e_1,e_2)\iff a_1 \trianglelefteq^{\Gamma\vdash A_1}_d\; e_1\; \wedge \; a_2 \trianglelefteq^{\Gamma\vdash A_2}_d\;e_2\\
    & (i,a)\trianglelefteq^{\vdash \sum_iA_i}_d\;(i,e)\iff a\trianglelefteq^{\Gamma\vdash A_i}_d\;e\\
    &\mathsf{roll}(a)\trianglelefteq^{\Gamma\vdash \mu A.B}_d\; \mathsf{roll}(e)\iff a \trianglelefteq^{\vdash B[A\mapsto \mu A.B]}_d\; e\\
    &\Lambda(k)\trianglelefteq^{\vdash A\rightarrow B}_d\; \lambda x.e \iff k \leq \llbracket e \rrbracket\;\wedge\; k \trianglelefteq^{x:A\vdash B}_d\;e\\
    &m \trianglelefteq^{\vdash \mathsf{Prob}(A)}_d \mathsf{thunk}(t)\iff m(g)\leq (t\Downarrow_p)(h) \ \text{for all}\ \trianglelefteq^{A}\text{-compatible}\ (g,h)\\
    &b \trianglelefteq_d^{\,\Gamma\vdash A} e \iff
  \forall\,\bigl((a_x, I_x)\in{\trianglelefteq_{A_x}}\bigr)_{x\in\Gamma}.\
  b\,(a_x)_{x}\ \trianglelefteq_d^{\,\vdash A}\ e[(x\mapsto I_x)_{x}]\\
    &m \trianglelefteq^{\vdash A}_p\; t \iff
  m(g)\leq (t\Downarrow_p)(h)
  \ \text{for all}\ \trianglelefteq^{A}\text{-compatible}\ (g,h)\\
    &k \trianglelefteq_p^{\,\Gamma\vdash A} t \iff
  \forall\,\bigl((a_x, I_x)\in{\trianglelefteq_{A_x}}\bigr)_{x\in\Gamma}.\
  k\,(a_x)_{x}\ \trianglelefteq_p^{\,\vdash A}\ t[(x\mapsto I_x)_{x}]
\end{align*}
    
    \caption{The defining clauses of the logical relations $\trianglelefteq_d$ and $\trianglelefteq_p$ (Lemma~\ref{lem:logicalrelation}). A pair of observables $g\in\omegaqbs(\llbracket A\rrbracket,\mathbb W)$, $h\in\omegaqbs(\mathsf{Val}^{\vdash A},\mathbb W)$ is \emph{$\trianglelefteq^{A}$-compatible} if $g(a)\le h(I)$ for all $(a,I)\in{\trianglelefteq^{A}}$; every $\trianglelefteq^{A}$-respecting $f$ yields the compatible pair $(f,\,f\circ\overline{\llbracket-\rrbracket})$.}
    \label{fig:relations}
\end{figure}

\clearpage
\section{Deferred Proofs}
\label{app:proofs}

\subsection{Proofs for \S\ref{sec:omegaqbs-pty-monad}}

\begin{lemma}[Closure induction]\label{lem:closure-induction}
Let~$Z$ be an~$\omega$cpo.
\begin{enumerate}
\item For~$G\subseteq Z$, there is a least subset
$\mathrm{Cl}_\omega(G)\subseteq Z$ containing~$G$ and closed under suprema
of~$\omega$-chains. Consequently, if~$Q\subseteq Z$ contains~$G$ and is
closed under suprema of~$\omega$-chains, then $\mathrm{Cl}_\omega(G)\subseteq Q$.
\item For~$G\subseteq Z^\Omega$, there is a least subset
$\mathrm{Cl}(G)\subseteq Z^\Omega$ containing~$G$ and closed under
pointwise suprema of~$\omega$-chains and under countable gluings along
measurable partitions of~$\Omega$. Consequently, any~$Q\subseteq Z^\Omega$
containing~$G$ and closed under both operations contains~$\mathrm{Cl}(G)$.
\end{enumerate}
\end{lemma}
\begin{proof}
In each case the closed supersets include the full ambient set and are
stable under arbitrary intersections, so a least one exists; the induction
principle is its minimality.
\end{proof}

\begin{lemma}[Countable mixtures]\label{lem:mixtures}
For $m_i\in P(X)$ and weights~$w_i\ge0$ with $\sum_i w_i=1$, the pointwise
mixture $\sum_i w_i m_i$ lies in~$P(X)$.
\end{lemma}
\begin{proof}
First, binary (hence finite) mixtures: mixing is Scott-continuous in each
argument, and a mixture $w\,[\beta_1]+(1{-}w)\,[\beta_2]$ of laws of random
elements is the law of the random element glued from~$\beta_1,\beta_2$
along a seed split of masses~$w,1{-}w$; so the property follows by closure
induction (Lemma~\ref{lem:closure-induction}(1)) in each argument. Second,
every $m\in P(X)$ dominates some $s\in S(X)$: the set of elements dominating
an~$S(X)$-element contains~$S(X)$ and is closed under suprema of chains, so
it contains~$P(X)$ by Lemma~\ref{lem:closure-induction}(1). Now choose
$s_i\in S(X)$ with~$s_i\le m_i$, and set
$\nu_N := \sum_{i\le N} w_i m_i + \sum_{i>N} w_i s_i$. The tail is a
countable mixture of~$S(X)$-elements, hence in~$S(X)$ by seed-gluing, so
each $\nu_N\in P(X)$ as a finite mixture. Moreover
$\nu_{N+1}-\nu_N = w_{N+1}(m_{N+1}-s_{N+1})\ge0$ pointwise, so~$(\nu_N)_N$
is an~$\omega$-chain, and $\sup_N \nu_N = \sum_i w_i m_i$: on observables~$f$ with $\sum_i w_i m_i(f)=\infty$ both sides are infinite, and otherwise
the discrepancy $\sum_{i>N}w_i(m_i-s_i)(f)\le\sum_{i>N}w_i m_i(f)\to0$.
Hence $\sum_i w_i m_i\in P(X)$.
\end{proof}

\begin{proof}[Proof of Proposition~\ref{prop:monad}]
Throughout, fix $\varphi:\Omega\cong\Omega^2$, a measure-preserving Borel
isomorphism (standard Borel~\cite{kallenberg}), and write
$\varphi=\langle\varphi_1,\varphi_2\rangle$.

\emph{$P(X)$ is an~$\omega$qbs.}
$P(X)$ is closed under suprema of~$\omega$-chains by construction, and
inherits its partial order from~$J(X)$; $M_{P(X)}$ is closed under pointwise
suprema of~$\omega$-chains by construction. The gluing axiom and the compatibility axiom for~$M_{P(X)}$ hold by construction of~$\mathrm{Cl}$. Constants: for $p\in P(X)$, by Lemma~\ref{lem:closure-induction}(1) on~$p$, for $p\in S(X)$ given by~$\alpha\in M_X$, the constant~$\lambda\omega.p$ lies in~$M_{S(X)}$ via $\beta(\omega,\omega'):=\alpha(\omega')$, and constants at chain suprema are pointwise suprema of constants. Precomposition with measurable~$\phi:\Omega\to\Omega$: by Lemma~\ref{lem:closure-induction}(2), on~$M_{S(X)}$ replace~$\beta$ by $\beta\circ(\phi\times\mathrm{id})$; precomposition commutes with pointwise suprema; and $(\mathrm{glue}_i\,\gamma_i)\circ\phi = \mathrm{glue}_i(\gamma_i\circ\phi)$ along the partition $(\phi^{-1}\Omega_i)_i$.

\emph{$\eta$ restricts.}
$\eta(x)=(f\mapsto f(x))=\bigl(f\mapsto\int f\circ(\lambda\omega.x)\bigr)\in
S(X)$ since~$\mathbb U$ is a probability measure. For~$\alpha\in M_X$,
$\eta\circ\alpha\in M_{S(X)}$ via $\beta(\omega,\omega'):=\alpha(\omega)$.
Monotonicity and Scott-continuity of~$\eta$ hold because every
$f\in\omegaqbs(X,\mathbb W)$ is monotone and Scott-continuous. Hence
$\eta_X\in\omegaqbs(X,P(X))$.

\emph{$\triangleright$ restricts.}
Let $t\in\omegaqbs(X,P(Y))$; we show $m\triangleright t\in P(Y)$ for all
$m\in P(X)$, by closure induction on~$m$. For the closure step, if
$m=\sup_n m_n$ then
$(m\triangleright t)(f)=\sup_n m_n(\lambda x.t(x)(f))$, so $m\triangleright t=\sup_n(m_n\triangleright t)\in P(Y)$ by the induction hypothesis. For the base case $m=(f\mapsto\int f\circ\alpha)$ with~$\alpha\in M_X$, note $\gamma:=t\circ\alpha\in M_{P(Y)}$ and
\[
  (m\triangleright t)(f)\;=\;\int_\Omega \gamma(\omega)(f)\,d\mathbb U(\omega),
\]
and we argue by an inner closure induction on $\gamma\in M_{P(Y)}$. If
$\gamma\in M_{S(Y)}$, witnessed by $\beta\in\mathbf{Qbs}(\Omega^2,Y)$, then
by Tonelli and the isomorphism~$\varphi$,
\[
  (m\triangleright t)(f)
  =\int_\Omega\!\!\int_\Omega f(\beta(\omega,\omega'))\,
   d\mathbb U(\omega')\,d\mathbb U(\omega)
  =\int_\Omega f\bigl(\beta(\varphi(\omega))\bigr)\,d\mathbb U(\omega),
\]
which lies in~$S(Y)$ via $\beta\circ\varphi\in M_Y$. If
$\gamma=\sup_n\gamma_n$, then by monotone convergence
$(m\triangleright t)(f)=\sup_n\int\gamma_n(\omega)(f)\,d\mathbb U(\omega)$,
a supremum of an~$\omega$-chain in~$P(Y)$ by the induction hypothesis. 

If~$\gamma$ is glued from~$(\gamma_i)_i$ along the partition~$(\Omega_i)_i$
with $w_i:=\mathbb U(\Omega_i)$, choose for each~$i$ with~$w_i>0$ a
measure isomorphism $\phi_i:(\Omega,\mathbb U)\cong(\Omega_i,\tfrac1{w_i}\mathbb U|_{\Omega_i})$;
then
\[
  (m\triangleright t)(f)
  =\sum_i \int_{\Omega_i}\gamma_i(\omega)(f)\,d\mathbb U(\omega)
  =\sum_i w_i \int_\Omega (\gamma_i\circ\phi_i)(\omega)(f)\,d\mathbb U(\omega),
\]
a countable mixture of elements of~$P(Y)$ (each integral is in~$P(Y)$ by
the induction hypothesis applied to $\gamma_i\circ\phi_i\in M_{P(Y)}$) and
hence in~$P(Y)$ by Lemma~\ref{lem:mixtures}.
$\triangleright$ is moreover an~$\omegaqbs$ morphism
$P(Y)^X\to P(Y)^{P(X)}$ since it is the restriction of the
continuation monad's bind, a morphism by Cartesian closure; monotonicity and
continuity are inherited from the pointwise order, and preservation of
random elements ($\alpha\in M_{P(X)}\Rightarrow
\lambda\omega.\,\alpha(\omega)\triangleright t\in M_{P(Y)}$) follows by the
same two-level closure induction, tracking the witnesses~$\beta$.

\emph{Monad laws.} The unit and associativity laws hold in~$J$ and $P(X)\subseteq J(X)$ carries the restricted operations, so they hold in~$P$.

\emph{Commutativity.} For $m\in P(X)$, $p\in P(Y)$, and
$f\in\omegaqbs(X\times Y,\mathbb W)$, we must show
\[
  m(\lambda x.\,p(\lambda y.\,f(x,y)))\;=\;p(\lambda y.\,m(\lambda x.\,f(x,y))).
\]
We perform closure induction on~$m$ and~$p$ simultaneously: both sides are
Scott-continuous in each argument separately, so the property is closed under chain suprema in each argument; and for the base case~$m=\int\!\circ\,\alpha$, $p=\int\!\circ\,\gamma$ with~$\alpha\in M_X$,
$\gamma\in M_Y$, both sides equal
$\int_{\Omega^2} f(\alpha(\omega),\gamma(\omega'))\,
d(\mathbb U\otimes\mathbb U)(\omega,\omega')$ by Tonelli.
\end{proof}

\begin{proof}[Proof of Proposition~\ref{affinity}]
    Let $A := \{v\in J(X)\mid \forall c\in\mathbb{W}.\ v(\lambda x.c)=c\}$. First, $S(X)\subseteq A$: for $v = (f\mapsto \int f\circ\alpha)$ we have
$v(\lambda x.c)=\int (\lambda x.c)\circ \alpha = c$. Second, $A$ is closed under suprema of~$\omega$-chains: evaluation at~$\lambda x.c$ is Scott-continuous in~$J(X)$, so for a chain $(v_n)_n\subseteq A$, $(\sup_n v_n)(\lambda x.c)=\sup_n v_n(\lambda x.c)=\sup_n c = c$. By Lemma~\ref{lem:closure-induction}, with $Z=J(X)$ and $G=S(X)$, it follows that $P(X)\subseteq A$.
\end{proof}

\subsection{Proofs for \S\ref{sec:extensiontheorem}}

\begin{proof}[Proof of Theorem~\ref{mono-ket}]
    Note for all $m\in P(\mathsf{Stream}(X))$ and~$n$,
    \[P(\mathsf{trunc}_n)(P(\mathsf{approx}_{n+1})(m)) = P(\mathsf{approx}_n)(m),\]
    meaning $(P(\mathsf{approx}_n)(m))_n\in \mathsf{Cons}(X)$. By Lemma~\ref{consistent-marginals-implies-is-limit-of-marginals}, it follows that $$\mathsf{ext}(\mathsf{marg}(m)) = \sup_n P(\mathsf{extend}_n)(P(\mathsf{approx}_n)(m))=m $$
    Note for all~$k$,
    $$P(\mathsf{approx}_k)(\mathsf{ext}(\vec{m})) = P(\mathsf{approx}_k)(\sup_n P(\mathsf{extend}_n)(m_n)) = \sup_n P(\mathsf{approx}_k\circ \mathsf{extend}_n)(m_n)$$
    For~$n\geq k$, $\mathsf{approx}_k\circ \mathsf{extend}_n = \mathsf{trunc}_k\circ \cdots \circ \mathsf{trunc}_{n-1}$, and consistency $P(\mathsf{trunc}_j)(m_{j+1})=m_j$ telescopes to $P(\mathsf{approx}_k\circ \mathsf{extend}_n)(m_n) = m_k$. For~$n< k$,
    \begin{align*}
    P(\mathsf{approx}_k\circ \mathsf{extend}_n)(m_n)&=P(\mathsf{incl}_{k-1}\circ\cdots \circ \mathsf{incl}_n)(m_n)\\
    &= P(\mathsf{incl}_{k-1}\circ\cdots \circ \mathsf{incl}_n\circ \mathsf{trunc}_n\circ \cdots \circ \mathsf{trunc}_{k-1})(m_k) \leq m_k
    \end{align*}
    by telescoping as $\mathsf{incl}_j\circ \mathsf{trunc}_j\leq \mathrm{id}$ for all~$j$. Hence it follows that
    \[P(\mathsf{approx}_k)(\mathsf{ext}(\vec{m}))=\sup_n P(\mathsf{approx}_k\circ \mathsf{extend}_n)(m_n) = m_k\]
    for all~$k$, in particular implying that $\mathsf{marg}(\mathsf{ext}(\vec{m}))=\vec{m}$.
\end{proof}

\subsection{Proofs for \S\ref{section:omegaqbs-examples}}

\begin{proof}[Proof of Proposition~\ref{iid-uniqueness}]

    Unrolling~$m$ $n$ times, we have that for all~$n\geq 1$, $$m = p^{n\otimes}\triangleright \lambda (x_1,\dots,x_n). m \triangleright \lambda s. \eta(x_1,\dots,x_n, s)$$
    Hence
    \begin{align*}
        P(\mathsf{approx}_{n}(m))&= m \triangleright \lambda s. \eta(\mathsf{approx}_{n}(s))\\
        &= (p^{n\otimes}\triangleright \lambda (x_1,\dots,x_{n}). m \triangleright \lambda s. \eta(x_1,\dots,x_{n}, s))\triangleright \lambda s. \eta(\mathsf{approx}_{n}(s))\\
        &= p^{n\otimes}\triangleright \lambda (x_1,\dots,x_{n}). m \triangleright \lambda s.\eta(x_1,\cdots,x_{n})
    \end{align*}
    Hence for all~$n$, $P(\mathsf{approx}_{n+1})(m)=p^{(n+1)\otimes}=p^{n\otimes}\otimes p = P(\mathsf{approx}_n)(m)\otimes p$, and $m\in \mathsf{ITProc}(X)$.
    As $P(\mathsf{approx}_n)(m) = P(\mathsf{approx}_n)(\mathsf{iid}(p))$ for all~$n$, by Theorem~\ref{ket-for-ionescutulcea}, $m =\mathsf{iid}(p) $.
\end{proof}

\subsubsection{Product Measures}

Given a stream of distributions, the~$n$-th marginal is the product measure of the first~$n$ (truncating at~$\bot$ when the input is a partial list of length~$k$):
\begin{align*}
    &\mathsf{prod}_n : \mathsf{Stream}(P(X))\rightarrow P(\mathsf{List}_n(X))\\
    &\mathsf{prod}_n (p_1,\dots,p_k,\bot) := p_1\otimes \cdots \otimes p_{\min(n,k)}\\
    &\mathsf{prod}_n (p_1,p_2,\dots) := p_1\otimes\dots\otimes p_n
\end{align*}
and
$\mathsf{prod} := \sup_{n\ge1} P(\mathsf{extend}_n)\circ\mathsf{prod}_n$. Hence for all $s\in P(X)^{\mathbb N}$, $\mathsf{prod}(s) \in \mathsf{ITProc}(X)$.

\subsubsection{Markov Chains}

Given a kernel $t : P(X)^X$ and a start state, a Markov chain advances by one
transition per step:
\begin{align*}
    &\mathsf{markov}_n : P(X)^X \rightarrow P(\mathsf{List}_n(X))^X\\
    &\mathsf{markov}_1 (t) := \lambda b. \eta(b)\\
    &\mathsf{markov}_{n+1}(t) := \lambda b. \mathsf{markov}_n(t)(b)\triangleright \lambda (x_1,\dots,x_n). t(x_n)\triangleright \lambda y. \eta(x_1,\dots,x_n,y)
\end{align*}
and $\mathsf{markov} := \sup_{n\ge1} P(\mathsf{extend}_n)\circ\mathsf{markov}_n$. Hence, for all $t:X\rightarrow P(X)$ and~$b\in  X$, $\mathsf{markov}(t)(b)\in \mathsf{ITProc}(X)$.

\subsection{Proofs for \S\ref{subsec:finalcoalgebra}}

\begin{proof}[Proof of Theorem~\ref{finalcoalgebra}]
We can easily show existence of the arrow to the final coalgebra via fixed points:
\begin{align*}
    \mathsf{finalop}:\ &\left(P((X\times A)_\bot)^A\rightarrow P(\mathsf{Stream}(X))^A\right)\rightarrow \left(P((X\times A)_\bot)^A\rightarrow P(\mathsf{Stream}(X))^A\right)\\
    \mathsf{finalop}:\ &f \mapsto \lambda c. \lambda a. c(a)\triangleright \lambda w. \begin{cases}
        \eta(\bot)&\text{if }w = \bot\\
        f(c)(b)\triangleright \lambda s. \eta(x,s)&\text{if }w=(x,b)\in X\times A
    \end{cases}\\
    \mathsf{final}:=\ & \sup_n \mathsf{finalop}^n(\lambda c. \lambda a.\eta(\bot)): P((X\times A)_\bot)^A\rightarrow P(\mathsf{Stream}(X))^A
\end{align*}
This provides us with a morphism $\mathsf{final}(c): A\rightarrow P(\mathsf{Stream}(X))$ for any $c:A\rightarrow P((X\times A)_\bot)$, so that the following diagram commutes in $\mathsf{Kleisli}(P)$:
\begin{center}
    \begin{tikzcd}
A \arrow[rr, "c"] \arrow[d, "\mathsf{final}(c)"]       &  & (X\times A)_\bot \arrow[d, "{\bar F(\mathsf{final}(c))}"] \\ 
\mathsf{Stream}(X) \arrow[rr, "\cong"] &  & (X\times \mathsf{Stream}(X))_\bot         
\end{tikzcd}
\end{center}

To prove uniqueness, suppose $d:A\rightarrow P(\mathsf{Stream}(X))$ is another morphism such that the diagram above commutes with~$d$ in place of $\mathsf{final}(c)$.
The idea is that any coalgebra map~$d$ has the same finite marginals as $\mathsf{final}(c)$: both are read off by the $\mathsf{markov}_n$ unrolling, so Theorem~\ref{mono-ket} forces them equal.

$P(\mathsf{approx}_1)(d(a)) = c(a) \triangleright \lambda w.\begin{cases}
    \eta(\bot) &w=\bot\\
    \eta(x) &w=(x,-)
\end{cases} = P(\mathsf{approx}_1)(\mathsf{final}(c)(a))$, and for all~$n\geq 1$,
\[
  P(\mathsf{approx}_{n+1})(d(a))=c(a)\triangleright\lambda w.\,
  \begin{cases}
    \eta(\bot)& w=\bot,\\
    P(\mathsf{approx}_n)(d(a'))\triangleright\lambda l. \eta(x,l) & w=(x,a')
  \end{cases}
\]
Hence by induction, $P(\mathsf{approx}_n)(d(a)) = P(\mathsf{approx}_n)(\mathsf{final}(c)(a))$ for all~$n\geq 1$. By Theorem~\ref{mono-ket}, this means $d(a) = \mathsf{final}(c)(a)$ for all~$a\in A$, and it follows that $d = \mathsf{final}(c)$.
\end{proof}

\subsection{Proofs for \S\ref{subsec:general}}

We use the standard bilimit identities~\cite{smyth1982category,fioreplotkin}:
\begin{align}\label{eq:cone}
\begin{split}
    &\mathsf{extend}_{n+1}\circ e_n=\mathsf{extend}_n,\quad
      \mathsf{approx}_n=p_n\circ\mathsf{approx}_{n+1},\\
    &\mathsf{approx}_n\circ\mathsf{extend}_n=\mathrm{id},\quad
      \mathsf{approx}_{n+1}=F(\mathsf{approx}_n)\circ\mathsf{out}.
\end{split}
\end{align}

\begin{lemma}[Bilimit relations]\label{lem:bilimit}
$\pi_n\le\pi_{n+1}\le\mathrm{id}_{\mu F}$ and $\sup_n\pi_n=\mathrm{id}_{\mu F}$; moreover~$\rho_n=p_n$, $\rho_n\circ\mathsf{approx}_{n+1}=\mathsf{approx}_n$, and
$\mathsf{extend}_n\circ\rho_n\le\mathsf{extend}_{n+1}$.
\end{lemma}

\begin{proof}[Proof of Lemma~\ref{lem:bilimit}]
The statements about~$\pi_n$ are the limit--colimit coincidence for locally continuous functors~\cite{smyth1982category,fioreplotkin}. For the rest, using \eqref{eq:cone},
\[\rho_n=\mathsf{approx}_n\circ\mathsf{extend}_{n+1}
=p_n\circ\mathsf{approx}_{n+1}\circ\mathsf{extend}_{n+1}=p_n;\]
hence
\[\rho_n\circ\mathsf{approx}_{n+1}=p_n\circ\mathsf{approx}_{n+1}=\mathsf{approx}_n
\quad\text{and}\quad
\mathsf{extend}_n\circ\rho_n=\mathsf{extend}_{n+1}\circ e_n\circ p_n
\le\mathsf{extend}_{n+1}\]
since $e_n\circ p_n\le\mathrm{id}$ and $\mathsf{extend}_{n+1}$ is monotone.
\end{proof}

\begin{lemma}[Determinacy]\label{lem:det}
For all $m\in P(\mu F)$, $\mathsf{ext}(\mathsf{marg}(m))=m$. Hence~$\mathsf{marg}$ is a monomorphism and $\mathsf{marg}(m)\in\mathsf{Cons}(\mu F)$.
\end{lemma}

\begin{proof}[Proof of Lemma~\ref{lem:det}]
For~$f\in\mathbb W^{\mu F}$, using continuity of~$m$ and~$f$ and Lemma~\ref{lem:bilimit},
\[
  \mathsf{ext}(\mathsf{marg}(m))(f)
  =\sup_n m(f\circ\pi_n)
  =m\bigl(f\circ\textstyle\sup_n\pi_n\bigr)=m(f).
\]
Injectivity of~$\mathsf{marg}$ follows. Finally
\[P(\rho_n)(\mathsf{marg}(m)_{n+1})=P(\rho_n\circ\mathsf{approx}_{n+1})(m)
=P(\mathsf{approx}_n)(m)=\mathsf{marg}(m)_n,\]
so $\mathsf{marg}(m)\in\mathsf{Cons}(\mu F)$.
\end{proof}

\begin{lemma}[Reconstruction]\label{lem:rec}
For $(m_n)_n\in\mathsf{Cons}(\mu F)$ the measures $P(\mathsf{extend}_n)(m_n)$ form an~$\omega$-chain, so $\mathsf{ext}((m_n))$ exists, and $\mathsf{marg}(\mathsf{ext}((m_n)))=(m_n)$.
\end{lemma}

\begin{proof}[Proof of Lemma~\ref{lem:rec}]
By Lemma~\ref{lem:bilimit}, $\mathsf{extend}_n\circ\rho_n\le\mathsf{extend}_{n+1}$, so with
$P(\rho_n)(m_{n+1})=m_n$,
\[
  P(\mathsf{extend}_n)(m_n)=P(\mathsf{extend}_n\circ\rho_n)(m_{n+1})
  \le P(\mathsf{extend}_{n+1})(m_{n+1}),
\]
an ascending chain. For recovery, for~$n\ge k$ we have by \eqref{eq:cone}
$\mathsf{approx}_k\circ\mathsf{extend}_n=p_k\circ\cdots\circ p_{n-1}$, and consistency $P(p_j)(m_{j+1})=m_j$ telescopes to $P(\mathsf{approx}_k\circ\mathsf{extend}_n)(m_n)=m_k$;
for~$n<k$, $\mathsf{approx}_k\circ\mathsf{extend}_n=e_{k-1}\circ\cdots\circ e_n$ gives a term below~$m_k$ in the ascending chain. Hence, by continuity of $P(\mathsf{approx}_k)$,
\[
  P(\mathsf{approx}_k)(\mathsf{ext}((m_n)))
  =\sup_n P(\mathsf{approx}_k\circ\mathsf{extend}_n)(m_n)=m_k. \qedhere
\]
\end{proof}

\begin{proof}[Proof of Theorem~\ref{thm:ext-app}]
Lemma~\ref{lem:det} gives $\mathsf{ext}\circ\mathsf{marg}=\mathrm{id}$ and
$\mathsf{marg}(P(\mu F))\subseteq\mathsf{Cons}(\mu F)$; Lemma~\ref{lem:rec} gives $\mathsf{marg}\circ\mathsf{ext}=\mathrm{id}_{\mathsf{Cons}(\mu F)}$. Both maps are~$\omegaqbs$ morphisms: $\mathsf{marg}$ componentwise, and~$\mathsf{ext}$ as a pointwise supremum of the continuous maps $P(\mathsf{extend}_n)$.
\end{proof}

\begin{proof}[Proof of Theorem~\ref{thm:final-app}]
Note each hom-object $\mathsf{Kleisli}(P)(A,\mu F)=\omegaqbs(A,P(\mu F))$ is a pointed Cpo with bottom $\lambda a.\eta(\bot)$.

\emph{Existence.}
Fix a coalgebra $c:A\to P(FA)$. Define
\[
  \Psi_c:\omegaqbs(A,P(\mu F))\to\omegaqbs(A,P(\mu F)),\qquad
  \Psi_c(g):=\mathcal J(\alpha)\bullet \bar F(g)\bullet c,
\]
i.e. $\Psi_c(g)(a)=c(a)\triangleright\bigl(P(\alpha)\circ\lambda_{\mu F}\circ F(g)\bigr)$. $\Psi_c$ is Scott-continuous so it has a least fixed point
\[
  \mathsf{final}(c):=\sup_n\Psi_c^{\,n}(\lambda a.\eta(\bot)).
\]
The equation $\mathsf{final}(c)=\Psi_c(\mathsf{final}(c))$, i.e.
$\mathcal J(\mathsf{out})\bullet\mathsf{final}(c)=\bar F(\mathsf{final}(c))\bullet c$, is exactly the statement that $\mathsf{final}(c)$ is an~$\bar F$-coalgebra morphism $(A,c)\to(\mu F,\mathcal J(\mathsf{out}))$.

\emph{Uniqueness.}
Let $d:A\to P(\mu F)$ be any~$\bar F$-coalgebra morphism, so $d=\Psi_c(d)$, that is $d(a)=c(a)\triangleright(P(\alpha)\circ\lambda_{\mu F}\circ F(d))$. For a Kleisli morphism $g:A\rightarrow P(\mu F)$ write $G^{g}_n:=P(\mathsf{approx}_n)\circ g:A\to P(D_n)$. We show~$G^g_{n}$ obeys a
recurrence independent of~$g$. Using $P(h)(m\triangleright k)=m\triangleright(P(h)\circ k)$, the relation $\mathsf{approx}_{n+1}=F(\mathsf{approx}_n)\circ\mathsf{out}$ from \eqref{eq:cone}, $\mathsf{out}\circ\alpha=\mathrm{id}$, naturality of~$\lambda$ at $\mathsf{approx}_n:\mu F\to D_n$ (giving $P(F(\mathsf{approx}_n))\circ\lambda_{\mu F}=\lambda_{D_n}\circ F(P(\mathsf{approx}_n))$), and functoriality of~$F$:
\[
\begin{aligned}
  G^{g}_{n+1}(a)
  &=P(\mathsf{approx}_{n+1})(g(a))\\
  &=P(F(\mathsf{approx}_n))\bigl(P(\mathsf{out})(g(a))\bigr)\\
  &=P(F(\mathsf{approx}_n))\Bigl(c(a)\triangleright
      \bigl(P(\mathsf{out}\circ\alpha)\circ\lambda_{\mu F}\circ F(g)\bigr)\Bigr)\\
  &=c(a)\triangleright\bigl(P(F(\mathsf{approx}_n))\circ\lambda_{\mu F}\circ F(g)\bigr)\\
  &=c(a)\triangleright\bigl(\lambda_{D_n}\circ F(P(\mathsf{approx}_n)\circ g)\bigr)\\
  &=c(a)\triangleright\bigl(\lambda_{D_n}\circ F(G^{g}_n)\bigr).
\end{aligned}
\]
The right-hand side depends only on~$c$ and~$G^g_n$. Since~$D_0=\{\bot\}$, $G^g_0=\lambda a.\eta(\bot)$ for every~$g$; hence by induction $G^{d}_n=G^{\mathsf{final}(c)}_n$ for all~$n$, i.e. $\mathsf{marg}(d(a))=\mathsf{marg}(\mathsf{final}(c)(a))$ for all~$a$. As~$\mathsf{marg}$ is monic (Lemma~\ref{lem:det}), $d=\mathsf{final}(c)$.
\end{proof}

\begin{proof}[Proof for Proposition~\ref{prod-distributive-law}]
For all~$n$, for all $s\in \mathsf{Stream}(P(X))$,
    \begin{align*}
        &P(\mathsf{approx}_n)(\mathsf{prod}(\mathsf{Stream}(Pf)(s))) \\
        &= \begin{cases}
            (P(\mathsf{approx}_n)\circ \mathsf{prod})((Pf)(p_1), \dots, (Pf)(p_k), \bot)&s = (p_1,\dots, p_k,\bot),\, k\geq 0\\
            (P(\mathsf{approx}_n)\circ \mathsf{prod})((Pf)(p_1), (Pf)(p_2), \dots)&s = (p_1,p_2,\dots)
        \end{cases}\\
        &=\begin{cases}
            \mathsf{prod}_n((Pf)(p_1), \dots, (Pf)(p_k), \bot) & s = (p_1,\dots, p_k,\bot),\, k\geq 0\\
            \mathsf{prod}_n((Pf)(p_1), (Pf)(p_2), \dots)&s = (p_1,p_2,\dots)
        \end{cases} \\
        &= \begin{cases}
            (Pf)(p_1)\otimes\cdots \otimes(Pf)(p_{\min(n,k)}) &s = (p_1,\dots, p_k,\bot),\, k\geq 0\\
            (Pf)(p_1)\otimes\cdots \otimes (Pf)(p_n)&s = (p_1,p_2,\dots)
        \end{cases}\\
        & =\begin{cases}
            p_1\otimes \cdots \otimes p_{\min(n,k)}\triangleright \lambda (x_1,\dots,x_m). \eta(f(x_1),\dots, f(x_m))  & s = (p_1,\dots, p_k,\bot),\, k\geq 0\\
            p_1\otimes \cdots \otimes p_{n}\triangleright \lambda (x_1,\dots,x_n). \eta(f(x_1),\dots, f(x_n)) & s = (p_1,p_2,\dots)
        \end{cases} \\
        &= P(\mathsf{approx}_n\circ \mathsf{Stream}(f))(\mathsf{prod}(s))
    \end{align*}
Then for all $s\in \mathsf{Stream}(P(X))$, $\mathsf{marg}(\mathsf{prod}(\mathsf{Stream}(Pf)(s))) = \mathsf{marg}(P(\mathsf{Stream}(f))(\mathsf{prod}(s)))$, and by Theorem~\ref{mono-ket} $\mathsf{prod}(\mathsf{Stream}(Pf)(s)) = P(\mathsf{Stream}(f))(\mathsf{prod}(s))$ for all $s\in \mathsf{Stream}(P(X))$.
\end{proof}

\subsection{Proofs for \S\ref{sec:applications-random-streams-of-functions}}

\begin{proof}[Proof for Proposition~\ref{prop:bm-cvg}]
By the marginals of~$\mathsf{prod}$ and commutativity of~$P$,
$P(\pi_n)(\mathsf{bmseq})$ is the law of the~$n$-th L\'evy approximant
$B_n:=\sum_{k<n}g_k(\omega_k)$, realised on the single seed space
$(\Omega^{\mathbb N},\mathbb U^{\mathbb N})$ with $p_k =(g_k)_*\mathbb U$, where $(p_n)_{n\geq 0}\sim \mathsf{bmseq}$.
By L\'evy's construction, the~$B_n$ almost surely converge uniformly on~$[0,T]$ to a Brownian motion~$W$~\cite[\S2.3]{Karatzas}, and~$W$ is a random
element of~$\mathbb R^{[0,T]}$: $\mathrm{uncurry}(W)$ can be taken to be $\limsup_n \mathrm{uncurry}(B_n)$, patched by~$0$ where the~$\limsup$ is infinite or the convergence fails (a null set); a pointwise~$\limsup$ of jointly measurable functions is jointly measurable. 
Hence $f\circ B_n\to f\circ W$ almost surely, and by bounded (dominated) convergence
$P(\pi_n)(\mathsf{bmseq})(\tilde f)=\int f\circ B_n\,d\,\mathbb U^{\mathbb N}
\to\mathbb E[f(W)]$.
\end{proof}

\subsection{Proofs for \S\ref{sec:alternative-semantics}}

\begin{proof}[Proof for Proposition~\ref{set-no-final-coalgebra}]
    Consider~$A:= \{*\}$, $c:A\rightarrow D((X\times A)+1)$ defined $c(*) := \frac{1}{2}\delta_{(H,*)} + \frac{1}{2}\delta_{(T, *)}$. Then a coalgebra map $h:\{*\}\rightarrow D(\mathsf{Stream}(X))$ must satisfy $h(*)(C_w)=2^{-n}$ for any~$w\in X^n$, where~$C_w$ is the set of streams with at least~$n$ defined entries, with prefix~$w$: $h(*)(C_{\varepsilon})=1$, and $h(*)(C_{xw})=D(\mathsf{out})(h(*))(\{x\}\times C_w)=\tfrac12\,h(*)(C_w)$ for~$x\in\{H,T\}$. Then:
    \begin{enumerate}
        \item For all~$n$, for any partial list~$p$ with less than~$n$ defined entries, $h(*)(\{p\})=0$, because $\sum_{w\in X^n}h(*)(C_w)=1$. Hence $h(*)(\{p\})=0$ for any partial list~$p$.
        \item For any infinite stream~$s$, $h(*)\{s\}\le h(*)(C_{s\restriction n})\le 2^{-n}$ for all~$n$, which means $h(*)(\{s\})=0$.
    \end{enumerate}
As~$h(*)$ must have finite support, this implies $h(*)(\mathsf{Stream}(X))=\sum_{s\in \mathrm{supp}(h(*))}h(*)(s)=0$, a contradiction. The obstruction is atomlessness: the would-be trace is uniform on~$2^\mathbb{N}$, while every~$D$-distribution is atomic.
\end{proof}

\subsubsection{Proof for Theorem~\ref{qbscounterex}}

Let~$X$ have underlying set~$\mathbb{N}$, and admissible random elements
$$M_X := \{\alpha :\Omega\rightarrow \mathbb{N}\mid\exists\ \text{Borel measurable}\ b:\Omega\rightarrow \mathbb{N}.\forall r\in \Omega.|\alpha(r)-b(r)|\leq 1\}$$

\begin{lemma}
\label{qbscounterex-sigmaX-trivial}
    $\Sigma_{M_X}$ is trivial. Consequently, $P(X)$ is a singleton.
\end{lemma}
\begin{proof}
    Let~$V\subset \Omega$ be a non-Borel set. Let~$\emptyset \neq A \subsetneq \mathbb N$. Then there exists~$k\in \mathbb N$ such that exactly one of~$\{k,k+1\}$ is in~$A$. Without loss of generality, assume~$k+1\in A$ and~$k\notin A$. Define 
    $$\alpha (\omega) := \begin{cases}
        k+1 &\omega\in V\\
        k &\omega\notin V
    \end{cases}$$
    As the constant~$\lambda \omega.k$ is Borel-measurable, $\alpha\in M_X$. But by construction, $\alpha^{-1}A = V\notin \Sigma_\Omega$, so~$A\notin \Sigma_{M_X}$. As $\Sigma_{M_X}=\{\emptyset, \mathbb{N}\}$, any probability measure assigns these the values 0 and 1 respectively. Hence all pairs $[\alpha,\mathbb{U}]\in P(X)$ are equivalent.
\end{proof}

\begin{lemma}
    $\Sigma_{M_{X^\mathbb{N}}}$ is non-trivial.
\end{lemma}
\begin{proof}
    Define $$U := \{\vec{x}\in \mathbb N ^{\mathbb{N}}\mid \sup_nx_n = \infty\}$$
    It can be shown that $U\in \Sigma_{M_{X^\mathbb{N}}}$. Suppose~$\gamma \in M_{X^\mathbb{N}}$. Then $\gamma_n := \pi_n \circ \gamma \in M_X$, so there exist Borel-measurable~$b_n$ such that $|\gamma_n(r)-b_n(r)|\leq 1$ for all~$r\in \Omega$. This means $\sup_n \gamma_n(\omega) = \infty\iff \sup_n b_n(\omega) = \infty$, which means
    $$\gamma ^{-1}U = \{\omega\mid \sup_n \gamma_n(\omega) = \infty\} = \{\omega\mid \sup_n b_n(\omega) = \infty\}\in \Sigma_\Omega$$
    because~$\sup_n b_n$ is a sup of Borel-measurable functions hence is Borel-measurable.
\end{proof}

\begin{proof}[Proof to Theorem~\ref{qbscounterex}]
    Define~$\alpha,\beta \in M_X$ by $\alpha := \lambda \omega.0$, and
    \[\beta (\omega) := n \ \text{ for } \omega\in [1-2^{-n}, 1-2^{-(n+1)}),\qquad \beta(1) := 0.\]
    By Lemma~\ref{qbscounterex-sigmaX-trivial}, $[\alpha, \mathbb U] = [\beta, \mathbb U]$.

    As $(0,0,\dots)\notin U$, $(\alpha^\mathbb{N}_*\mathbb U^\mathbb{N})(U) = \mathbb U ^\mathbb{N} (\emptyset) = 0$. Note for all~$K\in \mathbb{N}$, $\mathbb U(\beta > K) = 2^{-(K+1)}$. Hence if we define $Y_n := \beta \circ \pi_n$ for projections $\pi_n:\Omega^\mathbb{N}\rightarrow \Omega$, then~$(Y_n)_n$ are independent w.r.t~$\mathbb U ^\mathbb{N}$, and $\mathbb U ^\mathbb{N}(Y_n > K) = 2^{-(K+1)}$ for all~$K$. As
    \[\textstyle\sum_{n\geq 0}\mathbb U ^\mathbb{N}(Y_n > K) = \sum_{n\geq 0} 2^{-(K+1)} = \infty,\]
    by Borel--Cantelli~\cite{kallenberg}, $\mathbb U ^\mathbb{N}(Y_n > K\ \text{for infinitely many }n)=1$. Then
    \[\mathbb U ^\mathbb{N}(\sup_n Y_n = \infty) \geq \mathbb U ^\mathbb{N}\left(\bigcap_K\{Y_n > K\ \text{for infinitely many }n\} \right)= 1.\]
    Hence $[\alpha^\mathbb{N}, \mathbb U^\mathbb{N}]\neq [\beta^\mathbb{N}, \mathbb U^\mathbb{N}]$.
\end{proof}

\begin{proof}[Details for Example~\ref{nonexample-functor}]
    For $F(X) := X^{\mathbb N}$, there is no distributive law $\lambda : FP\Rightarrow PF$ that restricts to the countable product on~$\Omega$, i.e.\  with $\lambda_\Omega \left( (u)_n \right) = [\mathrm{id}^\mathbb{N}, \mathbb U^\mathbb{N}]$, where $u = [\mathrm{id}, \mathbb{U}]$, as any law modeling i.i.d.\ sampling must. Suppose for a contradiction that we do have a distributive law~$\lambda$ with this property. Take the~$\omega$qbs~$X$ and~$\alpha,\beta\in M_X$ of Theorem~\ref{qbscounterex}, which have the property that $[\alpha, \mathbb U] = [\beta, \mathbb U]$ in~$P(X)$ but $[\alpha^\mathbb{N}, \mathbb U ^\mathbb{N}]\neq [\beta^\mathbb{N}, \mathbb U ^\mathbb{N}]$ in~$P(X^\mathbb{N})$. Then
\begin{align*}
    [\beta^\mathbb{N}, \mathbb U ^\mathbb{N}]&= P(\beta^\mathbb{N})(\lambda_\Omega ((u)_n))= \lambda_X((P\beta)^\mathbb{N}((u)_n))= \lambda_X(((P\beta)(u))_n)\ \text{by naturality of}\ \lambda \\
    &= \lambda_X([\beta, \mathbb U]) = \lambda_X([\alpha,\mathbb U])\because [\alpha,\mathbb U] = [\beta, \mathbb U]\\
    &= P(\alpha^\mathbb{N})(\lambda_\Omega ((u)_n)) = [\alpha^\mathbb{N}, \mathbb U ^\mathbb{N}]
\end{align*}
which is a contradiction. However, we do have that all \emph{finite} powers agree: for all~$n$, $[\alpha^n, \mathbb U ^n]=[\beta^n, \mathbb U ^n]$. This means~$P(X^\mathbb{N})$ is not determined by finite marginals.
This is the foil to Theorem~\ref{thm:ext-app}.
\end{proof}

\subsection{Proofs for \S\ref{sec:operationalsemantics}}

\begin{proof}[Proof for Lemma~\ref{lem:preorder}]
Reflexivity is admissibility. For transitivity, given
$v_1 \sqsubseteq_A v_2 \sqsubseteq_A v_3$, induction on $|v_1|+|v_2|+|v_3|$: at data clauses, componentwise by the inductive hypothesis; at the function clause, the two witnessing contexts for $(v_1,v_2)$ and $(v_2,v_3)$ admit a common refinement (value positions in~$v_2$ form a forest, so any two holes are disjoint or nested), and at each refined hole the inductive hypothesis at the embedded values applies. The refined witnesses exhibit $v_1 \sqsubseteq_A v_3$.
\end{proof}

\begin{lemma}\label{lem:denot-random-values}
For every type~$A$ and~$\alpha\in M_A$, we have
$\llbracket-\rrbracket\circ\alpha \in M_{\llbracket A\rrbracket}$.
Consequently the same holds for~$\alpha\in M_A^{\approx}$, since~$\llbracket-\rrbracket$ is well defined on~$\approx_A$-classes: $v\approx_A v'$ gives $\llbracket v\rrbracket\le\llbracket v'\rrbracket\le\llbracket v\rrbracket$ by Lemma~\ref{denotational-is-monotone}, whence equality.
\end{lemma}
\begin{proof}[Proof sketch]
By induction on the generation of $(M_A)_A=\mathrm{lfp}\,\Theta$: the
prestructure obtained by restricting each~$M_A$ to
$\{\alpha \mid \llbracket-\rrbracket\circ\alpha\in M_{\llbracket A\rrbracket}\}$ is admissible (constants, precomposition and gluing are preserved, since each~$M_{\llbracket A\rrbracket}$ has the corresponding closure properties) and closed under the clauses of~$\Theta$. At the flat types $\llbracket-\rrbracket\circ\alpha=\alpha$ is Borel; at products, sums and~$\mathsf{roll}$ the clauses are componentwise, using gluing in~$M_{\llbracket A\rrbracket}$ along the defining partition. At function and
suspension types, $\alpha$ is, blockwise on a countable measurable partition,
of the form $\lambda y.C[\vec\beta(-)]$ (resp.\ $\mathsf{thunk}(C[\vec\beta(-)])$) with~$\vec\beta$ random elements of the
embedded types; by the substitution lemma (Lemma~\ref{lemma:sub}),
$\llbracket-\rrbracket\circ\alpha = \llbracket \lambda y.C[\vec\square]\rrbracket\circ\langle\vec{\llbracket -\rrbracket\circ\beta}\rangle$ is a composite of an~$\omegaqbs$ morphism with random elements given by the inductive hypothesis, glued along the partition.
\end{proof}

\begin{proof}[Proof for Lemma~\ref{denotational-is-morphism}]
Monotonicity and Scott-continuity hold by the construction of~$\overline{\llbracket-\rrbracket}$ as the continuous extension of the
monotone~$\llbracket-\rrbracket$ (Lemma~\ref{denotational-is-monotone}). For
preservation of random elements, let
$Q:=\{\gamma\in M_{\mathsf{Val}^{\vdash A}} \mid
\overline{\llbracket-\rrbracket}\circ\gamma\in M_{\llbracket A\rrbracket}\}$;
we show $Q\supseteq M_{\mathsf{Val}^{\vdash A}}$ by closure induction
(Lemma~\ref{lem:closure-induction}). Generators: for
$\gamma=({\downarrow}-)\circ\alpha$ with~$\alpha\in M_A^{\approx}$,
$\overline{\llbracket-\rrbracket}\circ\gamma=\llbracket-\rrbracket\circ\alpha
\in M_{\llbracket A\rrbracket}$ by Lemma~\ref{lem:denot-random-values}.
Closure: if $\gamma=\sup_n\gamma_n$ pointwise with each~$\gamma_n\in Q$,
then, by Scott-continuity of~$\overline{\llbracket-\rrbracket}$,
$\overline{\llbracket-\rrbracket}\circ\gamma =
\sup_n\bigl(\overline{\llbracket-\rrbracket}\circ\gamma_n\bigr)$ is a
pointwise supremum of an~$\omega$-chain in~$M_{\llbracket A\rrbracket}$,
hence lies in~$M_{\llbracket A\rrbracket}$. For a gluing, $\overline{\llbracket-\rrbracket}\circ\mathrm{glue}_i(\gamma_i) =\mathrm{glue}_i(\overline{\llbracket-\rrbracket}\circ\gamma_i)$, which lies in~$M_{\llbracket A\rrbracket}$ by the gluing axiom of~$\llbracket A\rrbracket$ and the induction hypothesis.
\end{proof}

\begin{proof}[Proof for Theorem~\ref{thm:val-omegaqbs}]
\emph{Partial order and~$\omega$-completeness.} Inclusion of
ideals is a partial order, and the supremum of an ascending chain of ideals is
its union. The union of the generating chains is a countable direct set, from which a cofinal chain is extracted by taking successive upper bounds.

\emph{Qbs axioms.} By closure induction
(Lemma~\ref{lem:closure-induction}). Constants: for principal~${\downarrow}v$ this is the constant map at~$v$; a general~$I\in\mathsf{Val}$ is the union of an~$\omega$-chain of principal ideals~${\downarrow}v_n$ by definition of~$\sigma$-ideal completion, and $\lambda r.I=\sup_n\lambda r.{\downarrow}v_n$.
Precomposition with measurable~$\phi:\Omega\to\Omega$: on the generators,
$({\downarrow}-)\circ\alpha\circ\phi$ is again a generator since~$M_A^\approx$ is closed under precomposition, and precomposition commutes
with pointwise suprema. Countable gluing along a measurable partition~$(\Omega_i)_i$: Gluing holds by construction of~$\mathrm{Cl}$.

\emph{Compatibility.} Compatibility holds by construction of~$\mathrm{Cl}$.
\end{proof}

\subsection{Proofs for \S\ref{sec:adequacy}}

\subsubsection{Construction of the logical relations}

We construct the relations of Lemma~\ref{lem:logicalrelation} as the minimal invariant of a mixed-variance
relational transformer, following Pitts~\cite{pitts1996relational}. For a closed type~$A$, call a relation $R \subseteq \llbracket A\rrbracket \times \mathsf{Val}^{\vdash A}$ \emph{admissible} if $(\bot, I)\in R$ for all~$I$, and~$R$ is closed under suprema of~$\omega$-chains taken jointly: if $(a_n, I_n)\in R$ with~$(a_n)_n$ and~$(I_n)_n$ chains, then $(\sup_n a_n,\ \bigcup_n I_n)\in R$. (Left-only chains are the special case of a constant right component.)

\paragraph{Derived liftings.}
From a value relation $R\subseteq\llbracket A\rrbracket\times{\mathsf{Val}^{\vdash A}}$
we define an \emph{expression} lifting and a \emph{measure} lifting:
\[
\begin{aligned}
  R^{E} &\subseteq \llbracket A\rrbracket\times\mathsf{Expr}^{\vdash_d A},
    & (a,e)\in R^{E} &\iff (a, e\Downarrow_d)\in R \ \text{and}\ a \le \overline{\llbracket e\Downarrow_d\rrbracket},\\[2pt]
  R^{P} &\subseteq P\llbracket A\rrbracket\times P(\mathsf{Val}^{\vdash A}),
  & (m,\mu)\in R^{P} &\iff m(g)\le \mu(h)\ \text{for all
  \emph{$R$-compatible} pairs}\\
  & & &\qquad g\in\omegaqbs(\llbracket A\rrbracket,\mathbb W),\
       h\in\omegaqbs(\mathsf{Val}^{\vdash A},\mathbb W), 
\end{aligned}
\]
where~$(g,h)$ is \emph{$R$-compatible} if $g(a)\le h(I)$ for all
$(a,I)\in R$. For a term~$t$ we write $(m,t)\in R^P$ for
$(m,\,t\Downarrow_p)\in R^P$. $f$ is~$R_A$-respecting if $\forall (a,I)\in R.\ f(a) \leq f(\overline{\llbracket I \rrbracket})$. Every~$R$-respecting
$f\in\omegaqbs(\llbracket A\rrbracket,\mathbb W)$ yields the compatible
diagonal pair $(f,\ f\circ\overline{\llbracket-\rrbracket})$, so the paired
form implies the respecting-observable inequalities used below. Restricting to respecting observables is a standard move: these are exactly the observables that transport the value relation, and at the observation type~$\mathsf{Bool}$, the restriction is vacuous (Lemma~\ref{lem:bool-respecting}).

\paragraph{The transformer.}
Define $\Phi(R^{-},R^{+})$, antitone in~$R^{-}$ and monotone in~$R^{+}$,
componentwise on closed types. Each component contains~$(\bot,I)$ for all~$I$, and each component is intersected with the \emph{domination} relation $\mathrm{Dom}_A := \{(a,I) \mid a \le \overline{\llbracket I\rrbracket}\}$; we omit both from the clauses below. $\mathrm{Dom}_A$ is admissible ($\bot$ is dominated, and domination is closed under joint chains since~$\overline{\llbracket-\rrbracket}$ is Scott-continuous) and it is constant in $(R^-,R^+)$, so intersecting preserves the mixed variance required by Pitts' theorem.
\[
\begin{aligned}
  \Phi(R^{-},R^{+})_{1}        &:= \{(\downarrow*,\downarrow*)\}\\
  \Phi(R^{-},R^{+})_{\mathbb{Z}} &:= \{(\downarrow n,\downarrow n)\mid n\in\mathbb{Z}\}\\
  \Phi(R^{-},R^{+})_{\mathbb{R}} &:= \{(\downarrow r,\downarrow r)\mid r\in\mathbb{R}\}\\
  \Phi(R^{-},R^{+})_{\mathsf{Bool}} &:= \{(\downarrow\mathsf{tt},\downarrow\mathsf{tt}), (\downarrow\mathsf{ff},\downarrow\mathsf{ff})\}\\
  \Phi(R^{-},R^{+})_{A_1\times A_2}
    &:= \{((a_1,a_2),(I_1\times I_2)_\bot) \mid (a_1,I_1)\in R^{+}_{A_1}\ \wedge\ (a_2,I_2)\in R^{+}_{A_2}\}\\
  \Phi(R^{-},R^{+})_{\sum_i A_i}
    &:= \{((i,a),(i,I)) \mid (a,I)\in R^{+}_{A_i}\}\\
  \Phi(R^{-},R^{+})_{\mu A.B}
    &:= \{(\mathsf{roll}(a),\{\mathsf{roll}(v)\mid v\in I\}\cup\{\bot\}) \mid (a,I)\in R^{+}_{B[A\mapsto\mu A.B]}\}\\
  \Phi(R^{-},R^{+})_{A\to B}
  &:= \bigl\{(f,J)\ \big|\ J \text{ an ideal of }\lambda\text{-values},\
     \Lambda(f)\le\overline{\llbracket J\rrbracket},\\ 
  &\qquad\wedge\ \forall (a,I)\in R^{-}_{A}.\
     \bigl(f(a),\ \textstyle\sup_{\lambda y.e\in J} e[y\mapsto I]\Downarrow_d\bigr)\in R^{+}_{B}
     \\
     &\qquad \qquad \wedge\; f(a)\leq \textstyle\sup_{\lambda y.e\in J}
       \overline{\llbracket e[y\mapsto I]\Downarrow_d\rrbracket}\bigr\}\\
\Phi(R^{-},R^{+})_{\mathsf{Prob}(A)}
  &:= \bigl\{(m,J) \mid J \text{ an ideal of thunk-values},\
     (m,\ J\Downarrow_{\mathsf{force}})\in (R^{+}_{A})^{P}\bigr\},\\
     &\qquad \text{where } J\Downarrow_{\mathsf{force}}\; :=
     \textstyle\sup_{\mathsf{thunk}(t')\in J} (t'\Downarrow_p).
\end{aligned}
\]
$\Phi$ is a functor $\mathbf{Rel}^{\mathrm{op}}\times\mathbf{Rel}\to\mathbf{Rel}$ where~$\textbf{Rel}$ is the category of admissible relations. Each clause preserves joint admissibility: the data-type clauses componentwise, the function and suspension clauses because their sup-evaluations commute with unions of chains of ideals, and the lifting~$(-)^P$ is closed under joint suprema of its two components, suprema in~$P$ being pointwise.

\paragraph{Fixed point.}
Pitts' theorem~\cite{pitts1996relational} yields a unique admissible relation~$\trianglelefteq$ with $\trianglelefteq \;=\; \Phi(\trianglelefteq,\trianglelefteq)$.
We set $\trianglelefteq_d^{\,\vdash A} := (\trianglelefteq_A)^{E}$,
$\trianglelefteq_p^{\,\vdash A} := (\trianglelefteq_A)^{P}$, and define the open relations from the closed ones by quantifying over related closing substitutions:
\[
  b \trianglelefteq_d^{\,\Gamma\vdash A} e \iff
  \forall\,\bigl((a_x, I_x)\in{\trianglelefteq_{A_x}}\bigr)_{x\in\Gamma}.\
  b\,(a_x)_{x}\ \trianglelefteq_d^{\,\vdash A}\ e[(x\mapsto I_x)_{x}],
\]
and likewise for~$\trianglelefteq_p^{\,\Gamma\vdash A}$. By construction~$\trianglelefteq$ satisfies the clauses of Figure~\ref{fig:relations}.

\subsubsection{Proof of Lemma~\ref{fundamental}: key cases}

We prove the cases for~$x$, $\mathsf{thunk}$, $\mu x.t$, $\mathsf{do}$, $\mathsf{force}$, and~$>0.5$.

\begin{lemma}[Unfolding]\label{lem:unfolding}
$t[x\mapsto (\mu x.t)\Downarrow_d]\Downarrow_d \;=\; (\mu x.t)\Downarrow_d$.
\end{lemma}
\begin{proof}
Write $u_k:=(\mu x.t)\Downarrow_d^k$. For~$\sqsupseteq$: every $v\in(\mu
x.t)\Downarrow_d$ satisfies~$v\sqsubseteq u_k$ for some~$k$, so
$t[x\mapsto v]\Downarrow_d\;\sqsubseteq t[x\mapsto u_k]\Downarrow_d\;
\sqsubseteq\sup_{k'}\downarrow\bigl(t[x\mapsto u_k]\Downarrow_d^{k'+1}\bigr)
\sqsubseteq(\mu x.t)\Downarrow_d$, the last step by the evaluation rule
$(\mu x.t)\Downarrow_d^{k'+1}\;=t[x\mapsto u_{k'}]\Downarrow_d^{k'+1}$ and
Lemma~\ref{evaluator-monotonicity} at $u_k\sqsubseteq u_{k'}$ for~$k'\ge k$.
For~$\sqsubseteq$: $(\mu x.t)\Downarrow_d^{k+1}\;=t[x\mapsto
u_k]\Downarrow_d^{k+1}$ with $u_k\in(\mu x.t)\Downarrow_d$, so each stage is
below the left-hand side.
\end{proof}

\begin{lemma}[Operational bind]\label{lem:op-bind}
For closed~$t$ and $x{:}A\vdash_p u:B$, define
$k_u:\mathsf{Val}^{\vdash A}\to P(\mathsf{Val}^{\vdash B})$ by
$k_u(I):=\sup_{v\in I}\bigl(u[x\mapsto v]\Downarrow_p\bigr)$. Then~$k_u$ is
an~$\omegaqbs$ morphism, and
$(\mathsf{do}\{x\leftarrow t;u\})\Downarrow_p = (t\Downarrow_p)\triangleright k_u$.
\end{lemma}
\begin{proof}[Proof sketch]
$k_u$ is well defined and Scott-continuous as in the ideal-substituted
evaluator; preservation of random elements is a closure induction on~$M_{\mathsf{Val}}$ (Lemma~\ref{lem:closure-induction}(2)), with generators
handled by Lemma~\ref{run-is-qbs-morphism}. For the equation: at each fuel~$k$, $\mathrm{splitTree}$ is a measure-preserving isomorphism
$(\mathcal T,\mathbb U^{2^*})\cong(\mathcal T,\mathbb U^{2^*})^{\otimes2}$,
so by Tonelli the law of
$\mathrm{run}_k(u[x\mapsto \mathrm{run}_k(t)(T_1)])(T_2)$ is
$(t\Downarrow_p^k)\triangleright k^k_u$ where
$k^k_u({\downarrow}v):=u[x\mapsto v]\Downarrow_p^k$. Both indices are
monotone (Proposition~\ref{index-monotonicity},
Lemma~\ref{evaluator-monotonicity}), so the double family
$(t\Downarrow_p^{k})\triangleright k^{k'}_u$ is jointly monotone in~$(k,k')$ and its supremum is attained along the diagonal~$k=k'$; by
Scott-continuity of~$\triangleright$ in both arguments the diagonal supremum
is $(t\Downarrow_p)\triangleright k_u$.
\end{proof}

\begin{lemma}[Bind compatibility]\label{lem:bind-compat}
If $(m,t)\in\; \trianglelefteq_A^{P}$ and, for all $(a,I)\in\;\trianglelefteq_A$,
$(k(a),\,u[x\mapsto I])\in\; \trianglelefteq_B^{P}$, then
$(m\triangleright k,\ \mathsf{do}\{x\leftarrow t;u\})\in \;\trianglelefteq_B^{P}$.
\end{lemma}
\begin{proof}
Let~$(g,h)$ be~$\trianglelefteq_B$-compatible. Set $g'(a):=k(a)(g)$ and
$h'(I):=(u[x\mapsto I]\Downarrow_p)(h)$; then $(g',h')$ is~$\trianglelefteq_A$-compatible by the second premise. Hence
\[(m\triangleright k)(g)=m(g')\le(t\Downarrow_p)(h')
=\bigl((t\Downarrow_p)\triangleright k_u\bigr)(h)
=(\mathsf{do}\{x\leftarrow t;u\})\Downarrow_p(h)\]
by the first premise, continuity, and Lemma~\ref{lem:op-bind}.
\end{proof}

Define, for all~$J$ an ideal of thunk-values,
\[
J\Downarrow_{\mathsf{force}} \;:=\;
  \sup\Bigl(\{\eta({\downarrow}\bot)\}\cup
  \{\,t'\Downarrow_p \mid \mathsf{thunk}(t')\in J\,\}\Bigr).
\]

\begin{lemma}[Operational force]\label{lem:op-force}
For closed $\vdash_d e:\mathsf{Prob}(A)$:
$(\mathsf{force}(e))\Downarrow_p \;=\; (e\Downarrow_d)\Downarrow_{\mathsf{force}}$.
\end{lemma}
\begin{proof}
Write $u_k := e\Downarrow_d^k$, an ascending chain of single finite values
(evaluation of expressions is deterministic). By the force rule,
$\mathsf{run}_{k+1}(\mathsf{force}(e)) = \mathsf{run}_k(t'_k)$ if
$u_k=\mathsf{thunk}(t'_k)$, and constantly~$\bot$ if~$u_k=\bot$; hence
$(\mathsf{force}(e))\Downarrow_p\; = \sup_k\, t'_k\Downarrow_p^{\,k}$, with the~$\bot$-stages contributing the least law~$\eta({\downarrow}\bot)$. On the
other side, the thunk-elements of the ideal~$e\Downarrow_d$ are the downward
closure of the chain $(\mathsf{thunk}(t'_k))_k$, so
$(e\Downarrow_d)\Downarrow_{\mathsf{force}}\; = \sup_k\, t'_k\Downarrow_p
\;= \sup_k\sup_j\, t'_k\Downarrow_p^{\,j}$. The double family is jointly
monotone (in~$k$ by Lemma~\ref{evaluator-monotonicity}, in~$j$ by
Proposition~\ref{index-monotonicity}) so its supremum is attained on the
diagonal~$j=k$, and the two sides agree.
\end{proof}

\paragraph{Case~$x$.} Fix closing instances
$((a_y,I_y)\in{\trianglelefteq_{A_y}})_y$. Then
$x[\sigma]\Downarrow_d\; = \sup_{v\in I_x} v\Downarrow_d\; = I_x$, so the first conjunct $(a_x, I_x)\in{\trianglelefteq_{A_x}}$ holds by assumption, and the second conjunct $a_x \le \overline{\llbracket I_x\rrbracket}$ is the
domination conjunct of the closing pair.

\paragraph{Case~$\mathsf{thunk}$.} Fix closing instances and write~$\sigma$
for the ideal substitution. Then
$(\mathsf{thunk}(t))[\sigma]\Downarrow_d$ is the ideal~$J$ generated by
$\{\mathsf{thunk}(t[\vec x\mapsto\vec v]) \mid \vec v\in\vec I\}$, and
$J\Downarrow_{\mathsf{force}} \;= t[\sigma]\Downarrow_p$, so membership in the
suspension clause is the induction hypothesis for~$t$ at the same closing
instances. For domination:
\[\llbracket\mathsf{thunk}(t)\rrbracket(\vec a)
 = \llbracket t\rrbracket(\vec a)
 \le \llbracket t\rrbracket(\overline{\llbracket \vec I\rrbracket})
 = \sup_{\vec v\in\vec I}\llbracket t[\vec x\mapsto\vec v]\rrbracket
 = \overline{\llbracket J\rrbracket},\]
by domination of the closing pairs, monotonicity and continuity of~$\llbracket t\rrbracket$, and the substitution lemma
(Lemma~\ref{lemma:sub}).

\paragraph{Case~$\mu x.t$.} 
Let $S:=\{b\in\llbracket A\rrbracket \mid b \trianglelefteq^{\vdash A}_d \mu x.t\}$. Then~$\bot\in S$ by admissibility, and~$S$ is closed under suprema of~$\omega$-chains, since both conjuncts of the expression relation are admissible in the left component. $S$ is closed under $b\mapsto\llbracket t\rrbracket_{(-,b)}$: given~$b\in S$, the induction hypothesis for~$t$ gives $\llbracket t\rrbracket(b) \trianglelefteq^E t[x\mapsto(\mu x.t)\Downarrow_d]$, in the ideal-substituted sense; by Lemma~\ref{lem:unfolding} the right-hand side has the same evaluation as~$\mu x.t$, so $\llbracket t\rrbracket(b)\in S$. Hence $\llbracket\mu x.t\rrbracket=\mathrm{lfp}\subseteq S$.

\paragraph{Case~$\mathsf{do}$.} By Lemma~\ref{lem:bind-compat} with
$m:=\llbracket t\rrbracket$ and $k:=\lambda a.\llbracket u\rrbracket_a$: the
first premise is the induction hypothesis for~$t$, and the second premise,
at each $(a,I)\in\;\trianglelefteq_A$, is the induction hypothesis for~$u$ at~$(a,I)$.

\paragraph{Case~$\mathsf{force}$.} We have
$\llbracket\mathsf{force}(e)\rrbracket=\llbracket e\rrbracket$. The
induction hypothesis for~$e$ gives
\[(\llbracket e\rrbracket,\ e\Downarrow_d)\in{\trianglelefteq_{\mathsf{Prob}(A)}},\]
which by the suspension clause is exactly
\[(\llbracket e\rrbracket,\ (e\Downarrow_d)\Downarrow_{\mathsf{force}})
\in{\trianglelefteq_A^{P}};\]
by Lemma~\ref{lem:op-force} this is
\[(\llbracket \mathsf{force}(e)\rrbracket,\
(\mathsf{force}(e))\Downarrow_p)\in{\trianglelefteq_A^{P}},\]
i.e.\
$\llbracket \mathsf{force}(e)\rrbracket \trianglelefteq_p \mathsf{force}(e)$.

\paragraph{Case~$>0.5$.} To prove $\llbracket (>0.5)(t)\rrbracket\trianglelefteq_d (>0.5)(t) $, we must show (i) $\llbracket (>0.5)(t)\rrbracket \trianglelefteq (>0.5)(t)\Downarrow_d$ and (ii) $\llbracket (>0.5)(t)\rrbracket\leq \overline{\llbracket (>0.5)(t)\Downarrow_d\rrbracket}$.

If $\llbracket (>0.5)(t)\rrbracket =\bot$, then (i) and (ii) automatically hold by admissibility. If $\llbracket (>0.5)(t)\rrbracket = *$, then this means $\llbracket t\rrbracket (\chi_*)>0.5$. By the inductive hypothesis on~$t$, we have $\llbracket t \rrbracket \trianglelefteq_p t$, so $\llbracket t \rrbracket\leq \overline{\llbracket t\Downarrow_p\rrbracket}_P$, which means $\sup_k \int \chi_*\circ \mathsf{run}_k(t) = \overline{\llbracket t\Downarrow_p\rrbracket}_P(\chi_*)>0.5$. Hence there must be some~$k$ such that $\int \chi_*\circ \mathsf{run}_k(t) > 0.5$. This implies $(>0.5)(t)\Downarrow_d^{k+1}=*$, which in turn implies $(>0.5)(t)\Downarrow_d \;=\;\downarrow *$. Thus $(*,{\downarrow}*)\in\; \trianglelefteq$, giving (i), and $\overline{\llbracket(>0.5)(t)\Downarrow_d\rrbracket } = * \geq \llbracket (>0.5)(t)\rrbracket$.

\subsubsection{Exchangeability of~$\mathsf{iid}$ (Proposition~\ref{prop:exchangeability})}
\label{app:exchangeability}

\paragraph{The program.} For a permutation~$\sigma$ of~$\{1,\dots,n\}$, define
$\mathsf{permute}_\sigma:\mathsf{Stream}(A)\rightarrow\mathsf{Stream}(A)$,
writing $\mathsf{roll}(x,s')$ for $\mathsf{roll}((x,s'))$:
\[
\begin{aligned}
\mathsf{permute}_\sigma \;:=\; \lambda s.\
&\mathsf{case}\ s\ \mathsf{of}\ \mathsf{roll}(y_1)\Rightarrow
 \mathsf{case}\ y_1\ \mathsf{of}\ (x_1,s_1)\Rightarrow \cdots\\
&\mathsf{case}\ s_{n-1}\ \mathsf{of}\ \mathsf{roll}(y_n)\Rightarrow
 \mathsf{case}\ y_n\ \mathsf{of}\ (x_n,s_n)\Rightarrow\\
&\mathsf{roll}(x_{\sigma(1)},\,\mathsf{roll}(x_{\sigma(2)},\,\dots,\,
 \mathsf{roll}(x_{\sigma(n)},\,s_n)\cdots)).
\end{aligned}
\]
It peels the first~$n$ heads~$x_1,\dots,x_n$ and rebuilds the stream with the
heads reordered to $x_{\sigma(1)},\dots,x_{\sigma(n)}$ in front of the untouched
tail~$s_n$. By the case rules of Figure~\ref{fig:opsem-structural}, both
$\mathsf{case}\ t\ \mathsf{of}\ \mathsf{roll}(x)\Rightarrow u$ and
$\mathsf{case}\ t\ \mathsf{of}\ (x,y)\Rightarrow u$ return~$\bot$ when~$t\Downarrow_d\;=\bot$, so $\mathsf{permute}_\sigma$ evaluates to~$\bot$ on any
stream with fewer than~$n$ defined heads. Writing $X:=\llbracket A\rrbracket$ and
$\mathsf{perm}_\sigma:=\llbracket\mathsf{permute}_\sigma\rrbracket$, unfolding the
denotational clauses (Figure~\ref{fig:denotational-structural}) gives the~$\omegaqbs$ morphism $\mathsf{Stream}(X)\rightarrow\mathsf{Stream}(X)$ with
\[
\begin{aligned}
\mathsf{perm}_\sigma(x_1,x_2,\dots)&=(x_{\sigma(1)},\dots,x_{\sigma(n)},x_{n+1},x_{n+2},\dots),\\
\mathsf{perm}_\sigma(x_1,\dots,x_k,\bot)&=(x_{\sigma(1)},\dots,x_{\sigma(n)},x_{n+1},\dots,x_k,\bot)\quad(k\ge n),\\
\mathsf{perm}_\sigma(x_1,\dots,x_k,\bot)&=\bot\quad(k<n).
\end{aligned}
\]
\begin{proof}[Proof of Proposition~\ref{prop:exchangeability}]
Write $p:=\llbracket\mathsf{force}(t)\rrbracket\in P(X)$. The running example
denotes the random stream~$\mathsf{iid}$ of \S\ref{section:omegaqbs-examples},
$\llbracket\mathsf{force}(\mathsf{iid}(t))\rrbracket=\mathsf{iid}(p)$
(Example~\ref{iidtruncation-example}), so $\llbracket\mathsf{iid}(t)\rrbracket=\mathsf{iid}(p)$ and
\begin{align*}
&\llbracket\mathsf{thunk}(\mathsf{do}\{s\leftarrow\mathsf{force}(\mathsf{iid}(t));\ \mathsf{return}(\mathsf{permute}_\sigma(s))\})\rrbracket\\
&\qquad= \mathsf{iid}(p)\triangleright\lambda s.\,\eta(\mathsf{perm}_\sigma(s)) = P(\mathsf{perm}_\sigma)(\mathsf{iid}(p)).
\end{align*}
It thus suffices to prove $P(\mathsf{perm}_\sigma)(\mathsf{iid}(p))=\mathsf{iid}(p)$;
by Theorem~\ref{mono-ket} ($\mathsf{marg}$ monic) this reduces to equality of
every finite marginal: for all~$m\ge1$,
\[
P(\mathsf{approx}_m)\bigl(P(\mathsf{perm}_\sigma)(\mathsf{iid}(p))\bigr)
= P(\mathsf{approx}_m)(\mathsf{iid}(p)) = P(j_m)(p^{m\otimes}),
\]
writing $j_k:X^k\rightarrow\mathsf{List}_k(X)$ for the top-stratum inclusion; the
last equality is the marginal $\mathsf{iid}_m(p)$ of the running example
(\S\ref{section:omegaqbs-examples}; cf.\ Proposition~\ref{iid-uniqueness}).

Fix~$m$ and put $N:=\max(m,n)$. A case analysis on the number of defined heads of~$s$ shows that $\mathsf{approx}_m(\mathsf{perm}_\sigma(s))$ depends only on
$\mathsf{approx}_N(s)$, so $\mathsf{approx}_m\circ\mathsf{perm}_\sigma$ factors as
$\theta\circ\mathsf{approx}_N$ with
$\theta:=\mathsf{approx}_m\circ\mathsf{perm}_\sigma\circ\mathsf{extend}_N:\mathsf{List}_N(X)\rightarrow\mathsf{List}_m(X)$,
using $\mathsf{approx}_N\circ\mathsf{extend}_N=\mathrm{id}$
(Proposition~\ref{prop:approx}). Hence
\[
P(\mathsf{approx}_m)\bigl(P(\mathsf{perm}_\sigma)(\mathsf{iid}(p))\bigr)
= P(\theta)\bigl(P(\mathsf{approx}_N)(\mathsf{iid}(p))\bigr)
= P(\theta)\bigl(P(j_N)(p^{N\otimes})\bigr),
\]
since the marginal $P(\mathsf{approx}_N)(\mathsf{iid}(p))=\mathsf{iid}_N(p)$ is the honest~$N$-fold tensor $p^{N\otimes}\in P(X^N)$ carried on~$X^N$, that is
$P(j_N)(p^{N\otimes})$, immediate from the definition of~$\mathsf{iid}_N$ in
\S\ref{section:omegaqbs-examples}. On~$X^N$ every entry is defined, so a
direct check gives $\theta\circ j_N=j_m\circ r$ for the coordinate selection
$r:X^N\rightarrow X^m$,
\[
r(x_1,\dots,x_N)=(x_{\rho(1)},\dots,x_{\rho(m)}),\qquad
\rho(i):=\begin{cases}\sigma(i)&i\le\min(m,n)\\ i& n<i\le m,\end{cases}
\]
and $\rho:\{1,\dots,m\}\rightarrow\{1,\dots,N\}$ is injective. The marginal is
therefore $P(j_m)\bigl(P(r)(p^{N\otimes})\bigr)$. By commutativity of~$P$
(Proposition~\ref{prop:monad}) the tensor~$p^{N\otimes}$ is invariant under
permuting its factors, and by affinity (Proposition~\ref{affinity}) marginalising
out the~$N-m$ factors outside $\{\rho(1),\dots,\rho(m)\}$ leaves total mass one;
hence $P(r)(p^{N\otimes})=p^{m\otimes}$ and the marginal is
$P(j_m)(p^{m\otimes})$, matching the right-hand side.

For~$m\ge n$ no factors are discarded and commutativity alone suffices. As the
marginals agree for every~$m$, Theorem~\ref{mono-ket} gives
$P(\mathsf{perm}_\sigma)(\mathsf{iid}(p))=\mathsf{iid}(p)$.

By Theorem~\ref{adequacy}, applied to the two closed expressions of type
$\mathsf{Prob}(\mathsf{Stream}(A))$ with this common denotation, permuting the first~$n$ outputs of the i.i.d.\ stream by~$\sigma$ is contextually equivalent to
leaving them in place:
\[
\mathsf{iid}(t) =_\mathrm{ctx}
\mathsf{thunk}(\mathsf{do}\{s\leftarrow\mathsf{force}(\mathsf{iid}(t));\ \mathsf{return}(\mathsf{permute}_\sigma(s))\}).
\qedhere
\]
\end{proof}

\clearpage

\section{Deferred Constructions}\label{app:constructions}

\subsection{Lifting of $(X\times -)_\bot$ to $\mathsf{Kleisli}(P)$}

Write $\mathcal J: \omegaqbs \to \mathsf{Kleisli}(P)$ for the canonical inclusion. A functor~$F:\omegaqbs\to\omegaqbs$ lifts to a functor $\bar F : \mathsf{Kleisli}(P)\rightarrow \mathsf{Kleisli}(P)$ if and only if~$F$ carries a \emph{distributive law over~$P$}: a natural transformation $\lambda : FP \rightarrow PF$ compatible with~$\eta$ and~$\triangleright$ of~$P$~\cite{mulry1994lifting,hasuojacobssokolova2007}.

We exhibit such a~$\lambda$ for $F=(X\times -)_\bot$, where
  $\mathsf{up}_A:A\to A_\bot$ is the inclusion:
$$(X\times P(A))_\bot \xrightarrow{((x,p)\mapsto \eta(x)\otimes p)_\bot}(P(X\times A))_\bot\xrightarrow{\bot \mapsto \eta(\bot),\ p\mapsto P(\mathsf{up}_{X\times A})(p)}P((X\times A)_\bot)$$
Concretely, $\bar F A=(X\times A)_\bot$, and
sends a Kleisli morphism $f:A\to PB$ to the morphism
$\bar F f:(X\times A)_\bot\to P\bigl((X\times B)_\bot\bigr)$ given by $\bar F f(\bot):=\eta(\bot),\ \bar F f(x,a):= f(a)\triangleright \lambda b.\,\eta(x,b)$.

\subsection{The Switching Diffusion Construction of \S\ref{sec:sdp}}
\label{app:sdp}

For each~$i\in M$ let~$\beta_i,\sigma_i$ be Lipschitz coefficients of linear growth, and write $\mathsf{sde}_i:\mathbb R\to P(\mathbb R^{[0,T]})$, $\mathsf{sde}_i(x_0):=\mathsf{em}_N(x_0,\sigma_i,\beta_i)$, for the mesh-$2^{-N}$ approximation (for some fixed large~$N$) of the law of the strong solution of $dX_t=\beta_i(t,X_t)\,dt+\sigma_i(t,X_t)\,dB_t$ started at~$x_0$, run over one segment time interval~$[0,T]$.

Let $\lambda_i:\mathbb R\to[0,\infty)$ be the switching rate in mode~$i$ and
$\pi_i:\mathbb R\to P(M)$ the mode-transition kernel. 
The next switch time has hazard rate~$\lambda_i$ along the current path, so it is sampled by racing the integrated hazard against a unit exponential:
\[
  \mathsf{jump}_i:\mathbb R^{[0,\infty)}\to P([0,\infty]),\qquad
  \mathsf{jump}_i(\varphi):=\mathsf{Exp}(1)\triangleright\lambda E.\
  \eta\Bigl(\inf\bigl\{\,t\ge0 : \textstyle\int_0^t \lambda_i(\varphi(s))\,ds \ge E\,\bigr\}\Bigr)
\]
(with~$\inf\emptyset=\infty$, so the process may never switch again). On the hybrid state space $S:=[0,\infty]\times M\times\mathbb R^{[0,T]}$, where a state~$(t, i, \varphi)$ represents the elapsed time~$t$, current mode~$i$, and current path segment~$\varphi$, one switching step is the kernel $\mathsf{step}:S\to P(S)$:
\[
\mathsf{step}(t,i,\varphi):=
  \mathsf{jump}_i(\varphi)\triangleright\lambda\tau.\
  \begin{cases}
      \pi_i(\varphi(\tau))\triangleright\lambda j.\
      \mathsf{sde}_j(\varphi(\tau))\triangleright\lambda\varphi'.\
      \eta\bigl(t+\tau,\,j,\,\varphi'\bigr) & \tau\le T,\\[4pt]
      \mathsf{sde}_i(\varphi(T))\triangleright\lambda\varphi'.\
      \eta\bigl(t+T,\,i,\,\varphi'\bigr) & \tau> T,
  \end{cases}
\]
which either switches at~$\tau$ and samples a new mode~$j\sim\pi_i$ at the switch position and a fresh mode-$j$ segment, or, if no switch occurs within the time interval, extends the current mode from~$\varphi(T)$. The switching diffusion started from $(i_0,x_0)$ is then the Markov chain of these segments,
\[
  \mathsf{sdp}(i_0,x_0)\ :=\ \mathsf{sde}_{i_0}(x_0)\triangleright\lambda\varphi_0.\
   \mathsf{markov}(\mathsf{step})\bigl((0,i_0,\varphi_0)\bigr)\ \in\ P\bigl(\mathsf{Stream}(S)\bigr).
\]

To recover the process itself, the segments are glued along their start times. The stream produced by~$\mathsf{sdp}$ encodes the embedded segment chain. Writing its entries as $(t_n,i_n,\varphi_n)$, the start times satisfy~$t_0=0$ and $t_{n+1}=t_n+(\tau_n\wedge T)$, where~$\tau_n$ is the~$n$-th jump
time; we have that $0=t_0\le t_1\le t_2\le\cdots$ with $t_{n+1}-t_n\le T$. Segment~$n$ governs the half-open interval $[t_n,t_{n+1})$, where the mode is~$i_n$ and the position is $\varphi_n(s-t_n)$, which is well defined since
$s-t_n< t_{n+1}-t_n\le T$ and $\varphi_n\in\mathbb R^{[0,T]}$. The segments
join continuously, $\varphi_{n+1}(0)=\varphi_n(\tau_n\wedge T)$, and time interval splices are invisible in the glued path. The morphism~$\mathsf{glue}$ recovers $(X,\mathrm{mode})$ from this data.

First read the start time of a (tail) stream,
\[
  \mathsf{nextstart}:\mathsf{Stream}(S)\to[0,\infty)_\bot,\qquad
  \mathsf{nextstart}(\bot):=\bot,\qquad
  \mathsf{nextstart}\bigl((t,i,\varphi),\rho\bigr):=t,
\]
which is~$\bot$ exactly when the tail is not yet determined.
Then define the pointwise lookup by guarded recursion on the stream,
\[
  \mathsf{lookup}:\mathbb R_{\ge0}\times\mathsf{Stream}(S)\to(\mathbb R\times M)_\bot,
\]
\[
  \mathsf{lookup}(s,\bot):=\bot,\qquad
  \mathsf{lookup}\bigl(s,\,((t,i,\varphi),\rho)\bigr):=
  \begin{cases}
    \bot & \mathsf{nextstart}(\rho)=\bot,\\[2pt]
    \bigl(\varphi(s-t),\,i\bigr) & s<\mathsf{nextstart}(\rho),\\[2pt]
    \mathsf{lookup}(s,\rho) & \text{otherwise.}
  \end{cases}
\]
$\mathsf{lookup}$ is well defined as a least fixed point and is an~$\omegaqbs$ morphism. Finally
\[
  \mathsf{glue}:\mathsf{Stream}(S)\to \mathbb R_\bot^{[0,\infty)}\times M_\bot^{[0,\infty)},
  \qquad
  \mathsf{glue}(\sigma):=\bigl(\,\lambda s.\,\pi_{\mathbb R}\,\mathsf{lookup}(s,\sigma),\ \
  \lambda s.\,\pi_{M}\,\mathsf{lookup}(s,\sigma)\,\bigr),
\]
where~$\pi_{\mathbb R},\pi_M$ are the strict projections
$(\mathbb R\times M)_\bot\to\mathbb R_\bot,\,M_\bot$.

\begin{lemma}
\label{lem:glue}
$\mathsf{glue}$ is an~$\omegaqbs$ morphism. Suppose moreover the rates are
uniformly bounded, $\sup_{i\in M}\sup_{x\in\mathbb R}\lambda_i(x)\le\bar\lambda<\infty$. Then on the support of $\mathsf{sdp}(i_0,x_0)$, for every finite~$s$ the recursion defining $\mathsf{lookup}(s,-)$ terminates almost surely, and~$\mathsf{glue}$ almost surely returns a total, continuous path~$s\mapsto X_s$ together with a piecewise-constant, right-continuous mode trajectory $s\mapsto\mathrm{mode}_s$; consequently
$P(\mathsf{glue})(\mathsf{sdp}(i_0,x_0))$ is (an approximation, via~$\mathsf{em}_N$, of) the law of the switching diffusion in
$P(\mathbb R_\bot^{[0,\infty)}\times M_\bot^{[0,\infty)})$.
\end{lemma}
\begin{proof}[Proof sketch]
$\mathsf{glue}$ is a morphism is by the least-fixed-point construction above. For totality it suffices that~$t_n\uparrow\infty$ almost surely. Since
$\int_0^{s}\lambda_{i_n}(\varphi_n(u))\,du\le\bar\lambda s$, the~$n$-th jump
time satisfies $\tau_n\ge E_n/\bar\lambda$ with~$(E_n)_n$ independent unit
exponentials, so $t_{n+1}-t_n=\tau_n\wedge T\ge (E_n/\bar\lambda)\wedge T$, and the sum of these independent, identically distributed, strictly positive lower bounds diverges almost surely. Hence for each~$s$ there is almost surely a least~$n$ with $t_{n+1}>s$, the recursion stops there, and the returned value is $(\varphi_n(s-t_n),i_n)$. Continuity of the path at segment boundaries is the splice property $\varphi_{n+1}(0)=\varphi_n(\tau_n\wedge T)$.
\end{proof}

\subsection{Branching Brownian Motion: Kernel and Population Read-Out}
\label{app:bbm}

Fix a branching rate~$\beta>0$ and an offspring distribution
$\mathsf{offspring}\in P(\mathbb N)$. Write
$\mathsf{bm}_x\in P(\mathbb R^{[0,T]})$ for (an approximation of) the law of
Brownian motion on~$[0,T]$ started at~$x$, obtained directly from the L\'evy
correction functions~$p_0,\dots,p_N$ of \S\ref{sec:brownian}:
\[
  \mathsf{bm}_x := \Bigl(\textstyle\bigotimes_{n=0}^{N}p_n\Bigr)
  \triangleright \lambda (f_0,\dots,f_N).\ \eta\bigl(x + f_0+\cdots+f_N\bigr)
\]
for some fixed large~$N$. Lifetimes are unbounded while segments live on~$[0,T]$, so we use the time interval splice of \S\ref{sec:sdp}: a particle whose clock survives past~$T$ is continued by a single ``offspring'' at its time-$T$ position, which is law-preserving by memorylessness of the exponential clock and the Markov property of Brownian motion. One branching step is the kernel
\[
  \mathsf{branch}:\mathbb R\to
   P\Bigl(\bigl((0,T]\times\mathbb R^{[0,T]}\bigr)\times\textstyle\coprod_k\mathbb R^{k}\Bigr),
\]
\[
  \mathsf{branch}(x):=\mathsf{Exp}(\beta)\triangleright\lambda\tau.\
  \mathsf{bm}_x\triangleright\lambda w.\
  \begin{cases}
    \mathsf{offspring}\triangleright\lambda k.\
      \eta\bigl((\tau,w),\,(\,\underbrace{w(\tau),\dots,w(\tau)}_{k}\,)\bigr)
      & \tau\le T,\\[4pt]
    \eta\bigl((T,w),\,(w(T))\bigr) & \tau>T,
  \end{cases}
\]
and branching Brownian motion is the unique solution, by finality
(Theorem~\ref{thm:final-app}), of the guarded equation
\begin{align*}
    \mathsf{bbm}(x)=\ &\mathsf{branch}(x)\triangleright
   \lambda\bigl((\delta,w),(z_1,\dots,z_k)\bigr).\\
   &\quad\Bigl(\textstyle\bigotimes_{i=1}^{k}\mathsf{bbm}(z_i)\Bigr)\triangleright
   \lambda(s_1,\dots,s_k).\ \eta\bigl((\delta,w),(s_1,\dots,s_k)\bigr),
\end{align*}
the instance of $\mathsf{galtonwatson}$'s equation at path-labelled nodes.
Offspring count~$0$ gives extinction of a line; on survival the tree is
infinite, accommodated by~$\mu F$ exactly as infinite streams are by
$\mathsf{Stream}(X)$.

We can also recover the population from the genealogy, collecting the positions of particles alive at time~$t$ by threading the absolute birth time~$s$ down the tree. As for~$\mathsf{glue}$ (App.~\ref{app:sdp}), the definition is by guarded recursion, with~$\bot$ clauses making the defining transformer monotone, so the least fixed point is an~$\omegaqbs$ morphism:
\begin{align*}
  &\mathsf{pos}_t:\mathbb R_{\ge0}\times\mathsf{BBMTree}\to
    \bigl(\textstyle\coprod_m\mathbb R^{m}\bigr)_\bot,
   \qquad \mathsf{alive}_t:=\mathsf{pos}_t(0,-),\qquad \mathsf{pos}_t(s,\bot):=\bot,\\
  &\mathsf{pos}_t\bigl(s,\,((\delta,w),(c_1,\dots,c_k))\bigr):=
   \begin{cases}
     (w(t-s)) & s\le t< s+\delta,\\
     {+}{+}\bigl(\mathsf{pos}_t(s+\delta,c_1),\dots,\mathsf{pos}_t(s+\delta,c_k)\bigr) & t\ge s+\delta,
   \end{cases}
\end{align*}
where~${+}{+}$ is the strict concatenation of tuples (returning~$\bot$ if any
argument is~$\bot$, and the empty tuple when~$k=0$). If $\mathsf{offspring}$
has finite mean, the population alive at any fixed time is almost surely
finite, so the recursion almost surely terminates and
$P(\mathsf{alive}_t)(\mathsf{bbm}(x))\in P\bigl((\coprod_m\mathbb R^{m})_\bot\bigr)$
is (an approximation, via~$\mathsf{bm}$, of) the law of the BBM configuration
at time~$t$.

\fi

\received{2026-07-09}
\received[accepted]{2026-10-05}

\end{document}